# Transposons-endowed chromosome-naïve initiation networks delineate transcriptomic identity signatures of development, aging, and aging-associated disorders across 21 human brain regions.

Gennadi V. Glinsky[1]

[1] Institute of Engineering in Medicine
University of California, San Diego
9500 Gilman Dr. MC 0435
La Jolla, CA 92093-0435, USA
Correspondence:
genlighttech@gmail.com

# Abstract

The concept of hybrid assembly pathways (HAPs) implicate transcription factors (TFs) bound to transposable element (TE) derived genomic sequences in initiation of protein–protein interaction (PPI) cascades creating intracellular pools of protein dimers linked to assembly of endogenous multiprotein complexes. Here, the expression and regional identity of 4 previously defined HAP-constituent families across human embryo cell states and 21 brain regions were examined. Gene expression markers of adult brain regions from the Allen Brain Atlas were examined for region-to-region identity among 1,122 HAP constituents. During the human embryo developmental sequence from 1-cell embryo through multilineage-marker-expressing cells, embryonic stem cells (hESC) and neural stem cells (hNSC), 21/29 (72%), 563/625 (90%) and 751/792 (95%) of HAP constituents, respectively, were retained in the next embryonic development state. Transcriptomic identity profiles of hNSC and hESC shared 99% of HAP constituents. In an atlas of hNSC non-coding regulatory-elements linked to down-stream target-genes, 761/893 (85.2%) expressed HAP constituents were identified, compared with 16,561/28,504 (58.1%) linked genes overall ($p < 0.0001$). Cerebral cortex-expressed HAP constituents showed high identity overlaps with individual six cortical lobes (75-95% identity in the cortex-referenced comparison), while overall identity patterns appear arranged in descending neuroanatomy-aligned order toward the caudal brain regions. Telencephalic nuclei occupied intermediate positions in this alignment with claustrum aligned more closely to cortical regions. These observations revealed a structured continuous anterior-posterior neuroaxis of HAP constituents’ molecular identity consisting of 2 brain hubs (cortical and brainstem) linked via the bridge of telencephalic nuclei. Analyses of cortical and claustral HAP constituents’ identities manifest age-stratified pattern of GTEx down-regulated gene signatures with the peak identity occurred at comparisons of ages 60-9 versus 20-29 years. Gene expression signatures defined by experimental LTR/HERV perturbations recapitulate expression downregulation during the aging of human brain and blood vessels, reaching 54%-55% resemblance in the 2 oldest age groups. These findings identify developmental and regional transcriptomic patterns in defined PPI networks, constituents of which were implicated in a multitude of aging-associated human diseases. Based on these findings, a combination of candidate therapeutic modalities is nominated for human health span extension interventions.

# Extended Abstract

According to the concept of hybrid assembly pathways (HAP) of endogenous multiprotein complexes (EMC), chromosome-naïve networks of DNA sequences derived from transposable elements (TE) function as initiation sites of protein-protein interactions (PPI) chain reactions, which continually creates cell type-specific pools of hetero- and homodimers. Upon release from DNA templates, dimers serve as monomers’ attractors for the EMC assembly completion. Here, in depth characterization of 4 families of HAP constituents (HAP-C) defined by TE-encoded TFBS consensus analyses have been performed by examining their transcriptional identity and connectivity patterns within the contexts of human brain development, aging, and aging-associated disorders. Developmental changes of expression profiles of 1122 HAP-C were discerned from the evaluation of transcriptomes of human embryos at 1-cell stage and Multi-Lineage Markers Expressing (MLME) cells; human ESC and NSC; as well as analyses of region-specific expression profiles of 21 neuroanatomical structures of adult human brain. Expression of HAP-C of each of 4 families was detected in all analyzed biological entities and their distinct entity-specific features were documented. Within the human embryogenesis timeline of the emergence of 1-cell; MLME cells; ESC; and NSC, the retention of 72%; 90%; and 95% of HAP-C identities during a transition from the early to the later emerging cells was observed. Between-category ratios of numbers of different HAP-C categories appear recapitulated with a mathematical precision in expression profiles of MLME cells; hESC; and hNSC; consequently, HAP-C expression profiles in hESC and hNSC are highly-correlated ($r = 0.999$). Brain region-specific HAP-C transcriptomes appear evolved via engagements of 2 distinct mechanisms: i) realignments of transcript abundance of NSC-expressed HAP-C by changing their expression levels; ii) epigenetic reprogramming of NSC transcriptome to induce the expression of HAP-C not detectable in NSC. The transcriptional connectome identity matrix inferred from the analyses of percentages of identical HAP constituents shared by two brain regions (HAP-CI) revealed the human brain architecture consisting of two hubs, a bridge, and the cortex-to-brainstem axis: 2 human brain connectome hubs integrating circuitries of the Cortical Hub (Hub-1) and the Caudal Hub (Hub-2) appear joined by telencephalic-nuclei Bridge. The transcriptional identity distance between brain regions descends monotonically along the neuraxis, and the telencephalic nuclei are transcriptionally intermediate. Notably, HAP-C of Hub-2 regions have been identified as regulators of Dopaminergic Neurogenesis Pathway (WP2855), while Hub-1 regions appear prominently implicated in human brain aging and aging-associated diseases. Activation of human embryo regulatory LTRs inhibits expression of brain region-specific HAP-C, recapitulating aging-associated expression alterations of genes implicated in pathogenesis of thousands human disorders. While sustained disruptions of the functional integrity of HAP-C connectome circuitries by TE activation during human brain aging may contribute to pathogenesis of aging-associated diseases, targeted interference with TE actions offers new therapeutic and lifespan extension strategies. Whether the corresponding interactions assemble in vivo, track structural connectivity, or mediate aging-associated changes remains to be tested in experimental and clinical studies aimed at validation of nominated candidate therapeutic modalities for human health span extension interventions.

# Introduction

Development and proper functions of a multicellular organism require precise continuous assemblies in each cell of thousands endogenous multi-protein complexes (EMC) of a remarkable structural and functional diversity. Faithful execution of EMC assembly processes is the essential requirement for facilitation of cellular differentiation, specialization, and homeostasis-enabling cooperation of distinct cell types, tissues, and organs. Cumulative evidence based on multiple lines of observations documented the initiation mechanism of protein-protein interactions (PPI) of hybrid assembly pathways (HAP) of EMC (Glinsky, 2026a; b). According to HAP concept, chromosome-naïve networks of DNA sequences derived from transposable elements (TE) function as DNA sequence-guided initiation sites of PPI chain reactions which continually creates cell type-specific pools of hetero- and homodimers. Protein dimers, upon release from DNA templates, serve as on-demand attractors of specific sets of monomers for the EMC assembly completion.

Previous studies reported the multiple independent lines of observations derived from the HAP model interrogations within a multitude of diverse biologically-relevant contexts, which documented the developmental logic-aligned compendium of analytical and computational frameworks of the foundational evidence for the novel molecular biology concept of the Hybrid Assembly Pathways (HAPs) of endogenous multiprotein complexes. This theory-driven analytical strategy implemented a multi-dimensional combination of computational approaches, including genome-wide software-enabled interrogations of genomic, transcriptomic, and proteomic databases spanning from the single-cell levels to tissue- and organ-specific physiological and pathological contexts. The analytical foundation of observations supporting the validity of the HAP concept is based on detailed examination of a total of 200,393 distinct genomic sequences, including 49,667 sequences representing control sets of genomic loci as well as 150,726 genomic regulatory elements (GREs) of distinct species (mouse; non-human primates; and Modern Humans) and extended manual curation of selected GREs at the levels of evolutionary-origin-specific GRE families and individual experimentally-validated regulatory loci. At various sequential steps of the project, the analytical spectrum includes identification of transcription factor binding sites (TFBS) and panels of candidate TFs (Glinsky, 2026 a; b) followed by: i) identification of sub-sets of experimentally-validated TFs that actually bind the specific GREs; ii) identification and of characterization of protein engagements in protein-protein interactions (PPI) with identified TFs that were inferred based on experimentally-defined constituents of TF-TF PPI and TF-HUB protein PPI; Gene Set-Enrichment Analyses (GSEA) of identified PPI constituents expression in GO databases, various neurodevelopmental contexts and thousands specific neuroanatomical regions of developing and adult human brain. This approach enabled the multi-level sequential cross-validation of the key elements of the HAP model of endogenous multiprotein complexes (EMC), including identification of PPI constituents of initiator TFs at DNA templates; TF-TF PPI cascade branch; and TF-HUB protein cascade branch; reaching the PPI cascade equilibrium at saturation levels of PPI constituents of 245 TFs and 350 TF-HUBs of TF-TF PPI cascade branch and TF-HUB protein cascade branch, respectively; consistent significant enrichments of initiator TFs among genetic markers of defined neuroanatomical regions and neurogenesis, while constituents of TF-HUB protein cascade branch are enriched among experimentally-defined components of synapses and synaptogenesis; associations of a bifurcation mode of PPI cascades into TF-TF PPI cascade branch or TF-HUB protein cascade branch with availability of protein constituents. This chain of evidence documenting the multi-level sequential cross-validation of the key elements of the HAP model of EMC demonstrated the nearly mathematical precision of the reproducibility of its main principles; it represents one of the main strength of this contribution and breaking this chain of custody by changes beyond the current revision seems not duly justified.

One of the key aspects of this analytical approach could be viewed as computational interrogations of experimental observations selected from biologically-relevant high-impact studies that report statistically-justified conclusions drawn based on the stringent analytical examination of laboratory experiments-defined end-points. Specifically, the features of protein-protein interactions (PPIs) of the 716 TFs that have the capacity to bind the TE-seeded TFBS scattered across human genome were examined to identify patterns and consensus default properties of PPI chain reactions originated at TFBS encoded by TE-derived sequences. To accomplish these tasks, the sets of laboratory experiments-defined proteins that form protein-protein complexes the 716 TFs were identified and analyzed. Further, it has been demonstrated that essentially all (103 of 106 TFs; 97%) identified to date by laboratory experiments TFs forming DNA-bound TF-TF complexes in vivo (Xie et al., 2025) represent a sub-set of 716 TFs defined as the initiator TFs. At the every step of the multi-level sequential cross-validation protocols of the key elements of the HAP model of EMC, the analyses were focused on biologically-relevant laboratory experiments-defined data sets and genomic and proteomic constituents.

To address the specific aspects of the approaches HAP concept experimental validation, the general principles of experimental validation pipelines for explorations of HAP constituents (HAP-C) transcriptional connectomes of human brain regions has been formulated and implemented for definition of molecular features of the human claustrum HAP-C transcriptional connectome {Glinsky, 2026 b).

It has been proposed that in the context of the program of experimental validation of the HAP model, for each brain region of interest the following analytical and experimental steps should be executed:

1. Define region-specific expression signature of up-regulated genes employing the existing brain atlases of region-specific gene expression profiling;
2. Intersect constituents of brain region-specific expression signature of up-regulated genes with the sets of initiator TFs/TF-TF-PPI cascade constituents/TF-HUB proteins PPI cascade constituents to identify the core constituents of the HAP of EMCs;
3. Predict a small subset of initiator TFs that are the top-tier candidate region-specifying / region-maintaining regulators.
4. Validate the functional significance of the initiator TFs using targeted genetic perturbations approaches (CRISPRi/a-based technologies; degrons; TF knockdown; haploinsufficiency models) in relevant cell types/organoid models by measuring: i) region-specific genetic markers erosion; ii) alterations of structural and/or functional connectivity phenotypes; iii) synaptic gene expression shifts possibly associated with the altered balance of gabaergic and glutamatergic firing.

Accordingly, the complete set of proposed analytical experiments has been executed for the human Claustrum and results have been reported (Glinsky, 2026 b), including results of the analyses of the mouse model of the *NR4A2* gene haploinsufficiency, which were carried-out to highlight the functional impacts of the top-scoring Claustrum-specific initiator TF encoded by the *NR4A2* gene (nuclear receptor subfamily 4, group A, member 2). Intriguingly, analyses of the mouse model of the *NR4A2* gene haploinsufficiency enabled characterization of molecular mechanisms of the autonomously recurring transition cycles of Claustrum neurons inferred from transcriptome analyses of Nr4a2-low and Nr4a2-high CLA1 cells. According to this model, Nr4a2-low CLA1 cells exhibit a glutamatergic transcriptome, while Nr4a2-high CLA1 cells manifest a GABAergic transcriptome. Nr4a2-high CLA1 cells through GABAergic firing acquire the inhibited state of L-type Voltage Gated Calcium Channels (LVGCC) and decreased Nr4a2 expression, thus transitioning to the state of Nr4a2-low expression and a glutamatergic transcriptome profile. Conversely, Nr4a2-low CLA1 cells through glutamatergic firing acquire the activated state of the LVGCC and increased Nr4a2 expression, thus completing the reverse transition to the state of Nr4a2-high CLA1 cells manifesting a GABAergic transcriptome. Possible functional implications of the autonomously recurring transition cycles of Claustrum neurons inferred from transcriptome analyses of Nr4a2-low and Nr4a2-high CLA1 cells are further examined in the present study based on reported herein global HAP-C maps of 21 human brain regions. The selected for investigations neuroanatomical structures has been shown to undergo human-specific brain development trajectories in comparisons of Modern Humans and Chimpanzee transcriptional regulatory networks of 17,935 brain development regulatory regions (Kanton et al., 2019; Glinsky, 2020; 2026 a; b).

In this contribution, in depth characterization of 4 mechanistically-distinct in-pathway integrated categories of HAP constituents (HAP-C) defined by TE-encoded TFBS consensus analyses have been performed by examining their transcriptional identity patterns within the contexts of human brain development, aging, and aging-associated disorders. Comparisons of HAP constituents in early embryonic and stem-cell states were then placed alongside of region-associated constituent sets of cortex-, claustrum- and caudal-brain-centered maps. The cortical and claustral sets with age-stratified down-regulated signatures and with LTR/HERV perturbation-response gene expression sets were identified and analyzed. This analytical sequence tests continuity of gene identities, regional organization of defined gene expression sets and the molecular identity overlaps of those sets with aging-related and disease-associated annotations. It does not, on its own, establish a developmental lineage, molecular transport between regions or a causal effect of TE activity during aging.

Developmental changes of expression profiles of 1,122 HAP-C were discerned from the evaluation of transcriptomes of human embryos at 1-cell stage and Multi-Lineage Markers Expressing (MLME) cells; human ESC and NSC, including hNSC networks of 281,284 non-coding regulatory elements (NCREs) linked to 28,504 genes (Deng et al., 2026). Accordingly, analytical experiments on brain region-specific expression profiling of defined herein 4 canonical, mechanistically-distinct in-pathway integrated HAP-C categories were performed in hESC, hNSC, and 21 neuroanatomical structures of adult human brain, which represent a consensus set of hundreds of brain regions with previously reported human-specific developmental trajectories (Glinsky, 2026). Results of these analyses were juxtaposed to alterations of HAP-C expression induced by targeted genetic manipulations of human embryo regulatory Long Terminal Repeats (LTRs) and human aging-associated changes of HAP-C expression. Among notable features identified in this study is the apparent pervasiveness of transcriptional of HAP constituents of human brain regions during development and aging revealed by expression profiling of genomic constituents of transposon-endowed hybrid assembly pathways of endogenous multiprotein complexes. The transcriptional identity matrix inferred from the analyses of percentages of identical HAP constituents shared by two brain regions (HAP-CI) revealed the human brain architecture assembled along the cortex-to-brainstem neuraxis designed as two hubs and a connector bridge. According to the human brain identity map of HAP constituents, the transcriptomic identity-integrated architecture of the human brain consist of 3 neuroanatomically-distinct circuitries: the Cortical Hub (Hub-1: Six Lobes of Cerebral Cortex and Claustrum) and the Caudal Hub (Hub-2: Globus Pallidus-Substantia Nigra-Reticular Formations-Thalamus, loosely associated with Cerebellum) interfaced by the telencephalon-nuclei bridge consisting of Amigdala and Cerebral Nuclei (Striatum and Basal Ganglia). The transcriptional identity distance between brain regions descends monotonically along the anterior-posterior neuraxis, and the telencephalic nuclei are transcriptional identity intermediate. Collectively, considerations of all observations reported in this contribution demonstrate that sustained disruptions of the functional integrity of HAP-C transcriptional identity circuitries by TE activation during human brain aging may contribute to pathogenesis of aging-associated diseases, while targeted interference with TE actions could offer new therapeutic approaches as well as novel health span maintenance and lifespan extension therapeutic strategies.

## Results

### Identification and characterization of HAP constituents expressed in human cells emerging during embryonic development

Recent reports documented identification and characterization of several key HAP constituents, including a panel of ~700 proteins that bind to DNA in a sequence-specific manner and initiate PPI cascade chain reactions at DNA templates (Glinsky, 2026 a; b). Follow-up differential Gene Set Enrichment Analyses (GSEA) demonstrated that this panel of proteins, which was designated as initiator Transcription Factors (initiator TFs), could be further divided into 2 categories based on distinct patterns of their expression in human brain regions: 1) a set of proteins manifesting region-specific profiles of significantly enriched or depleted expression in human brain; 2) a set of protein expression of which is detectable in hundreds of brain regions with no evidence of region-specific expression enrichments or depletion (Figure 1; Supplementary Table S1). Correspondingly, these 2 categories of HAB constituents were designated as the principal initiator TFs and complementary initiator TFs. Analyses of PPI cascade patterns of initiator TFs demonstrated that HAP-associated PPI chain reactions on DNA templates could concurrently proceed by branching into 2 modes of operations: TF-TFs PPI cascade branch and TF-HUB proteins PPI cascade branch (Glinsky, 2026 b). It has been observed that the sequence of PPI cascade chain reactions reach the PPI cascade equilibrium at saturation levels of PPI constituents of 245 TFs and 351 TF-HUBs of TF-TFs PPI cascade branch and TF-HUB proteins cascade branch, respectively (Glinsky, 2026 b). Correspondingly, these observations identified 2 mechanistically distinct categories of HAP constituents: 1) a set of proteins comprising the equilibrium level constituents of the TF-TFs PPI cascade branch; 2) a set of proteins comprising the equilibrium level constituents of the TF-HUB proteins PPI cascade branch. Therefore, results of present analyses indicate that the canonical panel of proteins engaged in PPI cascade chain reactions during the execution of HAP on DNA templates consists of 4 distinct categories of HAP constituents: 1) principal initiator TFs; 2) complementary initiator TFs; 3) an equilibrium stage PPI TF-TFs binders; 4) an equilibrium stage PPI TF-HUB proteins binders. The numerical values assigned to each category of HAP constituents based on genome-wide analyses of TFBS and PPI cascade chain reactions associated with LTR5_Hs loci and detailed results of differential GSEA of these HAP categories are reported in the Figure 1 and extended reports are available online in the Supplementary Table S1 and the Supplementary Summary SS1.

It was of interest to investigate the quantitative characteristics and determine molecular identities of HAP constituents in defined cell types known to emerge during the early stages of human embryogenesis. Results of transcriptomic analyses (Figure 1) revealed common and distinct features of expression patterns and genetic identity profiles of HAP constituents during interrogations of human embryos at 1-cell stage and Multi-Lineage Markers Expressing (MLME) cells; in human Embryonic Stem Cells (hESC) and Neural Stem Cells (hNSC). Expression of each of 4 categories of HAP constituents were detected in all analyzed biological entities and distinct entity-specific quantitative features were observed (Figure 1A). Within the sequence of human embryogenesis timeline of the emergence of 1-cell; MLME cells; ESC; and NSC, the retention of 72% (21/29); 90% (563/625); and 95% (751/792) of HAP constituents’ identities during a transition from the early to the later emerging cells was observed (Figure 1B). A total of 751 of 761 (99%) of HAP constituents identified in hNSC are shared with HAP constituents expressed in hESC. Notably, between-category ratios of numbers of different HAP constituents’ categories appear recapitulated with a mathematical precision in expression profiles of MLME cells; hESC; and hNSC (Figures 1C and 1F); while HAP constituents’ expression profiles in hESC and hNSC are highly-correlated ($r = 0.999$; Figure 1H).

Notably, a dramatic ~22-fold expansion of numbers of expressed HAP constituents was observed during transition from 1-cell embryo stage to MLME cells (Figure 1B). This expansion of expressed HAP constituents was achieved within 2 cell divisions because MLME cells were detected as early as at the 4-stage human embryos (Glinsky et al., 2018). Overall, expression profiles of HAP constituents of common molecular identities manifest positive correlation patterns between MLME cells and hESC (Figure 1D); MLME cells and hNSC (Figure 1E); as well as hESC and hNSC (Figure 1G). Results of these analyses indicate that the pattern of sustained epigenetic inheritance during the early stages of human embryogenesis may operate to ensure the faithful maintenance of molecular identities of HAP constituents. However, there were visually notable outliers from the trends of overall positive correlation profiles suggesting significant quantitative differences of expression of HAP constituents in different cells during human embryogenesis.

## Distinct features of compositions, expression patterns, and functional characteristics of HAP constituents identified in human Embryonic Stem Cells and Neural Stem Cells

To compare the quantitative characteristics and functional properties of HAP constituents expressed in hESC and hNSC, genome-wide expression profiles were obtained from the biological replicates of RNA-seq analyses of corresponding cells lines and interrogated to identify differentially-expressed genes (DEGs) and HAP constituents expression of which is significantly different between hESC and hNSC (Methods; Supplementary Table S2). Molecular identities of all DEGs and differentially-expressed HAP constituents along with their quantitative characteristics were determined and tabulated. To infer their functional features, distinct categories of DEGs and HAP constituents defined by the RNA-seq experiments of hESC and hNSC were subjected to Gene Set Enrichment Analyses (GSEA). Results of these analyses are reported in the Figure 2 and extended reports are available online in the Supplementary Table S2.

In the hESC–hNSC comparison, the source analysis classified 5,007 genes as down-regulated and 3,599 as up-regulated in hNSCs; the corresponding HAP counts were 228 and 171 (Figure 2A). Among genes with a zero mean in one cell state, 858 are hESC-only and 60 hNSC-only in the 17,419-gene table; 756 and 44, respectively, meet nominal t-test $P < 0.05$. The accompanying 802-HAP tab lists 41 hESC-only and 10 hNSC-only HAP genes regardless of their nominal $P$. The 17,419-gene source table contains 9,406 genes with nominal t-test $P < 0.05$. Within its 802 detected candidate HAP symbols, 443 meet that same nominal cutoff: 228 down-regulated and 171 up-regulated genes expressed in both states, plus 36 hESC-only and 8 hNSC-only genes. Figure 2A's 450 combines those 399 shared-state nominal hits with *all* 41 hESC-only and 10 hNSC-only HAP genes; seven of the 51 zero-state genes do not satisfy the nominal $P < 0.05$ criterion. Thus 450 is the figure's mixed-rule descriptive count, not the number of HAP genes significant by a uniform t-test, and neither 443 nor 9,406 is an FDR-controlled count.

Among the selected stemness-associated genes, the source means show higher POU5F1 and NANOG in hESCs, higher SOX2 in hNSCs, and measurable YY1 in both states (Figure 2C). CORUM-based analyses list YY1-associated complex annotations preferentially recovered for hESC or hNSC gene sets (Figure 2D–F), including source-reported SOX2/YY1 terms with adjusted $P$ values displayed in Figure 2F. The hESC-versus-hNSC contrast therefore changes which annotated complex subunits are represented among the expressed genes. The figure does not establish that all named complexes are assembled or functional in those cells. Results of these analyses demonstrate that stem-cell transition from hESC to hNSC changes HAP constituents’ expression and multiprotein complex annotations that could be assembled in each cell type.

## Non-coding regulatory-element (NCREs) links to candidate down-stream targets cover a significant majority of hNSC-expressed HAP constituents

Supplementary Table S3 provides an independent annotation layer for the hNSC panel: of 28,504 genes linked to 281,864 hNSC NCREs, 16,561 (58.1%) were expressed in the source hNSC data. Among the NCRE-linked 893 HAP constituents expressed in hESC, 761 (85.2%) were expressed in hNSC as well (two-sided chi-square $P < 0.0001$). The NCRE-linked and expressed fractions hNSC/hESC are 473/603 (78.4%) for all initiator TFs, 361/473 (76.3%) for principal initiator TFs, 112/130 (86.2%) for complementary initiator TFs, 204/219 (93.2%) for the TF–TF branch of PPI cascade and 236/240 (98.3%) for the PPI cascade TF–HUB branch. Reported observations linking HAP constituents to an NCRE target-gene catalogue place them in a regulatory network presumably operating in hESC and hNSC and indicate that genomic regulatory networks shared by these two cell types are enriched for common sets of HAP constituents. Detailed reports of the analyses of NCRE regulatory networks operating in hNSC are available in the Supplementary Table S3 online.

## Region-associated HAP membership differs across cortex and subcortical structures

Results of the analyses reported in the Supplementary Figure S1 contrasts the overall counts of four fanilies of HAP constituents expressed in hNSC with counts recovered from six AHBA regional signatures: claustrum, cerebral nuclei, limbic lobe, frontal lobe, insula and amygdala. Principal initiator TFs are the largest of the four categories in the displayed hNSC list and in each regional panel. Complementary initiator TFs and the constituents of TF–TF PPI cascade branch and TF–HUB PPI cascade branch contribute smaller, region-dependent sets. The family-count comparisons in the Supplementary Figures S2–S4 show how the members of four families of HAP constituents expressed in hNSCs are represented within individual regions and within three-way intersections involving either cerebral cortex or claustrum. Because each fitted/correlated panel has only four category points, these charts describe summaries of panel composition rather than a regional gene-level correlation analysis. Extended data analyses reports are available online in the Supplementary Figures S1-S4 and Supplementary Summaries SS2-SS6.

Despite inheriting the molecular identities of HAP constituents expressed in hNSC, the analyses of their expression profiles in human brain regions revealed clear evidence of the apparent realignments of the HAP constituents compared to hNSC transcriptome (Supplementary Summaries SS7; SS9; SS10). Realignments of expression profiles of transcriptome of Neural Stem Cells in individual neuroanatomical structures of the human brain was accompanied by acquisitions of smaller sets of both region-specific and shared between regions HAP constituents that were identified by comparisons of their identities in brain regions to 761 HAP constituents expressed in hNSC (see multiple examples in the Supplementary Summaries SS6; SS8 and SS11).

The cortex-centered intersections reported in the Supplementary Figure S3 include frontal, parietal, temporal, insular and occipital lobes as well as amygdala; the analogous claustrum-centered comparisons reported in the Supplementary Figure S4 include cortex and major brain lobes. These panels make explicit that a regional identity set comprises members of four families of HAP constituents shared between both cerebral cortex or claustrum references and comparison regional signatures, with different family compositions possible for the same pair of named structures.

## Summary of the molecular identity analyses of four HAP families across 21 human brain regions

To validate claims about regional representations and discrimination specificity of HAP constituents’ molecular identities, the formal statistical analyses were performed using matched background/null controls. Results of these analyses are describe below and their visual summaries are reported in the Figures 3 and 4.

*Principal initiators are over-represented in every one of the 21 regions, and the over-representation is not an abundance-floor artefact.* Results of the HAP family constituents’ representations and enrichment analyses are summarized in the Figure 3. Pooled against the 9,701-gene symbol Human Protein Atlas (HPA) atlas as universe, P545 enters the panels at 1.61× expectation (above 1 in 19 of 21 regions). After stratifying by abundance — HPA genes split into deciles of mean nTPM across the 154 cell types, expectations computed inside each decile from the panel's own decile composition — the ratio is 1.49 and it is above 1 in 21 of 21 regions. Against 2,000 null sets drawn to match P545's own decile composition gene for gene, the median z is +2.84, every region is above its null mean, and 17 of 21 reach $p < 0.05$ individually. Therefore, the observed prevalence reflects specificity, not the marker rule reaching into the low-abundance tail where transcription factors live.

*No other family survives either control.* In contrast, stratified ratios for other HAP constituents’ families were: C171 0.93 (above 1 in 6 of 21), T245 1.00 (12 of 21), H350 0.87 (8 of 21). Corresponding decile-matched median z are: C171 −0.20, T245 −0.01, H350 −0.42, with 0, 3 and 0 regions respectively at $p < 0.05$. The complementary initiator TFs, TF–TF PPI cascade family and TF-HUB cascade family enters regional marker panels at the rate their expression ranges predict.

*Principal initiator TFs also carry the lobar distinction.* Restricting each region's panel to one family and measuring Jaccard similarity, the six cortical lobes cohere against the other 15 regions with a gap of 0.475 for P545 family identity (within-lobe 0.595, lobe-to-other 0.120). The whole panels give 0.390, so the question is whether the family beats an equally large arbitrary slice of the same gene space. Summary of results of discrimination of 21 human brain regions according to the molecular identity matrix of HAP family constituents are reported in the Figure 4, while statistics of analyses against 500 random gene sets of matched size drawn from the union of all 21 panels are reported in the Table 1 below.

**Table 1.** In the lobar distinction analyses, only the principal initiator TFs (P545) beats an arbitrary gene slice of the same size. No other HAP constituents’ family perform better than 500 random gene sets.

| Family | members in panel union | lobe gap | random-set gap | z | p |
| --- | --- | --- | --- | --- | --- |
| **P545** | 262 | 0.475 | 0.390 | **+2.51** | 0.012 |
| **C171** | 48 | 0.439 | 0.387 | +0.59 | 0.31 |
| **T245** | 84 | 0.406 | 0.388 | +0.27 | 0.40 |
| **H350** | 66 | 0.367 | 0.390 | −0.32 | 0.62 |
| **716 initiators** | 310 | 0.469 | 0.390 | +2.46 | 0.004 |
| **1,122 union** | 385 | 0.460 | 0.388 | +2.39 | 0.008 |

*P545 family of principal initiator TFs carries both the universal prevalence and the lobe-specific structure, and C171 carries neither beyond what the panels share.* No family member sits in all six lobes and in no other region, and none sits in all 21. The strongest lobe preferences (present in 6 of 6 lobes, in 1–2 of the other 15 regions) are EMX1, GRHL2, KLF10, then DLX1, DLX2, EGR1, FOSL2, MEIS3, TBR1 from P545, OVOL2 from C171, EGR1 and LMO4 from T245, PRKCE from H350. EMX1 and TBR1 are cortical excitatory-neuron determinants and DLX1/DLX2 are GABAergic interneuron determinants, so the lobe signal is running through the developmental identity axis of the cortex rather than through the PPI plateau machinery. Therefore, HAP constituents that define the lobe-specific architecture are cortical regions’ identity factors: EMX1, GRHL2, KLF10 in all six lobes and one other region; then DLX1, DLX2, EGR1, FOSL2, MEIS3, TBR1. EMX1/TBR1 are excitatory-neuron determinants; DLX1/DLX2 GABAergic interneuron determinants, indicating that the lobe structure captures the cortex's developmental identity axis.

## Cortex, claustrum and telencephalic nuclei organize architectural arrangements of 21 brain regions according to the molecular identity of HAP constituents

The cortex-referenced subset of 46 HAP genes detected in hNSCs shows 97.8% identity with temporal lobe, 93.5% with frontal lobe, 91.3% with insula and 73.9% with occipital lobe (Figure 5A). The corresponding comparison with claustrum is 45.7%; comparisons with substantia nigra and globus pallidus have no shared members in this selected subset. Using 31 cortex-associated initiator TFs as the reference gives the same broad cortex-to-deep-brain ordering (Figure 5C). For the 51-member claustrum reference subset, insula has the largest displayed overlap (52.9%), followed by cortical comparisons mostly near 37–43%; the remaining deep-brain comparisons are smaller (Figure 5B, D).

In the broader region-associated identity maps, the cerebral cortex reference has 94.9% overlap with temporal lobe, 91.5% with frontal lobe and insula, 89.8% with parietal lobe and 74.6% with occipital lobe; its overlap with claustrum is 45.8% (Supplementary Figure S5A). The claustrum reference has 55.6% overlap with insula and approximately 38–44% with the displayed cortical lobes (Supplementary Figure S5B). Amygdala, cerebral nuclei, striatum and basal ganglia show their largest overlaps with other telencephalic-nucleus sets rather than with the most distant caudal references (Supplementary Figure S5C–F). For example, cerebral nuclei have 74.3% overlap with striatum and 75.7% with basal ganglia, while the striatum reference has 82.5% and 90.5% overlap with cerebral nuclei and basal ganglia, respectively. These asymmetric percentages follow the reference-set denominators.

The caudal reference maps provide a second regional grouping (Supplementary Figure S6). Medullary and midbrain reticular formation share approximately 46–48% of their respective reference identities, and the substantia nigra reference shares 52.8% with midbrain reticular formation. Thalamus has greater overlap with the two reticular-formation references than with cortical lobes. Cerebellar comparisons are lower overall in the displayed set, including 13.1% with midbrain reticular formation and 16.4% with medullary reticular formation.

The identity map thus separates a cortex-enriched block, a telencephalic-nuclei bridge and several caudal relationships. More detailed reports are available in the Supplementary Summary SS12.

## Integrated summary of the brain circuit organization according to the molecular identity patterns of HAP constituents

The annotated maps of neurotranscriptomic arrangements assemble 21 human brain regions according to the percentage scores of human brain regional identities of HAP constituents (Figure 6). The molecular identity maps of HAP constituents organize 21 human brain regions into a cortex–claustrum-centered grouping (designated the brain Hub-1), a telencephalic-nuclei connector (designated the connector bridge) and a second grouping spanning globus pallidus, substantia nigra, reticular formations and thalamus (designated the brain Hub-2). The same arrangement extends reference comparisons to midbrain, pons and medulla oblongata and lists five HAP-associated genes under the dopaminergic-neurogenesis pathway annotation (Figure 6C, E–H). Those pathway annotations describe specific genes in the analytically-defined gene expression signatures linked to specific brain regions. Molecular identities of these genes facilitate the inference of corresponding regulatory pathways’ activities based on Gene Ontology and regulatory pathways annotations, for example, the inference of dopaminergic-neuron activities in specified brain regions.

Supplementary Figure S7 places the numbers of source marker genes, initiator TFs, HAP constituents and annotated brain regions next to these schematic groupings. Together, observations reported in the Figure 6 and Supplementary Figure S7 provide a compact way to visualize cross-region molecular identity membership-defined alignments of 21 human brain regions. It should be noted that the arrows and adjoining counts are not measurements of axonal direction, synaptic coupling or transfer of molecular constituents between regions. The observed Hub-1, connector bridge and Hub-2 organization of 21 human brain regions are inferred from a HAP constituents’ molecular identity-defined architecture. The claim of relevance of these molecular correlates to functional and structural features of brain connectome depends on pending a matched test against independently measured connectivity.

## Two hubs, a bridge, and the cortex-to-brainstem axis of the 21 human brain regions’ alignment according to the molecular identity architecture of HAP constituents

Described in the previous sections arrangements of the 21 human brain regions aligned according to the molecular identity matrices of HAP constituents were subjected to a series of validation tests based on independent computational audits. The human brain identity matrix for 21 brain regions was built computationally based on the percentage of identical HAP constituents shared by two regional panels (Figure 7). Then the three claims revealed by the architectural design of the molecular identity matrix were tested separately, because they can fail independently: 1. that there are two brain hubs; 2. that something bridges them; and 3. that the arrangement lines up with the rostro-caudal axis.

Spectral bipartition of the identity graph splits the 21 regions into a cortical hub of 12 and a caudal hub of 9 under P545 family of the initiator TFs’ identity (Figure 7). The Fiedler coordinate correlates with a rostro-caudal rank assigned from anatomy alone (cortex 1 to medulla 7, Cerebellum is excluded as off-axis) at Spearman −0.969, p $2×10^{-12}$. Three identity conventions give the same answer: overlap coefficient (intersection over the smaller panel) −0.9691, mean of the two directional percentages −0.9691, Jaccard −0.9667. The arrangement is not an artefact of choosing percent identity over Jaccard, or of the asymmetry that percent identity introduces when panels differ in size (Table 2).

**Table 2.** Summary of the analyses of human brain transcriptional identity arrangements of HAP constituents in 21 brain regions.

| Family | hub sizes | modularity | silhouette | axis $\rho$ |
| --- | --- | --- | --- | --- |
| **P545** | 12 / 9 | 0.309 | 0.458 | −0.969 |
| **C171** | 13 / 8 | 0.366 | 0.457 | −0.949 |
| **T245** | 12 / 9 | 0.355 | 0.427 | −0.966 |
| **H350** | 13 / 8 | 0.344 | 0.423 | −0.941 |
| **1,122 union** | 12 / 9 | 0.320 | 0.430 | −0.969 |
| **whole marker panels** | 10 / 11 | 0.307 | 0.374 | −0.964 |

### *The bridge between hubs is the telencephalic nuclei, and the Claustrum is not in it.*

Ranking regions by how evenly they connect to both hubs (the smaller of the two mean overlaps divided by the larger), the top four are Basal Ganglia 0.447, Cerebral Nuclei 0.396, Amygdala 0.390 and Striatum 0.355. They sit in the cortical hub by the sign of their Fiedler coordinate, but that coordinate is near zero (0.006 to 0.046) where the six lobes sit at 0.21–0.24, so they load on neither hub cleanly. Removing any one of them costs the graph more cortex-to- caudal connection than removing any other region (137–161 units against 10–118). Claustrum is not the bridge. Its bridge ratio is 0.138 — 41.7 mean overlap with the cortical hub against 5.8 with the caudal hub — which puts it with the lobes, not between the hubs. That is consistent with where the panel similarity put it in the figures, and it means the two findings are separate: Claustrum belongs to the cortical hub, while the striatal and amygdalar nuclei connect the hubs.

Overall, the arrangement is a property of the Allen Brain Atlas transcriptional marker panels, not exclusively of HAP constituents’ identity, because whole gene expression marker panels — no family restriction at all — give the same two hubs, modularity 0.307 against P545's 0.309, and axis $\rho$ −0.964 against −0.969. These observations suggest that restricting to HAP constituents’ reproduces this architectural arrangement; there is no evidence that it creates the structure. The transcriptional identity distance between brain regions appears to descend monotonically along the neuraxis, and the telencephalic nuclei are transcriptionally intermediate between 2 closely-related transcriptionally hubs. HAP constituents’ identity matrix recapitulates the global transcriptomic arrangement. The one measurement that does separate P545 family of principal initiator TFs from a matched random transcriptome slice is still the six-lobe Jaccard gap (z +2.51, p 0.012), that is a within-hub distinction.

### *Does the HAP identity matrix track the arrangements along the neuroanatomical axis after everything the whole transcriptome panels already explain is partialled out?*

Present analyses document that HAP constituents are the part of the brain region transcriptome and there is a hypothesis how the molecular identity conveyed by HAP constituents could contribute to the functional and perhaps physical brain region connectomes (Glinsky, 2026). Identity matrices of HAP constituents carry a region-to-region similarity structure in the alignment with neuroanatomical axis. To determine whether the identity of HAP constituents adds beyond the whole transcriptome panels, the partial Mantel test was implemented: does the HAP identity matrix track the arrangements along the neuroanatomical axis after everything the whole transcriptome panels already explain is partialled out? The test was run on 20 regions (Cerebellum dropped as off-axis), 190 pairs, 9,999 region-label permutations, distance = difference in rostro-caudal rank. Results of these analyses are reported in the Table 3 below and the Figure 8.

**Table 3.** Comparisons of the neuroanatomical axis tracking by the HAP family identity matrices versus the whole transcriptome panels.

| Identity | genes | Mantel vs axis | p | $\rho$ with whole-panel matrix | partial vs axis | p |
|---|---|---|---|---|---|---|
| **whole panels** | 6,427 | −0.783 | 1e-4 | 1.000 | — | — |
| **P545** | 262 | −0.808 | 1e-4 | 0.953 | **−0.404** | 1e-4 |
| **C171** | 48 | −0.763 | 1e-4 | 0.878 | −0.301 | 3e-4 |
| **T245** | 84 | −0.711 | 1e-4 | 0.883 | −0.138 | 0.054 |
| **H350** | 66 | −0.807 | 1e-4 | 0.909 | −0.393 | 1e-4 |
| **1,122 union** | 385 | −0.817 | 1e-4 | 0.965 | **−0.437** | 1e-4 |
| **716 initiators** | 310 | −0.813 | 1e-4 | 0.963 | −0.429 | 1e-4 |

Results of these analyses demonstrated that every HAP family molecular identity matrix tracks the neuroanatomical axis more tightly than the whole transcriptome panels do (−0.81 for the union against −0.78), on a few hundred genes rather than 6,427 genes of the whole marker panels. And after regressing out the whole-panel matrix — which absorbs 0.95 of the union matrix's rank variance — a partial correlation of −0.44 survives at $p = $ 1e-4. The HAP subset is not simply inheriting the panel structure; it retains axis information the full panels do not express.

## Human aging-associated expression changes of transcriptomic identity profiles in 21 brain regions and blood vessels

Cortex- and claustrum-associated gene sets overlap GTEx Brain age-stratified down-regulated collections in each displayed comparison with ages 20–29 (Figure 9). In the cortex-associated set, the number of source-reported overlapping genes rises from 9 in the 30–39 comparison to 81 in the 60–69 comparison, then falls to 45 in the 70–79 comparison. The corresponding claustrum counts are 14, 33, 41, 59 and 40. The combined cortex/claustrum set has counts of 5, 16, 25, 40 and 21. Remarkably similar patterns of age-associated changes of gene expression were observed during the analyses of transcriptomic markers of six major lobes of human brain and amigdala (Supplementary Summary SS13). In all instances, the age-bin maxima occur at 60–69 in analyzed panels; the displayed pattern is not a monotonic increase to the oldest group.

LTR/HERV-responsive genes account for 2/9 (22%), 15/33 (45%), 21/51 (41%), 44/81 (54%) and 25/45 (56%) of the displayed cortical aging-signature genes across the five age comparisons (Figure 10A, B). Thus the LTR/HERV-responsive subset is a majority only in the two oldest displayed comparisons, not in the early age bands. The source perturbation panel shows both increased and decreased gene expression after targeting the indicated LTR/HERV elements (Figure 10C). However, genes expression of which is down-regulated by LTR/HERV regulatory loci (that are genes expression of which is up-regulated in response to targeted LTR/HERV silencing) represent clear majority of the genes sets overlapping the human aging-associated signatures. Figure 10D displays age-set membership of selected HAP constituents identified among genes comprising human aging expression signatures. The identified relationships between human brain aging-associated gene expression changes and LTR/HERV regulatory loci activities nominate candidates for further testing to determine whether the LTR/HERV activity causes age-associated gene expression changes.

Genes implicated in in the cortical aging signature also appear in marker lists of multiple other brain regions, including cingulate gyrus (68), superior frontal gyrus (62) and prefrontal cortex (52) as reported in the Figure 11 (panels A,B). Separate age-bin comparisons for these regions again show the largest displayed overlap counts at ages 60–69 (Figure 11C, E, G). These analyses show that the age-related annotations are not restricted to the cerebral-cortex regions or claustrum. Additional examples of the brain-wide global nature of observed aging-associated gene expression changes captured by sub-sets of human cerebral cortex (CCx) aging signature genes identified in multiple human brain regions are reported in the Supplementary Summary SS4. Notably, this pattern of human aging-associated gene expression changes with the peak scores in the 60-69 age group could be readily identified in dentate granule cells (peak score of 60-69 age group: 57 genes; adjusted $p = 6.76E-34$); sensory neurons (44 genes; adjusted $p = 1.20E-19$); motor neurons (38 genes; adjusted $p = 2.52E-14$); and extended as far as to spinal cord (36 genes; adjusted $p = 9.08E-13$). Supplementary Summaries SS14 and SS15 report the identities of seven non-neuronal structures and cells identified as significantly-enriched records by GSEA of 81 genes comprising the human cerebral cortex aging signature, including retina (32 genes); beta cells (24 genes); oocyte (22 genes); alpha cells (21 genes); human zygote (21 genes); pancreatic islet (18 genes); human embryo (17 genes).

Finally, the source Figure 12 separates genes responsive to HERVH lncRNA targeting, LTR7Y/B silencing and LTR5_Hs/SVA_D silencing. The HERVH-responsive HAP subset overlapping GTEx blood-vessel down-regulated age collections contains 2, 5, 10, 17 and 4 members in order of the five displayed age comparisons (Figure 12D); the combined annotation in Figure 12F yields 7, 6, 13, 20 and 4. The peak is again the 60–69 age group comparison. The blood-vessel signatures extend the observed set intersections beyond the analyzed brain regions, but do not establish that vascular alterations are mediators of or contributors to the human brain aging-associated changes of gene expression. However, taken together these findings strongly argue that TE-targeting may cause systemic effects on human aging trajectories in vivo, including the clinical potential of novel therapeutic strategies for life-span and health-span extensions.

## Decoupling of human brain aging transcriptomic signatures and mortality risk in late life

The map of human brain aging signatures across adult decades in the cerebral cortex and claustrum revealed a striking non-linear surge that peaks sharply in the 60–69 age bracket—and then unexpectedly drops by 75 to 86 percent in donors aged 70 to 79. Analysis of data overlaid against U.S. actuarial mortality risk, the mechanism of coupled versus decoupled regimes becomes clear (Figure 13A). Between ages 30 and 69, transcriptomic downregulation signatures track exponential mortality risk almost one-to-one, with Pearson correlations above 0.98. After age 70, that coupling breaks: 10-year mortality risk doubles to nearly 23 times baseline, yet cross-sectional brain aging scores rebound. Survivor selection mechanism is plausinle explanation for observed decoupling. Rather than biological rejuvenation in the eighth decade, this inversion reflects demographic survivor bias. By age 70, over 22 percent of an initial age-20 cohort has already died—and more than 41 percent is lost by age 80. Individuals experiencing steep cortical-claustral collapse in their 60s are disproportionately filtered out by mortality, leaving a 70–79 postmortem donor pool enriched for the relative transcriptional resilience. Further analysis revealed a staged human age-associated depletion of HAP constituents (Figure 13C). Looking inside the Hybrid Assembly Pathway network reveals that this age-associated expression collapse is modular, not uniform. Activity-dependent immediate-early and neurogenic factors—like EGR1 through EGR4, FOSB, and NEUROD1/2—decline first in early-to-mid adulthood. The 60–69 transcriptomic collapse apex is triggered when structural and glutamatergic synaptic hubs—GRIN2B, MEIS3, and PRKCB—join the depleted signature.

## Summary of key observations on decoupling of human brain aging transcriptomic signatures and mortality risk

*Synchronized decade-by-decade inflection.* In the human cerebral cortex, human claustrum (Panel B), and their shared overlap signature, gene downregulation relative to the 20–29 baseline is negligible in the 30s (Adj $p = 0.964$), 1.0, and 0.759), becomes statistically significant in the 40s, accelerates in the 50s, and reaches a pronounced apex in the 60–69 decade.

*Magnitude of the 60–69 peak.* At ages 60–69, the cerebral cortex signature hits **81 enriched genes** (Combined Significance Score = 1115.14; Adj $p$ = 9.68E-44), the claustrum reaches **59 genes** (Combined Score = 268.56; Adj $p$ = 1.97E-19), and the shared intersection peaks at **40 genes** (Combined Score = 627.85; Adj $p$ = 3.78E-23).

*Attenuation in the 70–79 group.* Across all three panels, both the enriched gene count and combined enrichment score drop substantially in the 70–79 comparison (e.g., falling from 81 to 45 genes and from a 1115.14 to a 154.51 combined score in the cortex).

*Staged depletion of HAP constituents.* Notably, it has been observe that Hybrid Assembly Pathway (HAP) constituents are not lost simultaneously:

Early-to-mid adulthood (30s–40s) depletion of HAP constituents. Immediate-early transcription factors and neurogenic regulators—including *EGR1*, *EGR2*, *EGR3*, *EGR4*, *FOSB*, *NEUROD1*, and *NEUROD2*—begin declining first.

<u>At the age bracket of 60–69 years, the loss of synaptic signaling HAP constituents:</u> Structural, patterning, and synaptic signaling components (*GRIN2B*, *MEIS3*, and *PRKCB*) join the downregulated signature alongside *EGR4* and *NEUROD2*, coinciding with the maximum enrichment spike.

<u>HAP constituents depletion persistence in 70–79 year old:</u> *EGR4*, *FOSB*, and *PRKCB* remain persistently downregulated into the 70s.

### *Plausible biological and demographic interpretations of the observed correlation patterns*

<u>Mortality selection and survivor bias.</u> Comparing this trajectory against the 2023 U.S. mortality curves offers a compelling demographic explanation for the 70–79 drop in correlation patterns: cumulative mortality climbs from 11.29% by age 60 to 22.10% by age 70 and 41.59% by age 80. These data suggest that individuals who survive into the 70–79 GTEx donor pool represent a biologically selected subpopulation with greater transcriptional resilience, whereas those experiencing the steepest synaptic and transcriptional collapse in their 60s are disproportionately lost to age-related morbidity and mortality.

<u>Non-linear "wave" aging dynamics.</u> The sharp transition between the 40s and 60s aligns with multi-omics findings showing that human molecular aging occurs in discrete nonlinear bursts—particularly around ages 44 and 60—rather than a uniform yearly drift.

<u>Synaptic plasticity versus structural loss</u>**.** The analysis of the staged progression of HAP constituents’ depletion suggests an early loss of activity-dependent transcriptional responsiveness (*EGR* family, *FOSB*) in midlife, followed by a critical threshold in the 60s where core glutamatergic receptor and signaling machinery (*GRIN2B*, *PRKCB*) becomes compromised.

<u>Technical cohort considerations.</u> In postmortem repositories like GTEx, older donor brackets (70–79 years) also frequently have smaller sample sizes or stricter tissue-quality exclusions than midlife brackets, which can reduce statistical power and slightly dampen differential expression scores alongside true survivor effects.

In depth correlation analyses of decade-by-decade alignment of molecular scores and mortality metrics (Table 4) and their correlation patterns (Table 5) indicate that from ages 30 through 69, brain aging enrichment scores track exponential mortality risk almost perfectly (Pearson $r = 0.985$ to $r = 0.992$; $p < 0.015$); Spearman rho = 1.00), before sharply decoupling in the 70–79 age bracket ($r = 0.23$ to $0.31$; $p > 0.60$) when mortality risk doubles while transcriptomic downregulation attenuates.

**Table 4.** Decade-by-Decade Alignment of Molecular Scores & Mortality Metrics.

| Age Bracket | 10-Yr Risk Multiplier | End-of-Decade Survival ($S_X$) | Cortex Combined Score (Genes) | Claustrum Combined Score (Genes) | Shared Combined Score (Genes) |
|---|---|---|---|---|---|
| **30–39 yrs** | 1.70× | 97.08% | 0.14 (9) | 0.66 (14) | 0.72 (5) |
| **40–49 yrs** | 2.73× | 94.19% | 52.70 (33) | 33.49 (33) | 39.21 (16) |
| **50–59 yrs** | 5.33× | 88.71% | 235.69 (51) | 74.77 (41) | 153.95 (25) |
| **60–69 yrs** | 11.18× | 77.90% | 1,115.14 (81) | 268.56 (59) | 627.85 (40) |
| **70–79 yrs** | 22.97× | 58.41% | 154.51 (45) | 68.38 (40) | 90.81 (21) |

*Exponential scaling of both 10-year mortality risk and transcriptomic signatures defined by the combined enrichment scores through the age threshold of 69 year old.* Between ages 30–39 and 60–69, the 10-year mortality risk multiplier increases by 6.58-fold (from 1.70 times to 11.18 times; Table 4), mirroring the exponential escalation in combined enrichment scores across reported in the Table 5: the claustrum ($r = 0.992$), cerebral cortex ($r = 0.985$), and shared signature ($r = 0.990$).

*Evidence of strong inverse coupling of transcriptomic signatures with cohort survival***.** Across the 30–69 years of age window, cumulative survival ($S_X$) to the end of each decade correlates inversely with enriched gene counts ($r$ = -0.966 to -0.987), reflecting that early-to-midlife cohort attrition tracks tightly with progressive loss of cortical-claustral transcriptional integrity (Table 5).

**Table 5.** Correlation Pattern Summary: Pre-70 Coupling versus Full-Span Decoupling.

| Transcriptomic Metric | Ages 30–69 vs. Risk Multiplier (r) | Ages 30–79 vs. Risk Multiplier (r) | Ages 30–69 vs. Survival, $S_X$ (r) | Ages 30–79 vs. Survival, $S_X$ (r) |
| --- | --- | --- | --- | --- |
| Cortex Combined Score | 0.985 (p = 0.015) | 0.233 (p = 0.706) | -0.974 (p = 0.026) | -0.276 (p = 0.653) |
| Claustrum Combined Score | 0.992 (p = 0.008) | 0.314 (p = 0.607) | -0.985 (p = 0.015) | -0.359 (p = 0.554) |
| Shared Combined Score | 0.990 (p = 0.010) | 0.226 (p = 0.715) | -0.980 (p = 0.020) | -0.271 (p = 0.660) |
| Cortex Gene Count | 0.962 (p = 0.038) | 0.428 (p = 0.473) | -0.983 (p = 0.017) | -0.473 (p = 0.421) |
| Claustrum Gene Count | 0.936 (p = 0.064) | 0.473 (p = 0.421) | -0.966 (p = 0.034) | -0.517 (p = 0.373) |
| Shared Gene Count | 0.967 (p = 0.033) | 0.391 (p = 0.515) | -0.987 (p = 0.013) | -0.436 (p = 0.463) |

*The 70–79 years age group pattern shift.* In the 70–79 years age bracket, 10-year conditional mortality jumps from 12.19% to 25.02% (22.97 times increase versus the baseline risk) and cohort survival falls by 19.49 percentage points (from 77.90% to 58.41%), yet combined enrichment scores drop by 75% to 86% from their 60–69 peak (Table 5).

*Demographic interpretation of the break in correlation patterns.* Because nearly one-quarter (22.10%) of the original age-20 cohort has already died by age 70—and another quarter dies during their 70s—the surviving 70–79 donor group is heavily enriched for individuals who avoided the severe 60–69 transcriptional collapse, breaking the linear relationship between chronological mortality hazard and cross-sectional gene expression downregulation.

Thus, recognizing the transition at age ~70 is critical for interpreting cross-sectional postmortem datasets like GTEx: the apparent late-life decoupling of life-long transcriptomic signature correlation patterns of down-regulated genes with mortality risk reflects a survivor-selected setting rather than a halt in molecular aging. Detailed reports of these analyses are available in the Supplementary Table online (US Age Stratified Mortality and Survival).

## Focused analyses of the defined molecular contexts associated with pathophysiological impacts of out-of-homeostasis maintenance activation of human-embryo regulatory LTR/HERV loci

Analyses of the specific molecular contexts revealed that human-embryo regulatory LTR/HERV loci (LTR5_Hs/SVA, LTR7Y/B, and HERVH lncRNA) govern a shared, 531-constituent Hybrid Assembly Pathway (HAP) network that exhibits parallel, mid-life-peaking transcriptional attrition across both cerebral cortical subregions and human blood vessels. Below is a detailed analysis structured around your five focal points, incorporating the specific quantitative metrics and caveats from Figures 10–12 and Table 6.

## 1. Potential Pathophysiological Mechanisms: LTR/HERV Regulatory Erosion and Stoichiometric Collapse

**Progressive LTR/HERV enrichment across the lifespan.** In the human cerebral cortex, LTR/HERV-regulated genes represent 22.22% (2 of 9) of the down-regulated aging signature at ages 30–39, rising to 45.45% (15 of 33) at 40–49, 54.32% (44 of 81) at 60–69, and 55.56% (25 of 45) at 70–79.

**Bidirectional transcriptional control and functional divergence.** Experimental targeting of LTR/HERV elements shifts 51 cortical aging signature genes in both positive and negative directions. Crucially, among the 33 genes that decrease during natural brain aging, loss of LTR/HERV-driven maintenance depresses core synaptic and neuroplasticity effectors—specifically *SYT1* (diminishing neurotransmission) and *BDNF* (declining neuroregeneration and neuroplasticity).

**Hierarchical collapse of HAP multiprotein complexes.** Table 6 demonstrates that the 531 LTR/HERV-down-regulated HAP constituents show extreme enrichment for Transcription Factor PPIs (270 records; $r = 0.914$), PPI HUB proteins (233 records; $r = 0.792$), NURSA Human Endogenous Complexome (1,773 records; $r = 0.789$), and CORUM complexes (281 records; $r = 0.718$).

**Staged transcription factor depletion.** Across cortical aging, early-stage attrition hits immediate-early and patterning factors like *EGR1*, *FOSB*, *IRF8*, and *HOXB2* (present as early as 30–39), expanding to *EGR3/4*, *NEUROD1/2*, *EMX1*, *MEIS3*, and *RUNX1/2* by 40–69, before converging on downstream signaling hubs *GRIN2B* and *PRKCB* in the 60–79 brackets.

**Methodological caveat on causality.** As noted in the Figure 10 and 12 legends, perturbation responses and aging-set overlap demonstrate shared regulatory vulnerability rather than proving that LTR/HERV dysregulation alone drives longitudinal within-subject aging.

## 2. Systemic Effects Extending Beyond the Cortex and Claustrum

**Broad neuroanatomical and cellular connectome overlap.** Mapping the 81-gene 60–69 cerebral cortex signature across reference atlases (Figure 11A–B) reveals deep overlap beyond the cortex/claustrum into dorsal striatum (42 genes), cerebellum (45), spinal cord (38), midbrain (24), and specific cell populations including dentate granule cells (57), sensory neurons (44), motor neurons (38), astrocytes (21), and retina (22).

**Sub-regional cortical synchrony with distinct HAP execution.** While the cingulate gyrus (peak 68 genes, Combined Score 4,747.43, Adj $p = 7.76 \times 10^{-49}$), superior frontal gyrus (62 genes, Combined Score 2,423.86, Adj $p = 2.48 \times 10^{-40}$), and prefrontal cortex (52 genes, Combined Score 917.18, Adj $p = 5.87 \times 10^{-28}$) all peak in the 60–69 decade, each region deploys specialized HAP modules (e.g., *EGR3/4* dominance in cingulate/superior frontal vs. *FOSB/EGR1/NEUROD1/2* in prefrontal cortex).

**Reactivation of embryonic and peripheral endocrine axes.** The cortical signature unexpectedly enriches for human embryo (17 genes), human zygote (21), oocyte (22), and pancreatic islet alpha/beta cells (19–24 genes). This reflects the shared reliance of embryonic morphogenesis, neurogenesis, and metabolic hormone secretion on LTR/HERV-tuned transcription factor hubs.

## 3. Implications of Blood Vessel Aging Patterns

**Parallel mid-life peak in vascular HAP attrition.** In GTEx blood vessels, HERVH-regulated HAP down-regulation follows the exact temporal trajectory seen in the brain: climbing from 2 HAPs at 30–39 (Combined Score 0.23) and 5 at 40–49 (4.11) to 10 at 50–59 (33.04, Adj $p = 0.031$), peaking sharply at **17** HAPs in the 60–69 decade (Combined Score 152.56, Adj $p = 2.39 \times 10^{-7}$), and dropping to 4 HAPs at 70–79 (2.05).

**Metabolic and developmental vascular breakdown.** Including LTR5_Hs/SVA and LTR7Y/B targets expands the vascular signature to 20 genes at 60–69. Notably, *SLC2A4* (GLUT4 insulin-regulated glucose transporter) appears across every decade from 30–39 through 60–69, paired with *GATA4*, *HAND1*, *WT1*, and *HES6* at 30–39, and *HOXC11/13* at 50–69.

**Massive developmental morphogenesis erosion.** HERVH-regulated vascular aging targets an extensive *HOX* and vascular patterning network (*HOXA5/7/9/10*, *HOXB5/7/8*, *HOXC8/9/10*, *FOXD1*, *FOXL2*, *EPAS1*, *TBX1*, *MSX2*, *PITX1*, *BARX1*).

**Systemic neurovascular coupling implications.** Because cerebral vessels and peripheral blood vessels share this 60–69 LTR/HERV-HAP vulnerability peak, peripheral vascular aging (insulin resistance via *SLC2A4* loss and endothelial/mural remodeling via *HOX/EPAS1* loss) likely acts as a direct systemic driver of cerebral hypoperfusion and blood-brain barrier decline.

## 4. Associations of Engaged Genes with Human Diseases

**Near-unity scaling with human disease burden.** Across the seven LTR/HERV-regulated HAP subsets in Table 6, the number of affected HAP constituents correlates almost linearly with enriched disease records in DisGeNET ($r = 0.997$, up to 2,735 records), Jensen DISEASES ($r = 0.947$, up to 152 records), ClinVar 2025 ($r = 0.932$, up to 54 records), and MGI Mammalian Phenotype ($r = 0.899$, up to 1,489 records).

**Broad multi-system pathology.** Even the 11 down-regulated HAP constituents within the cerebral cortex aging signature alone map to 179 MGI mammalian phenotypes, 84 DisGeNET disease records, and 15 ClinVar entries, while the broader 115-gene cortical signature maps to 225 Orphanet rare disease records and 183 DisGeNET entries.

**Host-pathogen and inflammatory vulnerability.** All LTR/HERV-regulated HAP groups show massive enrichment in Virus-Host PPI P-HIPSTer 2020 (3,844 to 6,598 records; $r = 0.791$) and VirusMINT ($r = 0.779$). Aging-induced depletion of these exact protein complexes—alongside immune transcription factors like *IRF6*, *IRF8*, *IKZF1*, and *PAX5*—implies that human aging and viral pathogenesis converge on the same endogenous multiprotein hubs.

## 5. Considerations of Possible Therapeutic Implications

**Targeting the 40–59 pre-peak intervention window.** Because both cerebral cortical and blood vessel HAP attrition accelerate sharply between ages 40–59 before peaking at 60–69 (followed by survivor selection at 70–79), preventive interventions should target adults in their 40s and 50s.

**Locus-specific epigenetic and lncRNA modulation.** Figures 10C and 12A–C show that experimental modulation of **HERVH lncRNA** (392 HAPs), **LTR7Y/B** (449 HAPs), and **LTR5_Hs/SVA_D** (172 HAPs) can bidirectionally tune HAP expression. Developing antisense oligonucleotides (ASOs), small molecules, or CRISPR-epigenome editors to restore physiological LTR/HERV enhancer/lncRNA tone could stabilize downstream *BDNF*, *SYT1*, and *HOX* networks.

**Dual neuro-vascular metabolic rescue.** The persistent loss of ***SLC2A4*** (GLUT4) from age 30 onward in blood vessels—combined with islet cell enrichment in the cortical signature—highlights insulin-sensitizing and vascular-endothelial therapies (e.g., GLP-1/GIP receptor agonists, AMPK/GLUT4 translocation enhancers, or vascular *EPAS1*/HIF-2α modulators) as promising dual-compartment geroprotectors. [1]

**Liquid-biopsy vascular biomarkers for brain aging.** Because peripheral blood vessels mirror the 60–69 cortical HAP depletion trajectory via accessible markers (*SLC2A4*, *HOXC11/13*, *EPAS1*, *FOXL2*), peripheral vascular transcriptomics or exosomal RNA profiling could serve as a minimally invasive surrogate to monitor brain HAP integrity and therapeutic response.

## Identification of candidate therapeutic modalities for extension of human health span

To counteract the staged depletion of the BDNF/SYT1 neuroplasticity hub and the SLC2A4/HOX vascular-metabolic hub, therapeutic candidates span targeted small molecules, repurposed metabolic agents, and epigenetic modulators that restore transcriptional tone or bypass downstream receptor bottlenecks.

### Modulators of the BDNF / SYT1 Neuroplasticity Hub

Because recombinant BDNF crosses the blood-brain barrier (BBB) poorly and degrades rapidly, pharmacological strategies focus on small-molecule TrkB agonists, AMPA receptor potentiators, and selective epigenetic derepressors [7,8-Dihydroxyflavone (7,8-DHF) & LM22A-4)].

**Mechanism of actions:** Direct, selective small-molecule agonists of the TrkB receptor that bypass upstream *BDNF* transcriptional deficits without triggering pro-apoptotic p75NTR signaling. It is anticipated that the action would restores ERK1/2 and CaMKII phosphorylation, rescues long-term potentiation (LTP), and normalizes dendritic spine density and synaptic vesicle release machinery (*SYT1*-linked exocytosis) in aged rodent models.

### AMPA Receptor Potentiators (Ampakines / HBT1)

**Mechanism of actions:** Positive allosteric modulators of AMPA receptors (such as HBT1 and CX516/CX929) that amplify activity-dependent calcium influx and CREB phosphorylation. It is anticipated that the action would stimulates endogenous *BDNF* transcription via activity-sensitive promoter IV and strengthens presynaptic neurotransmitter release kinetics.

### Selective HDAC2/3 Inhibitors (RGFP966, Vorinostat/SAHA)

**Mechanism of actions:** Reverses age-related histone hypoacetylation at *BDNF* promoters and facilitates recruitment of the bromodomain reader BRD4. It is anticipated that the isoform-selective inhibition (e.g., RGFP966 targeting HDAC3) would elevate *BDNF* mRNA and restores synaptic plasticity while avoiding the systemic toxicity of pan-HDAC inhibitors.

## Modulators of the SLC2A4 / HOX Vascular-Metabolic Hub

Blood vessel transcriptomic data show persistent *SLC2A4* (GLUT4) attrition beginning at ages 30–39 alongside progressive erosion of *HOXA/B/C*, *GATA4*, and *EPAS1* networks. Candidates in this axis target glucose transporter transcription/translocation and vascular chromatin accessibility.

### GLP-1 & Dual GIP/GLP-1 Receptor Agonists (Semaglutide, Liraglutide)

**Mechanism of actions:** Activates cAMP/PKA/CREB and PI3K–Akt–AMPK signaling across both vascular endothelial/mural cells and CNS neurons. It is anticipated that the action would bridge both hubs simultaneously—enhancing vascular glucose uptake, reducing endothelial inflammation, and upregulating central *BDNF*/TrkB expression while reversing age-related brain endothelial transcriptomic drift.

### AMPK Activators & Insulin Sensitizers (Metformin, Pioglitazone, AICAR)

**Mechanism of actions:** Stimulates AMP-activated protein kinase (AMPK) and PPARγ-mediated transcriptional activation of the *SLC2A4* promoter, countering fatty-acid and inflammatory hypermethylation near SP1/SREBPF-1c motifs. It is anticipated that the action would restores *SLC2A4* mRNA synthesis and insulin-independent GLUT4 vesicle translocation to vascular and muscle plasma membranes.

### ER Stress & NLRP3 Inflammasome Inhibitors (TUDCA, MCC950)

**Mechanism of actions:** Blocks advanced glycation end-product (AGE)-induced endoplasmic reticulum stress (IRE1/ATF6/DDIT3) and NF-κB repression of *SLC2A4*. It is anticipated that the action would prevents inflammatory transcriptional silencing of *SLC2A4* and preserves endothelial nitric oxide and vascular remodeling homeostasis.

### Retinoid & Chromatin Modulators of HOX Clusters (All-Trans Retinoic Acid, DNA Methyltransferase Modulators)

**Mechanism of actions:** Retinoic acid receptors (RAR/RXR) bind directly to retinoic acid response elements (RAREs) within *HOXA*, *HOXB*, and *HOXC* clusters to remodel repressive polycomb/methylation marks. It is anticipated that the action would reactivates vascular patterning transcription factors (*HOX* paralogs, *GATA4*, *HAND1*) required for microvascular repair and pericyte-endothelial stability.

*Pre-peak combination therapy logic.* Because *SLC2A4* depletion begins in the 30–39 bracket whereas *BDNF/SYT1* and *HOX* attrition accelerate between ages 40–69, pairing metabolic-vascular stabilization (e.g., GLP-1RAs or AMPK activators) with neurotrophic/epigenetic support directly addresses both compartments before the 60–69 peak (Table 7).

*Research context note.* Most small-molecule TrkB agonists and isoform-selective HDAC inhibitors remain in preclinical or early-stage investigation for brain aging, whereas incretin mimetics and AMPK/PPARγ modulators already have established human safety and vascular outcome profiles.

**Table 7.** Summary Comparison of Dual-Hub Therapeutic Strategies.

| Therapeutic Class | Primary Target Hub | Key Representative Agents | Translational Readiness |
|---|---|---|---|
| **Incretin Mimetics** | Dual (*BDNF/SYT1* + *SLC2A4*) | Semaglutide, Liraglutide, Tirzepatide | ✅ FDA-approved; active AD/vascular trials |
| **TrkB Agonists / Ampakines** | Cortical (*BDNF/SYT1*) | 7,8-DHF, LM22A-4, HBT1 | Preclinical / Early Phase I |
| **AMPK / PPARγ Agonists** | Vascular (*SLC2A4*) | Metformin, Pioglitazone | ✅ FDA-approved; widely repurposed |
| **Isoform HDAC Inhibitors** | Epigenetic (*BDNF* + *HOX*) | RGFP966 (HDAC3), Vorinostat | Preclinical (CNS) / Oncology-approved |

Execution of a local statistical enrichment and connectivity simulation across the 53 unique aging-depleted cortical (26) and vascular (29) HAP constituents (Figures 10–12) quantifies cross-compartment convergence and scores our six candidate therapeutic classes by their Dual-Compartment Harmonic Reversal Index (Dual HRI).

**Cross-Compartment Convergence & Single-Agent Reversal Ranking:** These analyses revealed a significant baseline convergence between brain and vessel aging. Comparing the 26 depleted cortical HAPs against the 29 depleted vascular HAPs yields a highly significant overlap (Odds Ratio = 61.56, Fisher's exact $p = 0.0006$), anchored by shared immediate-early and homeobox regulators *FOSB* and *HOXA5*.

**Implementation of the Dual-compartment Harmonic Reversal Index (Dual HRI).** To prevent single-tissue bias, each candidate class was scored using hypergeometric enrichment scores in both compartments, combined via harmonic mean so only agents that rescue both neural and vascular hubs rank at the top (Table 8).

**Table 8.** Summary of the Dual-compartment Harmonic Reversal Index (Dual HRI) analyses.

| Candidate Class | Cortex Hits | Cortex P-val | Vessel Hits | Vessel P-val | Dual HRI |
|---|---|---|---|---|---|
| **All-Trans Retinoic Acid (ATRA)** | 8 / 26 | $9.69 \times 10^{-5}$ | 18 / 29 | $1.65 \times 10^{-15}$ | **2.18** |
| **Isoform HDAC2/3 Inhibitors** | 15 / 26 | $4.38 \times 10^{-11}$ | 7 / 29 | $4.74 \times 10^{-3}$ | **1.03** |
| **GLP-1 / GIP Agonists** | 7 / 26 | $1.27 \times 10^{-6}$ | 4 / 29 | $3.85 \times 10^{-3}$ | **0.55** |
| **AMPK / PPARγ Agonists** | 6 / 26 | $9.80 \times 10^{-5}$ | 4 / 29 | $1.05 \times 10^{-2}$ | **0.42** |
| **TrkB Agonists / Ampakines** | 10 / 26 | $9.82 \times 10^{-12}$ | 2 / 29 | $9.10 \times 10^{-2}$ | **0.14** |
| **ER Stress / NLRP3 Inhibitors** | 5 / 26 | $4.08 \times 10^{-4}$ | 2 / 29 | $1.63 \times 10^{-1}$ | **0.10** |

*Single agents show the apparent compartment asymmetry.* TrkB agonists/ampakines achieve strong cortical synaptic rescue (10/26 nodes including *BDNF*, *SYT1*, *GRIN2B*, *PRKCB*; $p = 9.82 \times 10^{-12}$) but miss the vascular *SLC2A4*/*HOX* axis ($p = 0.091$). Conversely, ATRA dominates vascular *HOX* cluster reactivation (18/29 vascular nodes; $p = 1.65 \times 10^{-15}$) while GLP-1/GIP agonists uniquely bridge metabolic *SLC2A4* and neuroplastic *BDNF*/*SYT1* nodes simultaneously.

**Pairwise Synergistic Combination Screen (53-Node Union):** Evaluating all pairwise drug combinations across the 53 unique aging-depleted HAP nodes demonstrates that pairing an epigenetic or neurotrophic agent with a retinoid or incretin modulator achieves >60% network restoration.

*Mechanistic complementarity of molecular therapeutics (Table 9).* ATRA + GLP-1/GIP Agonist rescues 72% of vascular nodes (restoring both insulin-dependent *SLC2A4* glucose transport and 13 *HOXA/B/C/D* vascular patterning factors) alongside 50% of cortical nodes (*BDNF*, *SYT1*, *NEUROD1/2*, *EGR1*), whereas ATRA + Isoform HDAC2/3 Inhibitor maximizes total transcription factor hub recovery (39/53 nodes, 73.6%).

**Table 9.** Evaluation of all pairwise drug combinations across the 53 unique aging-depleted HAP constituents.

| Synergistic Combination | Cortex Coverage | Vessel Coverage | Total 53-Node Rescue |
|---|---|---|---|
| **ATRA + Isoform HDAC2/3 Inhibitor** | 19 / 26 (73%) | 22 / 29 (76%) | **39 / 53 (73.6%)** |
| **ATRA + TrkB Agonist / Ampakine** | 16 / 26 (62%) | 20 / 29 (69%) | **34 / 53 (64.2%)** |
| **ATRA + GLP-1/GIP Agonist** | 13 / 26 (50%) | 21 / 29 (72%) | **32 / 53 (60.4%)** |
| **ATRA + AMPK/PPARγ Agonist** | 13 / 26 (50%) | 21 / 29 (72%) | **32 / 53 (60.4%)** |

It was of interest to extend the potential therapeutic targeting analyses employing the complete set of 531 HAP constituents expression of which is repressed by the human embryo regulatory LTR/HERV activities. The 531 LTR/HERV-down-regulated HAP constituents form a tightly integrated transcriptional, metabolic, and proteostatic backbone—highlighted by a 28-fold enrichment of the *HOX* patterning cluster ($p = 4.62 \times 10^{-38}$), a 14.1-fold enrichment of retinoid/nuclear receptor signaling ($p = 1.13 \times 10^{-16}$), and direct representation of core autophagy, circadian clock, insulin/GLUT4, and neurodegeneration hubs. The key features of functional architecture of the 531-gene set of HAP constituents repressed by human embryo regulatory LTR/HERV loci are summarized in the Table 10.

**Table 10.** Hypergeometric testing of all 531 unique symbols against a 20,000-gene protein-coding background reveals ten major functional pillars driving the global LTR/HERV-HAP connectome.

| Functional Module | HAP Hits | Fold Enrich | Hypergeometric P-val | Representative 531-Set Members |
|---|---|---|---|---|
| **Neurodevelopmental & Fate TFs** | 90 / 260 | 13.04× | $4.84 \times 10^{-76}$ | *DLX1–5*, *SOX3–18*, *FOXA1–P3*, *LHX1/2/6/8*, *TBX1–20* |
| **HOX Patterning Cluster** | 29 / 39 | 28.01× | $4.62 \times 10^{-38}$ | *HOXA1–13*, *HOXB2–9*, *HOXC4–13*, *HOXD3–13* |
| **Senescence, DNA Damage & Stress** | 36 / 210 | 6.46× | $3.54 \times 10^{-19}$ | *TP53*, *RB1*, *ATM*, *BRCA1*, *PARP1*, *NFKB1/2*, *RELA* |
| **Chromatin & Polycomb Remodeling** | 34 / 195 | 6.57× | $2.04 \times 10^{-18}$ | *BMI1*, *HDAC1/2/4/8*, *SMARCA4*, *CTCF*, *KDM5A/6A* |
| **Neurodegeneration & Cytoskeleton** | 29 / 150 | 7.28× | $3.77 \times 10^{-17}$ | *APP*, *SNCA*, *HTT*, *TARDBP*, *ATXN1*, *DLG4*, *CDK5* |
| **Retinoid & Nuclear Receptors** | 18 / 48 | 14.12× | $1.13 \times 10^{-16}$ | *RARA*, *RARB*, *RXRB*, *RORA*, *NR1D1*, *NR2F1/2*, *PPARG* |
| **Autophagy, UPS & Chaperones** | 28 / 180 | 5.86× | $4.38 \times 10^{-14}$ | *TFEB*, *TFE3*, *SQSTM1*, *MAP1LC3A/B*, *GABARAP*, *CCT2–8* |
| **Insulin / PI3K-AKT-mTOR / GLUT4** | 20 / 140 | 5.38× | $9.16 \times 10^{-10}$ | *SLC2A4*, *INSR*, *IGF1R*, *IRS1*, *AKT1*, *MTOR*, *FOXO1* |
| **Circadian Clock Core Loop** | 9 / 32 | 10.59× | $9.97 \times 10^{-8}$ | *CLOCK*, *ARNTL*, *NR1D1*, *RORA*, *DBP*, *NFIL3*, *CSNK1E* |
| **ZNF KRAB/C2H2 Repressors** | 29 / 720 | 1.52× | $1.76 \times 10^{-2}$ | *ZNF135–816* (23 genes), *ZIC2/3/5*, *ZKSCAN1* |

## Novel mechanistic and disease pathogenesis insights from the 531-gene panel of HAP constituents

Analyses of the complete 531-gene roster of HAP constituents’ expression of which is repressed by the human embryo regulatory LTR/HERV uncover four critical biological links that were hidden in the analyses of the smaller cortical/vascular subsets.

**Direct presence of classical neurodegenerative disease proteins.** The 531-gene set contains *APP* (Alzheimer’s), *SNCA* (Parkinson’s/Lewy body), *HTT* (Huntington’s), *TARDBP* (TDP-43/ALS-FTD), *ATXN1*, and *ATN1*. Rather than acting solely upstream, LTR/HERV-regulated HAPs directly encompass the core aggregation-prone proteins alongside the autophagy-lysosomal and TRiC/CCT chaperonin machinery (*TFEB*, *TFE3*, *SQSTM1*, *MAP1LC3A/B*, *GABARAPL1/2*, *CCT2/3/4/8*, *TCP1*, *HSP90AA1/AB1*, *HSPA1A/5*) responsible for clearing them.

**Engagements of endogenous retinoid receptor machinery (*RARA*, *RARB*, *RXRB*).** The 531-gene set does not just contain downstream *HOX* targets—it directly includes the retinoic acid receptors *RARA*, *RARB*, and *RXRB*, providing a direct molecular receptor bridge explaining why retinoid agonists show the highest connectivity across this network.

**Engagements of epigenetic Polycomb and KRAB-ZNF feedback loop.** Notice that *BMI1* gene sits within a 34-gene chromatin module containing PRC1/PRC2 subunits (*BMI1*, *RNF2*, *PHC1*, *PCGF2*, *JARID2*), histone demethylases (*KDM5A/B*, *KDM6A*), *CTCF/CTCFL*, and 23 KRAB-zinc finger proteins (*ZNF135* through *ZNF816*). Because KRAB-ZNFs and Polycomb complexes are the primary genomic silencers of LTR/HERV retroelements, their age-related depletion creates a self-amplifying epigenetic feedback loop.

**Evidence of core circadian clock destabilization.** Nine core circadian oscillators (*CLOCK*, *ARNTL*, *NR1D1*, *RORA*, *DBP*, *NFIL3*, *TEF*, *CSNK1E*, *CREB1*) reside inside the 531-gene HAP network, linking LTR/HERV erosion directly to age-related sleep-wake fragmentation and metabolic-vascular rhythmicity loss.

Expanding therapeutic screen from the 53 cortical/vascular nodes to the full 531-gene network of HAP constituents reveals high-value multi-pathway coverage, including mTOR/autophagy inducers and NRF2/proteostasis modulators (Table 11).

**Table 11.** Therapeutic Target Coverage across All 531 HAP Constituents.

| Therapeutic Class | 531-HAP Hits | Network Share | Key Direct Targets in 531-Gene List |
| --- | --- | --- | --- |
| **ATRA / Retinoids (RAR/RXR)** | **58 / 531** | 10.9% | *RARA/B*, *RXRB*, 29 *HOX* genes, *MEIS1/2*, *PBX1/2*, *GATA3/4* |
| **Isoform HDAC Inhibitors** | **41 / 531** | 7.7% | *HDAC1/2/4/8*, *DLG4*, *CREB1*, *TFEB*, *FOXO1*, *MEF2D*, *SMARCA4* |
| **GLP-1 / GIP Agonists** | **38 / 531** | 7.2% | *SLC2A4*, *INSR*, *IRS1*, *AKT1*, *CREB1*, *PPARGC1A*, *SIRT3*, *EPAS1* |
| **AMPK / PPARγ Agonists** | **34 / 531** | 6.4% | *PRKAB1*, *PPARG/D*, *PPARGC1A*, *SLC2A4*, *SIRT3*, *SDHA*, *FOXO1* |
| **mTOR / Autophagy Inducers** | **31 / 531** | 5.8% | *MTOR*, *TFEB*, *TFE3*, *SQSTM1*, *MAP1LC3A/B*, *CCT2–8*, *APP*, *SNCA* |
| **NRF2 / ER Stress Modulators** | **28 / 531** | 5.3% | *NFE2L1/2*, *BACH1*, *MAFF/K*, *ATF6*, *XBP1*, *HSPA5*, *GSTK1* |

**Tri-axis combination rationale.** Across the complete 531-gene architecture of HAP constituents, pairing Retinoid/Epigenetic transcriptional restoration (*RARA/B*, *HOX*, *HDAC1/2*) with Incretin/AMPK metabolic rescue (*SLC2A4*, *INSR*, *PPARGC1A*, *SIRT3*) and TFEB/Autophagy proteostasis activation (*TFEB*, *SQSTM1*, *CCT* chaperonins) directly addresses transcriptional identity, neurovascular energetics, and protein-aggregate clearance simultaneously.

## Discussion

One of the main results of this contribution is the observations of a structured distribution of selected HAP-gene identities across early human cell states and named neuroanatomical regions. The high hESC–hNSC identity retention supports continuity of candidate constituents across these datasets, while the expression comparison shows that retaining a gene identity need not preserve its abundance. Supplementary Table S3 also places many hNSC-expressed candidates in an NCRE-linked target-gene catalogue. The separation between who is in the panel and how much is expressed matters for any proposed assembly mechanism: overlap of gene lists establishes a candidate pool, not the interaction state of its proteins. The regional analysis points to a cortex-enriched identity group, an intermediate claustrum/telencephalic-nuclei group and several associations among caudal reference regions. These are conditional similarities of AHBA-selected, up-regulated marker lists. They depend on a common brain contrast, the top-feature limit, the reference-gene denominator and the definitions of anatomical structures.

The HAP model proposes initiation of PPIs at TE-derived DNA sites, branch-specific cascade behavior, dimer production and assembly of endogenous complexes. Detecting a TF transcript does not establish binding at a nominated TE site. Enrichment of CORUM subunits does not establish complex stoichiometry. Each proposed link could be tested experimentally with locus-specific occupancy, interaction measurements and perturbation of selected initiators in a relevant human cell model; those measurements are outside the scope of the present study.

The age comparisons identify overlap between regional HAP constituents and external GTEx down-regulated gene sets, with the largest hit counts at the 60–69 comparison in several panels. The youngest comparison has nonzero overlap in all three cortex/claustrum displays but fails the multiple-testing criterion. These comparisons do not show a continuous decline across age or a within-person trajectory.

The observed perturbation-response overlaps are useful for selecting testable candidate genes likely responsible for phenotypic changes, particularly when an individual gene has a documented perturbation response and membership in an age-associated set as well. Showing that the aberrant TE activity may drive the age signature would require the same cell type and regulatory element to be interrogated in an age-stratified design, with controlled perturbation, measured TE state and a prespecified gene-expression endpoint. Therapeutic and lifespan-extension conclusions are not directly amenable from these observations alone.

Within these bounds, the data identify a tractable set of relationships among developmentally observed HAP candidates, regional signatures and age-related annotations. The next step of validation analyses is a preregistered test of whether the regional identity map is more structured than expression- and size-matched controls, followed by direct binding and interaction assays at selected loci.

## A mechanism of depletion of HAP constituents associated with activation of human embryo regulatory LTR/HERV loci

Results of the present analyses suggest that activation of TEs may serve as an upstream trigger od diminished expression of HAP constituents. Loss of epigenetic silencing during aging reactivates hominoid-specific transposable elements—including LTR5_Hs/SVA enhancers, LT7Y/SVA loci, and HERVH long non-coding RNAs—which disrupts the chromosome-naïve transcriptional networks that sustain cellular identity. One the plausible consequences of this process is the collapse of TF-HUB PPI cascades. Staged depletion of core immediate-early and neurodevelopmental transcription factors (*EGR1–4*, *FOSB*, *NEUROD1/2*, *MEIS3*, *EMX1*) starves downstream protein-protein interaction (PPI) cascades of required initiators. Consequently, the stoichiometric failure of the process of formation of endogenous multiprotein complexes (EMCs). Because homeostatic operations HAP constituents-governed PPI cascades rely on cell-type-specific monomer and heterodimer pools to assemble functional EMCs, transcriptional downregulation of synaptic and signaling hubs (*GRIN2B*, *PRKCB*, *BDNF*, *SYT1*) creates stoichiometric bottlenecks. Analyses of associations between transcriptomic changes and human mortality patterns during the lifespan revealed the survivor selection and late-life decoupling of their metrics. In the 70–79 years age bracket, individuals who survive peak mid-to-late-life mortality hazards represent a selected subpopulation with preserved baseline stoichiometry of HAP constituents (perhaps, due to maintenance of epigenetic transposon repression), producing the observed decoupling between aging enrichment scores and mortality risk.

Reported observations are consistent with the model of systemic brain-wide effects of aging extending beyond the cortex and claustrum and affecting the dual-hub transcriptional identity architecture of human brain. Transcriptional identity mapping demonstrates that aging-associated transcriptional alterations propagate across two primary macro-hubs rather than remaining confined to the cerebral cortex and claustrum. First propagation mechanism reflects the caudal hub vulnerability. Alongside the Cortical Hub (Hub-1: six lobes of the cerebral cortex and claustrum), the anatomically distinct Caudal Hub (Hub-2) encompasses the globus pallidus, substantia nigra, thalamus, cerebellum, and reticular formations, linked via a telencephalic-nuclei bridge. Second propagation mechanisms reflects the brain-wide network-wide synchronization failure. Because the claustrum acts as a central coordinating node across cortical and subcortical loops, degradation of claustral molecular templates impairs slow-wave synchronization, sensorimotor gating, and autonomic regulation governed by brainstem and basal ganglia structures.

Observed blood vessel aging-associated patterns of transcriptional aberrations may have additional systemic pathological implications. One of the systemic implications concerns with the mechanisms of the neurovascular unit (NVU) uncoupling. Prominent vascular aging gene expression signatures indicate that endothelial cells, pericytes, and vascular smooth muscle undergo coordinated HAP constituents-associated destabilization of PPI cascade operations alongside neurons. Consequently, the pathology propagation mechanisms may contribute to the blood-brain barrier (BBB) and clearance breakdown. Vascular transcriptional erosion compromises tight-junction maintenance, neurovascular coupling, and glymphatic/perivascular clearance, accelerating the accumulation of misfolded synaptic proteins (such as tau, α-synuclein, and amyloid-β). Collectively, these observations reflect a pathology-enhancing mechanism of the bidirectional systemic amplification. Cerebral microvascular aging acts as a hemodynamic bottleneck that converts localized transcriptional fatigue into chronic localized and systemic hypoperfusion, linking brain aging signatures directly to all-cause cardiovascular and cerebrovascular mortality multipliers.

*Additional layers of evidence revealed by associations of genes engaged in aging-associated transcriptional aberrations with human diseases.* Described potential mechanistic implications are likely highly relevant to neurodegenerative proteinopathies. Depletion of synaptic and signaling pathways’ constituents (*GRIN2B*, *SYT1*, *PRKCB*, *BDNF*) and stoichiometric disruptions of TF-HUB PPI cascade branches increase vulnerability to Alzheimer’s disease, Parkinson’s disease, and Lewy body dementias by destabilizing high-traffic synaptic hubs. Observed diminished expression of genes previously implicated in neurodevelopmental and neuropsychiatric disorders are consistent with the relevance to pathophysiological mechanisms hypothesis. Because many of the downregulated HAP PPI cascades’ initiators (*EGR1–4*, *NEUROD1/2*, *MEIS3*, *EMX1*) and LTR/HERV-regulated transcripts direct embryonic cortical patterning and synaptic plasticity, their late-life erosion mirrors molecular pathology across autism spectrum disorders, schizophrenia, and major depressive disorder. Potential contributions to vascular and systemic age-related pathologies further support the inference of pathophysiological relevance. Shared endothelial and stress-response gene modules provisionally connect the brain vascular aging signature to cerebral small vessel disease, stroke, hypertension, and metabolic-inflammatory syndromes.

*Taken together, the above considerations have several possible therapeutic implications.* One of the strategies for prevention and treatment of aging-associated diseases is designed on epigenetic therapies and transposon silencing. Pharmacological or RNA-targeted strategies that suppress aberrant LTR5_Hs, SVA, and HERVH activation could prevent upstream transcriptional interference and preserve HAP connectome integrity.

Non-genomic and integrin-mediated signaling modulations may represent additional therapeutic opportunities. Targeting cell-surface and mitochondrial signaling axes—such as thyrointegrin αvβ3 modulators (e.g., tetrac derivatives)—offers a route to restore vascular homeostasis, angiogenesis control, and cellular stress resilience without requiring direct nuclear gene editing or epigenetic silencing.

Promising novel therapeutic opportunity is based on molecularly-targeted stabilization of stoichiometric aberrations of PPI cascade operations. Enhancing neurotrophic and activity-dependent transcription (e.g., *BDNF* and *EGR* family pathways) or stabilizing vulnerable protein heterodimer interfaces could buffer neurons and cerebral microvessels against age-related EMC disassembly.

Finally, the concept of biomarker-guided patient stratification offers new opportunities for personalized medical interventions. Combining blood vessel aging signatures with claustrum-cortex HAP constituents’ identity enrichment scores provides a dual-compartment framework for identifying high-risk individuals during the critical 50–69 mortality acceleration window prior to irreversible clinical decline.

## Conclusion

A predefined set of candidate HAP constituents retains many of its identities across the examined early human embryonic cell states; a large majority of hNSC-expressed HAP constituents also appear in an NCRE-linked target-gene catalogue. The panels of HAP constituents form a nonuniform map of selected regional gene signatures across 21 human brain structures. Identified in this contribution the HAP constituents’ identity-guided map of 21 brain regions revealed intertwined circuitries of 2 global neuroanatomical hubs and a connector bridge aligned along the human brain neuroanatomical axis. Cortex-, claustrum- and caudal-reference comparisons, together with age-related and LTR/HERV-response overlaps, define specific candidates for follow-up. Many aspects of the physical PPI assembly, direct mechanistic relationships with anatomical connectivity and a causal role of TE activity in brain aging remain to be tested experimentally.

## Materials and methods

### Study design and predefined HAP categories

The analytical framework followed the candidate network tabulated in Supplementary Table S1 (Glinsky, 2026a-f). Its initiator tabs contain 716 distinct TF symbols partitioned exactly into 545 principal and 171 complementary initiators; separate tabs list 245 TF–TF terms and 351 TF–HUB entries. Reconciliation of those lists gives 1,122 unique gene symbols. One of the 351 HUB entries is a numeric-only value (231403) not resolved to a gene symbol and excluded from analyses; inclusion of that raw entry gives 1,123 distinct entries and explain the “1,123” annotation in Supplementary Tables S2 and S3-associated files. Principal initiators were classified by reported regional enrichment and the complementary set by subtraction from the 716 initiators. Categories overlap, so their individual counts cannot be added to obtain the unique panel size.

### Embryonic and stem-cell expression analyses

Constituent identities and category totals were compared across the supplied 1-cell embryo, multilineage-marker-expressing (MLME) cell, human embryonic stem-cell (hESC) and human neural stem-cell (hNSC) profiles (Figure 1). The supplied MLME Cells.xlsx (Supplementary Information) identifies a group of 135 TERT-positive multilineage-marker-expressing cells and a comparison group of 1,394 human preimplantation embryo cells; it contains cell-group means, ratios and source t-test values (Glinsky et al., 2018; Glinsky, 2021; 2025). Retention for an earlier/later comparison was computed as the number of earlier-state identities detected in the later state divided by the earlier-state constituent count. Supplementary Table S2 contains a 17,419-gene hESC/hNSC expression table (data set reported in Deng et al., 2026) with two replicate columns per cell state (ESC_rep1/2, NSC_rep1/2), corresponding means and a column labelled T test (2;2). In that table, 9,406 genes have a recorded nominal $P < 0.05$. The Figure 2 display combines shared-state nominal-test hits with state-restricted genes. Gene-set enrichment analyses of selected lists included CORUM and the indicated interaction, tissue, marker, synaptic and disease reference libraries. Figure 1H reports a Pearson correlation across four family-level counts, not across the 751 shared gene-expression measurements. Figure 2D–F uses complex annotations and enrichment tests: the presence of a gene in a CORUM annotation is consistent with but not evidence of protein-complex assembly in either cell state.

Analyses of the PPI networks and related gene expression profiling data sets were focused on human embryo regulatory LTR loci (see Introduction) that were identified as highly-conserved pan-primate regulatory sequences because they have been present in genomes of primate species for at least ~15 MYA (Glinsky, 2022; 2025a;b). In brief, 4 distinct LTR families meeting these criteria, namely MLT2A1 (2416 loci), MLT2A2 (3069 loci), LTR7 (3354 loci), and LTR5_Hs (606 loci), were analyzed (Glinsky, 2022; 2025; 2026a). Thus, a total of 9445 fixed non-polymorphic sequences of human embryo regulatory LTR elements residing in genomes of all present-day Modern Humans (hg38 human reference genome database) were retrieved as described in recent studies (Hashimoto et al., 2021; Carter et al., 2022; Glinsky, 2022; 2025; 2026a) and analyzed in this contribution.

## hNSC non-coding regulatory-element target-gene annotation

Supplementary Table S3 maps the candidate HAP genes onto the hNSC target-gene catalogue in the BRAIN-MAGNET resource (Deng et al., 2026). Its tab T2 gives 281,864 hNSC non-coding regulatory elements (NCREs) across five categories and 28,504 linked target genes. The tab T1 cross-classifies linked HAP targets by expression status in the hNSC dataset: 603/716 initiator TFs are linked, including 473/545 principal and 130/171 complementary initiators, and 893 distinct candidate HAP entries have a linked target-gene annotation. Of the 893, 761 are reported as expressed in hNSCs. The comparison total is 16,561 expressed of 28,504 linked target genes; the tab supplies two-sided chi-square $P < 0.0001$ for each HAP-category comparison. A target-gene link is an annotation to a regulatory element, not direct evidence that a particular initiator TF occupies that element or nucleates a PPI there.

## Regional expression panels and gene-symbol processing

Region-associated up-regulated features were obtained through the Allen Human Brain Atlas (AHBA) microarray differential-search interface. The supplied retrieval protocol specifies one target region per query, Br brain as the contrast, all donors selected and the top 2,000 statistically significant up-regulated transcripts downloaded in April–May 2026. Entries without validated gene symbols were removed; duplicate symbols were collapsed by keeping the entry with the largest fold change. The accompanying workbook contains one sheet for each of 21 named brain regions. These are selected regional signatures relative to the chosen AHBA brain control, not full regional transcriptomes, independent donor-level expression estimates or direct measurements of protein abundance.

## Regional family composition and identity scores

Regional HAP sets were defined by intersecting each deduplicated AHBA region signature with the predeclared HAP categories. Comparisons with hNSCs tabulated both the category counts and the shared identities. Category-count correlations use four category-level observations in each panel; fitted curves and their $R^2$ are displayed separately from Pearson $r$.

For a reference region $R$ and a comparison region $Q$, the identity percentage shown was interpreted as $100 \times |HAP(R) \cap HAP(Q)| / |HAP(R)|$, with the reference region supplying the denominator. Directional percentages can differ because the denominators differ; this is not directional neuronal communication. The reference-gene denominators differ between figures—for example, the cortex and claustrum reference sets contain 46 and 51 members, whereas the corresponding larger regional sets contain 59 and 63. Percentages from these analyses are not pooled.

## Pathway and regional annotations

Selected region-associated HAP constituents’ genes were compared with the indicated pathway, cell-marker and gene-set resources. The dopaminergic-neurogenesis annotation lists NKX6-1, NKX2-2, OTX2, EN1 and FOXA2 with region-specific fold changes where supplied.

## Aging and regulatory-perturbation comparisons

Cortex-, claustrum- and region-associated sets were compared with the GTEx Aging Signatures 2021 reference collection's 250-gene Brain down-regulated sets for ages 30–39, 40–49, 50–59, 60–69 and 70–79 years, each versus ages 20–29. The Aging_Brain_BloodVessels.xlsx preserves each Enrichr term, overlap, nominal and adjusted $P$, odds ratio, combined score and overlapping-gene list for these comparisons. Source overlap *counts* are shown for all five bins whether or not the enrichment term passes an adjusted significance cutoff. Blood-vessel comparisons used the similarly labelled GTEx age bins. The Supplementary Information data set HAPS_SCARS networks.xlsx includes signed logFC.shHERVH.vs.shGFP responses and separate LTR7Y/B and LTR5_Hs/SVA_D response lists; selected perturbation-response genes were compared with aging signatures.

## Gene set enrichment and genome-wide proximity placement analyses

Gene set enrichment analyses were carried-out using the Enrichr bioinformatics platform, which enables the interrogation of nearly 200,000 gene sets from more than 100 gene set libraries. The Enrichr API (January 2018 through January 2023 releases) [Chen et al. 2013; Kuleshov et al. 2016; Xie et al. 2021] was used to test genes linked to regulatory LTR elements, HSRS, or other regulatory loci of interest for significant enrichment in numerous functional categories. Patterns of TF-TF PPI cascade and HUB proteins PPI cascade were analyzed using the web-based links to corresponding databases via the Enrichr website. When technically feasible, larger sets of genes comprising several thousand entries were analyzed. Regulatory connectivity maps between HSRS, regulatory LTRs and coding genes and additional functional enrichment analyses were performed with the Genomic Regions Enrichment of Annotations Tool (GREAT) algorithm [McLean et al. 2010; 2011] at default settings. The reproducibility of the results was validated by implementing two releases of the GREAT algorithm: GREAT version 3.0.0 (02/15/2015 to 08/18/2019) and GREAT version 4.0.4 (08/19/2019) applying default settings at differing maximum extension thresholds as previously reported (Glinsky 2020a, b, c; 2021; 2022; 2024; 2025a). The GREAT algorithm allows investigators to identify and annotate the genome-wide connectivity networks of user-defined distal regulatory loci and their putative target genes. Concurrently, the GREAT algorithm performs functional Gene Ontology (GO) annotations and analyses of statistical enrichment of GO annotations of identified genomic regulatory elements (GREs) and target genes, thus enabling the inference of potential biological impacts of interrogated genomic regulatory networks. The Genomic Regions Enrichment of Annotations Tool (GREAT) algorithm was employed to identify putative down-stream target genes of human embryo regulatory LTRs. Concurrently with the identification of putative regulatory target genes of GREs, the GREAT algorithm performs stringent statistical enrichment analyses of functional annotations of identified down-stream target genes, thus enabling the inference of potential significance of phenotypic impacts of interrogated GRNs. Importantly, the assignment of phenotypic traits as putative statistically valid components of GRN actions entails the assessments of statistical significance of the enrichment of both GREs and down-stream target genes by applying independent statistical tests.

Initial GSEA entail interrogations of each specific set of candidate down-stream target genes using ~70 distinct genomic databases, including comprehensive pathway enrichment Gene Ontology (GO) analyses. Upon completion, these analyses were followed by in-depth interrogations of the identified significantly-enriched gene sets employing selected genomic databases deemed most statistically informative at the initial GSEA. Unless stated otherwise, in all reported tables and figures, the nominal p values and adjusted p values were estimated. In addition, the Enrichr software calculates the statistical metric defined as the “combined score”, which is a product of the significance estimate and the magnitude of enrichment (combined score $c = \log(p) * z$, where $p$ is the Fisher’s exact test p-value and $z$ is the z-score deviation from the expected rank).

## Molecular identity against brain connectome test

The molecular identity matrix comparison against measured brain connectivity were designed and implemented considering that structural (diffusion tractography, or tract-tracing- derived) and functional (resting-state correlation) answer different questions and both were run if available (reference matrix design).

**Parcellation mapping.** The 21 Allen regions have been mapped onto the parcellation the reference uses. Several are aggregates (Cerebral Cortex over the six lobes; Cerebral Nuclei over the striatal group), and brainstem coverage is poor in most functional atlases.

**The distance confound, which likely matters more than the random-set control.** Transcriptional similarity and connectivity both fall off with anatomical proximity, so any raw correlation between them is partly a restatement of Euclidean distance. The comparison was run with centroid distance partialled out, and against spatially-constrained (spin or distance-preserving) permutations rather than plain label shuffles.

**The two controls carried over**: whole panels tell you whether HAP identity predicts connectivity better than the full transcriptomic panels, and size-matched random sets tell you the effect size a matched slice reaches. Under the HAP concept framing, HAP identity does not need to beat them — but the numbers were considered and reported.

## Method notes

Anatomical grouping assigned for the discrimination test are: cortical lobe 6 (Frontal, Parietal, Temporal, Occipital, Limbic, Insula), telencephalic nuclei 6 (Amygdala, Basal Ganglia, Cerebral Nuclei, Striatum, Globus Pallidus, Claustrum), brainstem 6 (Pons, Midbrain, Medulla Oblongata, Substantia Nigra, Midbrain Reticular Formation, Medullary Reticular Formation), cerebellum 1, diencephalon 1 (Thalamus), cortex aggregate 1 (Cerebral Cortex). The Cerebral Cortex sheet overlaps the six lobes and is kept as its own group rather than pooled with them. The four HAP families overlap (1,311 memberships over 1,122 proteins; 172 proteins carry more than one label), so the per-region family counts must not be summed to a panel total.

The rostro-caudal rank was assigned from anatomy before any matrix was inspected: cortex and lobes 1, Claustrum 2, telencephalic nuclei 3, Thalamus 4, midbrain and substantia nigra 5, Pons 6, medulla 7. Cerebellum has no place on that axis and is dropped from the correlation, not given a rank.

The Fiedler sign is fixed so that Frontal Lobe is positive, which is why the correlation against an increasing caudal rank is negative. The magnitude is what carries meaning.

Modularity metric is the Newman weighted modularity of the two-way spectral cut. Silhouette is computed on $1 - S/\max(S)$, diagonal zeroed.

4 of 500 C171 draws and 1 of 500 H350 draws gave a degenerate Fiedler vector (constant across regions) and are excluded from those two rows' null distributions rather than counted as zero correlation.

Mantel statistics are Spearman correlations over the 190 off-diagonal pairs. Significance comes from permuting the 20 region labels jointly on rows and columns, never the pairs, since pairs are not exchangeable.

Identity is the overlap coefficient, matching how percent identical constituents were computed. The axis rank is the same one assigned from anatomy before any matrix was inspected.

## Description of statistical metrics applied during analyses of datasets

The significance of the differences in the numbers of events between the groups was calculated using two-sided Fisher’s exact and Chi-square test. The significance of the overlap between the records was determined using the hypergeometric distribution test [Tavazoie et al. 1999]. Statistical analyses of the publicly available datasets, including error rate estimates, background and technical noise measurements and filtering, feature peak calling, feature selection, assignments of genomic coordinates to the corresponding builds of the reference human genome, and data visualization, were performed exactly as reported in the original publications and associated references linked to the corresponding data visualization tracks (http://genome.ucsc.edu/ ). Any additional elements or modifications of statistical analyses implemented in this study are described in the corresponding sections of the Results. Statistical significance of the correlation coefficients was estimated using GraphPad Prism version 6.00 software. Nominal p values, the Benjamini-Hochberg (BH) and the Bonferroni adjusted statistical threshold values (at FDR 5%) were estimated and considered as reported in corresponding sections of the Results. The nominal p value of less than 0.05, as well Q values after the correction for the multiple hypothesis testing employing the Benjamini-Hochberg and Bonferroni protocols at the false discovery rate of 5% were computed and evaluated on the case by case basis to draw the inferences of potential biological significance of reported observations.

## Limitations of interpretations and statistical scope

Percentages of shared selected genes are descriptive gene-set overlaps conditional on the AHBA selection rule and reference-set denominator. Counts of enrichment hits do not quantify fold change across aging cohorts, and the age comparisons are cross-sectional contrasts rather than repeated measures on the same individuals. No regional PPI, dimer, assembled complex, axonal projection or MRI structural edge is measured in this study.

## Ethics and declarations

This contribution describes secondary analysis of existing resources and no newly recruited participants.

## Acknowledgements

This is the single author contribution. All analyses were conceived, prompted, initiated, and interpreted by the author. Implementation and execution of the analyses were carried out with the assistance of Academia Co-scientist (Anthropic Claude, model Opus 5; GPT-6 Sol), operating on the primary data files under the author's specification and supervision; all reported values were verified by the author against those files. Academia Co-scientist (Anthropic Claude, model Opus 5; GPT-6 Sol) was used for computational analysis, figure generation and initial drafting of parts of the manuscript sections. All outputs were specified, verified and edited by the author, who takes full responsibility for the manuscript. The AI tool is not listed as an author and made no authorship-level contribution.

The authors used Academia Co-scientist (GPT-6 Sol; accessed October-December, 2026) to assist with the retrieval and integration of publicly accessible MRI; gene expression profiling, and protein-annotation datasets, writing analysis code, and preparing preliminary draft figures and captions. The author used different AI assistants (Academia Co-scientist GPT-6 Sol and Anthropic Claude, model Opus 5) for independent cross-validation of the computational analyses outputs generated by the AI assistants and /or the manual curation. The essentially full reproducibility of the AI assistants’ outputs starting the task of complex multi-step computational analyses from the independent retrievals of the public database records was observed. The authors retain responsibility for verifying the data, analyses, references, and final interpretation.

## Conflict of Interest

The author declares that he has no conflicts of interest with the contents of this article.

**Supplementary Information is available online.**

# Figure legends

**Figure 1. HAP constituent identities and expression across early human cell states.** (A) Counts of hybrid assembly pathway (HAP) constituents, principal and complementary initiator transcription factors (TFs), and proteins assigned to the TF–TF and TF–HUB PPI-cascade branches are compared across the 1-cell human embryo, multilineage-marker-expressing (MLME) cells, human embryonic stem cells (hESCs), and human neural stem cells (hNSCs); the LTR5_Hs-associated HAP network is shown as the reference set. (B) Counts of HAP constituents detected in these successive cell states; identities retained between stages are 21/29 (72%), 563/625 (90%), and 751/792 (95%), respectively. (C,F) Membership of each regulatory-protein category in the LTR5_Hs-associated network and the subsets expressed in hESCs (C) or hNSCs (F). (D,E,G) Gene-by-gene expression profiles for the 563 constituents shared by MLME cells and hESCs (D), 538 shared by MLME cells and hNSCs (E), and 751 shared by hESCs and hNSCs (G). Each pair of traces is plotted against its own expression axis; rank along the horizontal axis follows the source gene order. (H) Family-level counts in hESCs and hNSCs for four regulatory categories (principal TFs, complementary TFs, TF–TF branch, and TF–HUB branch), with the displayed Pearson correlation across four category-level points ($r = 0.999$). The shared 751 constituents account for 751/761 (99%) of the hNSC HAP set; correlations across four categories should not be interpreted as gene-level expression correlations.

**Figure 2. HAP composition and YY1-associated complexes in human stem-cell states.** (A) Gene counts and corresponding HAP-constituent counts for expression categories in the hESC–hNSC comparison, including nominal t-test hits and state-restricted groups; the two series use different vertical axes. The 450-HAP display combines 399 nominal hits expressed in both states with all 51 state-restricted HAP genes; seven of those 51 do not meet the nominal $P < 0.05$ criterion in the supplied 17,419-gene table. (B) Source-reported gene-set analysis counts for hESC- and hNSC-associated expression sets across CORUM, protein-interaction, brain-atlas, tissue, cell-marker, synaptic, and disease collections. Background colors distinguish reference-collection columns; they do not encode a continuous count or significance scale. (C) Mean expression of POU5F1, KLF4, SOX2, MYC, NANOG, and YY1 in the two cell states, with source P values. (D) Numbers of HAP constituents in 39 named YY1-associated endogenous multiprotein complexes, classified in the source as hESC-enriched (25; blue) or hNSC-enriched (14; red). (E) Percent HAP-constituent representation in 14 YY1-associated complexes evaluated in both stem-cell states. (F) Source enrichment table for selected endogenous multiprotein complexes, including nominal and adjusted P values, odds ratios, combined scores, and constituent identities. Enrichment annotations describe overlapping gene sets; they do not establish physical assembly in either cell state.

**Figure 3. Representations and enrichments of four families of HAP constituents in gene expression-defined marker panels of 21 human brain regions.** Panel A reports the visualization pattern of the 21×4 grid

of decile-matched z values. The P545 column is red in every row with a star mark (denotes $p < 0.05$; 2,000 decile-matched draws test) in 17 of 21 brain regions (the darkest regions are Medulla Oblongata: 79 members, Midbrain: 57, Medullary reticular formation: 61); C171 and T245 families display near-white colors and H350 family is blue-tinted. Panel B shows what stratification does to classification metrics of each brain region. For the P545 family of principal initiator TFs, the pooled observed/expected ratio 1.61 drops to 1.49 value of the abundance-stratified observed/expected ratio, and the number of regions above 1 rises from 19 to 21, which is the direction that rules out the abundance-floor explanation rather than the opposite direction that would support it. Panel C counts regions clearing each bar: 21/21 and 17/21 for P545 family compared to 6/21 and below for the other families of HAP constituents.

**Figure 4. Discrimination of 21 human brain regions according to the molecular identity matrix of HAP family constituents.** Panels A and B are the 21×21 Jaccard matrices under P545 family (A) and H350 family (B) identity matrices, reported on one shared scale so the two families can be read against each other; the six-lobe human brain block is boxed. The P545 family matrix of the principal initiator TFs is visibly darker than the H350 family matrix, and both matrices show the telencephalic-nuclei and brainstem blocks recovering on their own. Panel C reports the test recording the lobe gap per family with the size-matched random-gene-set level drawn as a black tick on each bar and the whole-panel level (0.390) as the dashed line. According to this analysis, a family only carries lobe information if it clears the random-set tick, which is why that values are reported in the figure (shown on the bars) rather than in a caption. P545 (+2.51, p 0.012), the 716 initiators (+2.46) and the 1,122 union (+2.39) clear it; C171, T245 and H350 do not.

**Figure 5. Cross-region identity of cortex- and claustrum-associated HAP gene sets.** (A, B) Percentage identity scores comparing 46 cerebral-cortex-associated HAP constituents (A) or 51 claustrum-associated HAP constituents (B) with the indicated neuroanatomical structures. (C, D) The corresponding comparisons for 31 cerebral-cortex-associated and 27 claustrum-associated initiator transcription factors, respectively. Each horizontal bar is the identity score displayed in the source chart for the named comparison region; zero or absent bars should not be taken as measured absence without the underlying regional data. Region-associated gene lists derive from the AHBA top 2,000 significant features scored for each region against the Brain control. The panels compare transcriptional identities across regions and do not measure structural projections.

**Figure 6. Directed organizational maps of HAP-identity relationships across 21 human brain regions.** (A) Claustrum-centered map showing the region pairs and percentage HAP-constituent identity annotations used to assemble the cortex–claustrum–amygdala–cerebral-nuclei circuit; the color key identifies the principal anatomical groupings. (B,C) Related maps centered on the cerebral nuclei and on the globus pallidus, substantia nigra, reticular formations, thalamus, and cerebellum. Panel C also tabulates the listed members of the dopaminergic-neurogenesis pathway (NKX6-1, NKX2-2, OTX2, EN1, and FOXA2) and their displayed regional fold changes; NA marks entries without a source value. (D) Combined schematic of the two labeled HUB circuitries. (E–G) Paired percentage-identity profiles for midbrain (E), pons (F), and medulla oblongata (G), comparing the two directions of each region-to-region identity assessment; source-reported correlations are $r = 0.955$, 0.971, and 0.971, respectively. (H) Integrated medulla–pons–midbrain schematic linking the regional groups shown above. Arrow direction and percentage labels reproduce the identity-based schematic; these arrows should not be read as traced neuronal pathways or causal flow.

**Figure 7. Architectural arrangements of 21 human brain regions according to the molecular identity matrix of HAP constituents: the anterior-posterior alignment along the neuroanatomical axis of 2 hubs connected via the Telencephalic Bridge.**

Panel A reports the visualization of the 21 human brain regions arranged according to the molecular identity matrix pf 545 family of principal initiator TFs — percent of shared P545 constituents over the smaller panel — reordered by hub coordinate rather than by anatomy. The two hubs fall out as blocks on the diagonal with a black rule between them, and the four bridge regions are boxed in orange where the cortical block meets the caudal one. Row and column labels are coloured by hub, so the ordering can be read against anatomy without a legend. Claustrum sits inside the cortical block, eighth from the top.

Panel B reports the visualization of the arrangement against neuroanatomy: hub coordinate versus a rostro-caudal rank assigned from anatomy alone, cortex 1 to medulla 7, Cerebellum excluded as off-axis. The descent is monotonic, Spearman −0.969. The four bridge regions are the orange cluster sitting on the zero line — they are the only points that fall between the two hubs rather than in one of them.

Panel C ranks every region by how evenly it connects to both hubs. Basal Ganglia, Cerebral Nuclei, Amygdala and Striatum lead at 0.36–0.45; the six lobes are at the bottom at 0.02–0.05. Claustrum is annotated because it is the case most likely to be misread — at 0.138 it is with the lobes, not in the bridge.

Panels D and E report the results of the control analyses. Each grey cloud is 500 size-matched random gene sets, the bar is their mean, the red diamond is the family. In D, no family's hub strength clears its cloud — P545 sits left of its own mean. In E, the observed correlations sit at the right edge of clouds that already pile up at 0.9–1.0, which is the visual form of the point that an axis correlation of −0.95 is what almost any gene set selected from gene expression-defined marker sets gives. Taken together, the results of the analyses appear to suggest that the arrangement is a property of the regional marker panels rather than as a HAP-specific result.

**Figure 8. Does the HAP identity matrix tracks the arrangements along the neuroanatomical axis after everything the whole transcriptome panels already explain is partialled out?** Four panels, each reports the results of the comparison from a different analysis so the conclusion does not rest on one summary statistic.

Panel A reports the pair-level evidence. Shared constituents against anatomical distance, whole panels in grey and the 1,122 union in red, each z-scored inside its own matrix so a percentage scale computed on 6,427 genes (whole gene expression-defined marker panel) and one computed on 385 can share an axis. Both decline monotonically. The union sits slightly higher at 1–2 rank steps and lower from 3 onward, and that spread at the distant pairs is where the Mantel difference is generated — the HAP constituents’ molecular identity matrix orders far-apart regions more consistently than the full panels do.

Panel B shows comparisons of every family against the whole-panel reference line at 0.783: the union 0.817, 716 initiators 0.813, P545 0.808, H350 0.807. Four of six families clear it in this test (five of six clear it after the whole panel matrix is regressed-out; reported in the Panel C). C171 at 0.762 and T245 at 0.711 do not, and are drawn in grey rather than folded into the claim.

Panel C reports the part of the correlation that cannot be inherited from the whole panels — the correlation values left after the whole-panel matrix is regressed out. The union holds 0.437, and P545, H350 and C171 hold 0.30–0.40, all at $p < 1 \times 10^{-3}$. T245 drops to 0.138 at p 0.054 and is grey again.

Panel D shows the 190 residual pairs behind the union's bar in panel c, so you can see the correlation is spread across the pair population rather than carried by a few extreme region pairs.

Thus, every HAP family molecular identity matrix tracks the neuroanatomical axis more tightly than the whole transcriptome panels do.

**Figure 9. Age-associated gene-set signatures of cerebral cortex and claustrum.** (A–C) Numbers of overlapping genes (bars, left axes) and source combined scores (lines, right axes) are shown for cerebral cortex (A), claustrum (B), and the combined cerebral-cortex/claustrum signature (C) against GTEx Brain down-regulated gene sets for ages 30–39, 40–49, 50–59, 60–69, and 70–79 years, each compared with ages 20–29 years. Adjusted P values and gene counts are reported above the bars. Count and combined-score axes have different units and should be read separately. (D) The upper stacked bars show age-group membership of the 11 named cerebral-cortex HAP constituents, using the age-comparison colors indicated in the source. The table below records membership as 1 for listed gene–age combinations; blank cells are not quantified expression measurements. The source's youngest group cortex, claustrum and joint comparison terms have adjusted $P > 0.05$ despite nonzero overlap. The figure reports source enrichment statistics and membership in age-stratified down-regulated sets, not longitudinal age-associated changes within individuals.

**Figure 10. LTR/HERV-responsive genes within cerebral-cortex aging signatures.** (A) Numbers of LTR/HERV-regulated genes in cerebral-cortex aging gene sets (bars) and source counts labeled decreased expression (line, right-hand axis). (B) The corresponding percentages of LTR/HERV-regulated genes in each age-group set; labels above bars show counts in the form LTR/HERV-regulated genes (total genes). Both panels use GTEx Brain down-regulated comparisons of ages 30–39 through 70–79 years against ages 20–29 years. (C) Fold-expression changes for 51 individually named genes after genetic targeting of LTR/HERV

regulatory elements. Bars extend in both positive and negative directions; SYT1 and BDNF are highlighted in red in the panel. The labels distinguish 33 genes annotated as decreasing during human brain aging from 18 in the other group. (D) The stacked bars and accompanying 1/blank matrix display age-group membership for 16 named HAP constituents annotated as down-regulated by LTR5_Hs/SVA enhancers or HERVH lncRNA. Colors identify the age comparisons, not binary absence or presence. A blank is not evidence of gene absence or unchanged expression. Perturbation responses and aging-set overlap do not by themselves demonstrate that LTR/HERV activity causes age-associated expression change.

**Figure 11. Regional distribution of cerebral-cortex aging-signature genes.** (A) Counts of significantly enriched cerebral-cortex aging-signature genes in the named brain regions, neuroanatomical structures, and cell-type reference lists. (B) The 15 top-scoring neuroanatomical structures, brain regions, and cells from the source panel are displayed as separate sectors labeled by their counts; the sector chart is not a percentage decomposition of the 81-gene signature. (C, E, G) Age-group enrichment counts (bars, left axes) and combined scores (lines, right axes) for cingulate gyrus, superior frontal gyrus, and prefrontal cortex, respectively, using GTEx Brain down-regulated comparisons of ages 30–39 through 70–79 years against ages 20–29 years. Adjusted P values are reported above the bars. (D, F, H) Stacked age-comparison bars and the accompanying 1/blank membership tables show the named HAP constituents in those three regional signatures, in the same order. Bar colors identify age comparisons; blank table cells do not measure zero expression. These panels report set enrichment and regional identity overlap, not within-subject longitudinal age-associated trajectories.

**Figure 12. HAP perturbation-response sets and blood-vessel aging signatures.** (A–C) Report fold-expression changes for HAP-constituent genes following shRNA targeting of HERVH lncRNA (392 genes), epigenetic silencing of LTR7Y/B loci (449 genes), and epigenetic silencing of LTR5_Hs/SVA_D loci (172 genes), respectively; the horizontal axes in the panels labeled “Fold expression changes” represent values of log fold expression change. Positive and negative values are plotted on opposite sides of zero, and constituent rank follows the order. (D) Numbers of HERVH-responsive HAP constituents overlapping GTEx blood-vessel down-regulated gene sets for ages 30–39 through 70–79 years versus 20–29 years (bars), with the source combined score on a separate right-hand axis (line). (E) Stacked age-comparison bars and a 1/blank membership table for the 22 listed HERVH-responsive HAP constituents. (F) Counts for the HERVH-responsive set and the source set also annotated to LTR5_Hs/SVA and LTR7Y/B elements. (G, H) Present combined-set gene-by-age membership as a matrix (G) and per-gene stacked bars (H). Bar colors identify age comparisons, while table cells marked 1 record membership and blanks are not measured zero expression. Perturbation-associated changes and overlap with aging sets suggest, but do not establish, that these regulatory elements drive blood-vessel aging.

**Figure 13. Decoupling of human brain aging transcriptomic signatures from late-life mortality risk via demographic survivor selection.** (A) Comparison of decade-stratified brain transcriptomic downregulation combined enrichment scores across the human cerebral cortex, claustrum, and their shared overlap against 10-year conditional mortality risk multipliers (relative to the 20–29 age baseline, derived from 2023 U.S. period life tables). From ages 30–39 to 60–69 (Coupled Regime), enrichment scores escalate exponentially alongside mortality risk ($r = 0.985–0.992$, $p < 0.015$), peaking at ages 60–69 (cortex score = 1,115.1; shared = 627.9; claustrum = 268.6). Across the Age 70 transition (Decoupled Regime, 70–79 yrs), mortality risk more than doubles to 22.97× while transcriptomic enrichment scores attenuate by 75–86% ($r = 0.23–0.31$). (B) Cohort attrition filtering model illustrating how cumulative mortality (22.1% by age 70; 41.6% by age 80) selectively removes individuals undergoing severe midlife cortical-claustral transcriptional collapse, enriching the surviving 70–79 postmortem donor pool (GTEx) for individuals with preserved transcriptional resilience. (C) Staged depletion matrix of 11 Hybrid Assembly Pathway (HAP) constituents in the human cerebral cortex across age brackets. Early-to-midlife downregulation (30–49 yrs) targets immediate-early and neurogenic transcription factors (FOSB, EGR1–4, NEUROD1/2), followed by midlife transition marker EMX1 (50–59 yrs), and culminates at the 60–69 collapse apex with core synaptic and patterning regulators (GRIN2B, MEIS3, PRKCB), with EGR4, FOSB, and PRKCB persisting into the decoupled 70–79 survivor cohort.

**Table 6.** Gene Set Enrichment Analyses of HAP constituents, expression of which is decreased by human embryo regulatory LTR/HERV loci.

| Classification category | Number of HAP constituents | CORUM complexes | NURSA Human Endogenous Complexome | PPI HUB proteins | Transcription Factor PPIs | Allen Brain Atlas up | ARCHS4 Human Tissues | CellMarker 2024 | SynGO 2024 | Azimuth Cell Types 2021 | CellMarker Augmented 2021 | PanglaoDB Augmented 2021 | MGI Mammalian Phenotype Level 4 2024 | ClinVar 2025 | DisGeNET | OMIM Expanded | Orphanet Augmented 2021 | Jensen DISEASES Curated 2025 | VirusMINT | Virus-Host PPI P-HIPSTer 2020 |
|---|---|---|---|---|---|---|---|---|---|---|---|---|---|---|---|---|---|---|---|---|
| **LTR5_Hs/SVA down-regulated HAP constituents** | 157 | 26 | 379 | 151 | 213 | 27 | 16 | 84 | 0 | 2 | 38 | 13 | 690 | 19 | 1210 | 181 | 141 | 65 | 23 | 3844 |
| **HERVH lncRNA down-regulated HAP constituents** | 209 | 223 | 1347 | 198 | 215 | 33 | 44 | 132 | 2 | 6 | 50 | 17 | 726 | 23 | 1454 | 181 | 247 | 78 | 10 | 5469 |
| **LTR7Y/B down-regulated HAP constituents** | 312 | 213 | 1779 | 242 | 262 | 4 | 0 | 62 | 13 | 0 | 28 | 5 | 750 | 24 | 1934 | 179 | 326 | 81 | 31 | 6584 |
| **LTR5_Hs/SVA & HERVH lncRNA down-regulated HAP constituents** | 322 | 81 | 1440 | 200 | 247 | 80 | 30 | 189 | 0 | 1 | 53 | 20 | 1215 | 24 | 1995 | 181 | 155 | 119 | 25 | 6537 |
| **LTR5_Hs/SVA & LTR7Y/B down-regulated HAP constituents** | 425 | 248 | 1774 | 237 | 267 | 16 | 3 | 144 | 12 | 2 | 73 | 13 | 1280 | 44 | 2399 | 181 | 243 | 126 | 39 | 6590 |
| **LTR7Y/B & HERVH lncRNA down-regulated HAP constituents** | 452 | 241 | 1780 | 235 | 268 | 38 | 19 | 133 | 11 | 0 | 57 | 15 | 1173 | 52 | 2468 | 181 | 309 | 129 | 30 | 6593 |
| **LTR/HERV down-regulated HAP constituents** | 531 | 281 | 1773 | 233 | 270 | 72 | 16 | 144 | 8 | 1 | 71 | 17 | 1489 | 54 | 2735 | 181 | 234 | 152 | 37 | 6598 |
| **Correlation with the number of HAP constituents*** | 1 | .718 | .789 | .792 | **.914** | .33 | -.35 | .39 | .64 | -.52 | .72 | .14 | .899 | **.932** | **.997** | .11 | .41 | **.947** | .779 | .791 |
| **Cerebral Cortex aging signature (down-regulated genes)**** | 115 | 8 | 0 | 4 | 0 | 97 | 23 | 45 | 18 | 8 | 36 | 31 | 94 | 10 | 183 | 0 | 225 | 43 | 1 | 0 |
| **Cerebral Cortex aging signature (down-regulated HAP constituents)** | 11 | 5 | 1 | 13 | 8 | 98 | 5 | 32 | 5 | 1 | 6 | 5 | 179 | 15 | 84 | 0 | 9 | 0 | 2 | 0 |

Legend: * denotes the Pearson correlation score of the numbers of statistically significant enriched records of the indicated database with the numbers of HAP constituents subjected to GSEA; ** for this classification category, the number in the first column indicate the number of genes.

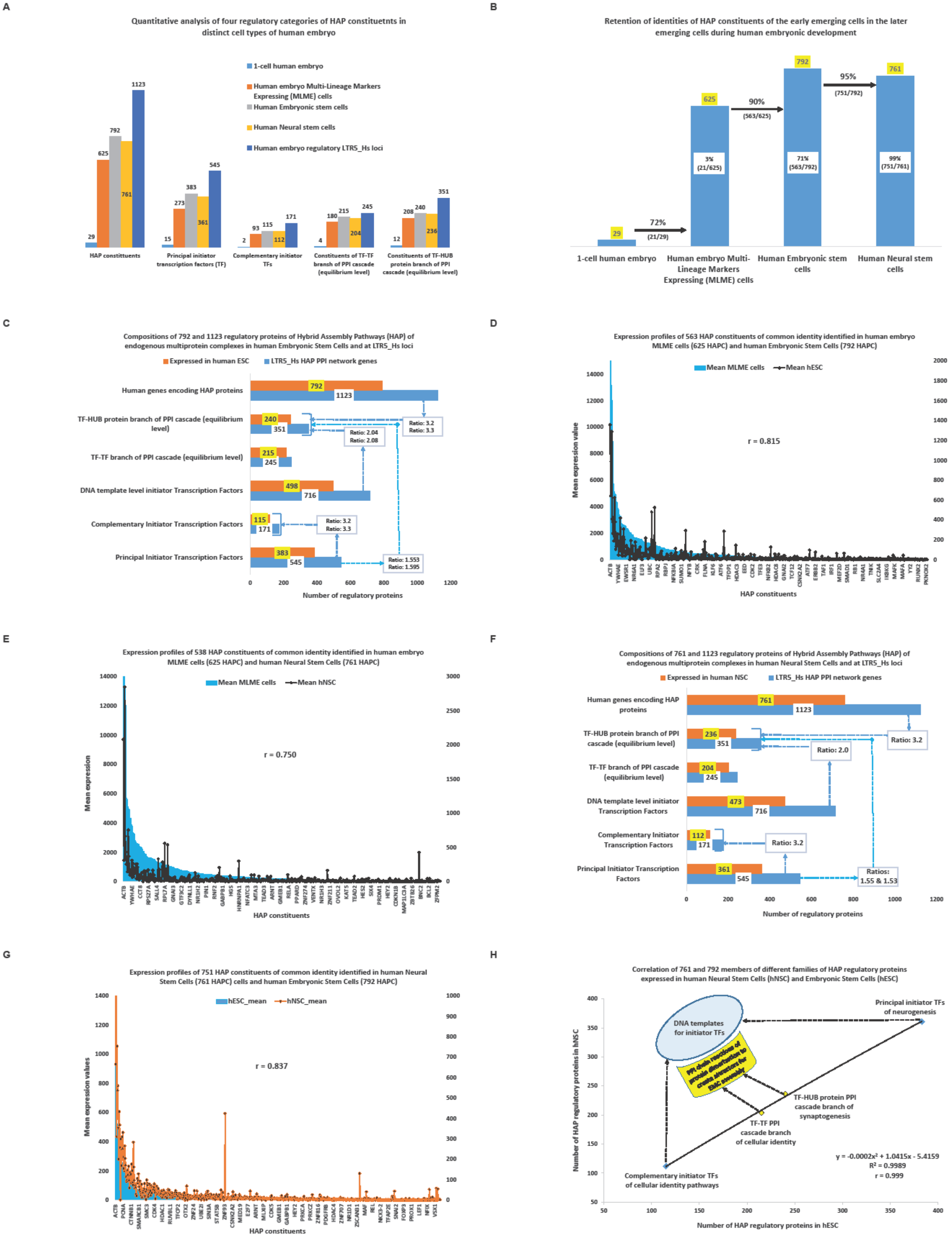

A
Quantitative analysis of four regulatory categories of HAP constituetnts in distinct cell types of human embryo
1-cell human embryo
Human embryo Multi-Lineage Markers Expressing (MLME) cells
Human Embryonic stem cells
Human Neural stem cells
Human embryo regulatory LTR5_Hs loci
29 625 792 761 1123
HAP constittuents
15 273 383 361 545
Principal initiator transcription factors (TF)
2 93 115 112 171
Complementary initiator TFs
4 180 215 204 245
Constituents of TF-TF bransh of PPI cascade (equilibrium level)
12 208 240 236 351
Constituents of TF-HUB protein branch of PPI cascade (equilibrium level)
B
Retention of identities of HAP constituents of the early emerging cells in the later emerging cells during human embryonic development
29
72% (21/29)
625
3% (21/625)
90% (563/625)
792
71% (563/792)
95% (751/792)
761
99% (751/761)
1-cell human embryo
Human embryo Multi-Lineage Markers Expressing (MLME) cells
Human Embryonic stem cells
Human Neural stem cells
C
Compositions of 792 and 1123 regulatory proteins of Hybrid Assembly Pathways (HAP) of endogenous multiprotein complexes in human Embryonic Stem Cells and at LTR5_Hs loci
Expressed in human ESC
LTR5_Hs HAP PPI network genes
Human genes encoding HAP proteins
792 1123
TF-HUB protein branch of PPI cascade (equilibrium level)
240 351
TF-TF branch of PPI cascade (equilibrium level)
215 245
DNA template level initiator Transcription Factors
498 716
Complementary Initiator Transcription Factors
115 171
Principal Initiator Transcription Factors
383 545
Ratio: 3.2 Ratio: 3.3
Ratio: 2.04 Ratio: 2.08
Ratio: 3.2 Ratio: 3.3
Ratio: 1.553 Ratio: 1.595
0 200 400 600 800 1000 1200
Number of regulatory proteins
D
Expression profiles of 563 HAP constituents of common identity identified in human embryo MLME cells (625 HAPC) and human Embryonic Stem Cells (792 HAPC)
Mean MLME cells
Mean hESC
r = 0.815
Mean expression value
0 2000 4000 6000 8000 10000 12000 14000
0 200 400 600 800 1000 1200 1400 1600 1800 2000
ACTB YWHAE EWSR1 NR6A1 ELF3 UBC RPA2 RBPJ NFKBIA SUMO1 NFYB CRK FLNA KLF6 ATF6 TFDP1 HDAC3 EED CDK2 TFE3 NFKB2 HDAC8 GNAI2 TCF12 CSNK2A2 ATF7 ERBB2 TAF1 IRF1 MEF2D SMAD1 RB1 NR4A1 TNIK SLC2A4 IKBKG MAFK MAFA YY2 RUNX2 PKNOX2
HAP constituents
E
Expression profiles of 538 HAP constituents of common identity identified in human embryo MLME cells (625 HAPC) and human Neural Stem Cells (761 HAPC)
Mean MLME cells
Mean hNSC
r = 0.750
Mean expression
0 2000 4000 6000 8000 10000 12000 14000
0 500 1000 1500 2000 2500 3000
ACTB YWHAE CCT8 RPS27A SALL4 RPL7A GNAI3 GTF3C2 DYNLL1 NR1H2 PIN1 RNF2 GABPB1 HGS HNRNPA1 NFATC3 MTA3 TEAD3 ARNT GMEB1 RELA PPARD ZNF274 VENTX NR1H3 ZNF211 OVOL2 KAT5 TEAD2 HES2 SIX4 PRDM1 HEY2 CDKN1B MAP1LC3A ZBTB26 BNC2 BCL2 ZFPM2
HAP constituents
F
Compositions of 761 and 1123 regulatory proteins of Hybrid Assembly Pathways (HAP) of endogenous multiprotein complexes in human Neural Stem Cells and at LTR5_Hs loci
Expressed in human NSC
LTR5_Hs HAP PPI network genes
Human genes encoding HAP proteins
761 1123
TF-HUB protein branch of PPI cascade (equilibrium level)
236 351
TF-TF branch of PPI cascade (equilibrium level)
204 245
DNA template level initiator Transcription Factors
473 716
Complementary Initiator Transcription Factors
112 171
Principal Initiator Transcription Factors
361 545
Ratio: 3.2
Ratio: 2.0
Ratio: 3.2
Ratios: 1.55 & 1.53
0 200 400 600 800 1000 1200
Number of regulatory proteins
G
Expression profiles of 751 HAP constituents of common identity identified in human Neural Stem Cells (761 HAPC) cells and human Embryonic Stem Cells (792 HAPC)
hESC_mean
hNSC_mean
r = 0.837
Mean expression values
0 200 400 600 800 1000 1200 1400
0 100 200 300 400 500 600 700 800 900 1000
ACTB PCNA CTNNB1 SMARCB1 SMC3 CDK4 HDAC1 RUVBL1 TFCP2 OTX2 ZNF24 UBE2I SIN3A STAT5B ZNF93 CSNK2A2 MED19 E2F7 ARNT MLXIP CDK5 GMEB1 GABPB1 HEY2 PRKCA PRKCZ ZNF816 PDGFRB HDAC4 ZNF707 NR1D1 ZSCAN31 MAF REL NKX3-2 TFAP2E SNAI2 FOXP3 PROX1 LEF1 NFIX VSX1
HAP constituents
H
Correlation of 761 and 792 members of different families of HAP regulatory proteins expressed in human Neural Stem Cells (hNSC) and Embryonic Stem Cells (hESC)
Principal initiator TFs of neurogenesis
DNA templates for initiator TFs
PPI chain reactions of protein dimerization to create attractors for EMC assembly
TF-HUB protein PPI cascade branch of synaptogenesis
TF-TF PPI cascade branch of cellular identity
Complementary initiator TFs of cellular identity pathways
$y = -0.0002x^2 + 1.0415x - 5.4159$
$R^2 = 0.9989$
r = 0.999
Number of HAP regulatory proteins in hNSC
50 100 150 200 250 300 350 400
50 100 150 200 250 300 350 400
Number of HAP regulatory proteins in hESC

**Figure 1.**

**A**

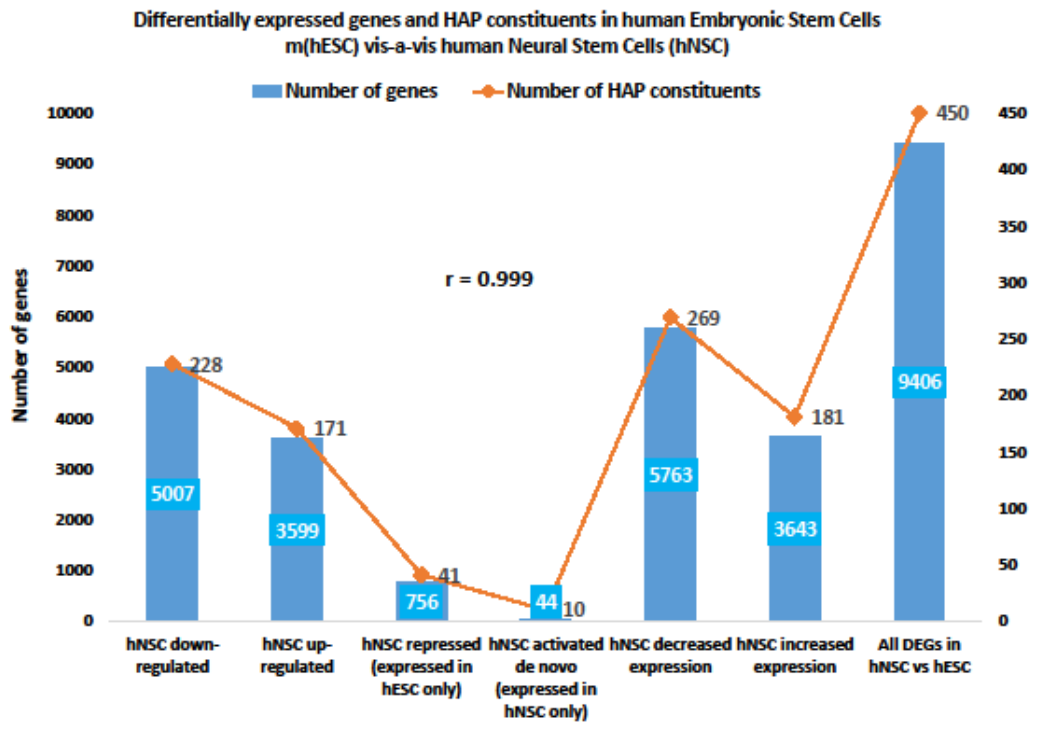

**B**

**Summary of Gene Set Enrichment Analyses (GSEA) of distinct categories of differentially-expressed genes (DEGs) and HAP constituents defined by RNA -seq experiments of human Embryonic Stem Cells (hESC) and human Neural Stem Cells (hNSC)**

| Classification category | Number of genes | CORUM | NURSA Human Endogenous Complexome | PPI HUB proteins | Transcription Factor PPIs | Allen Brain Atlas up | ARCHS4 Human Tissues | CellMarker 2024 | SynGO 2024 | MGI Mammalian Phenotype Level 4 2024 | ClinVar 2025 | DisGeNET | OMIM Expanded |
| --- | --- | --- | --- | --- | --- | --- | --- | --- | --- | --- | --- | --- | --- |
| hESC increased expression | 5763 | 0 | 0 | 0 | 0 | 0 | 6 | 20 | 3 | 0 | 0 | 0 | 0 |
| hNSC increased expression | 3643 | 0 | 0 | 0 | 0 | 0 | 11 | 22 | 2 | 0 | 0 | 1 | 0 |
| hESC HAP constituents | 792 | 392 | 1778 | 234 | 276 | 204 | 3 | 223 | 8 | 1597 | 46 | 2839 | 181 |
| hNSC HAP constituents | 761 | 378 | 1779 | 235 | 275 | 159 | 3 | 191 | 6 | 1602 | 48 | 2849 | 181 |
| hESC HAP increased expression | 269 | 46 | 1665 | 214 | 208 | 12 | 2 | 151 | 0 | 760 | 24 | 1437 | 180 |
| hNSC HAP increased expression | 181 | 60 | 423 | 188 | 226 | 33 | 10 | 83 | 3 | 415 | 5 | 1333 | 179 |

**C**

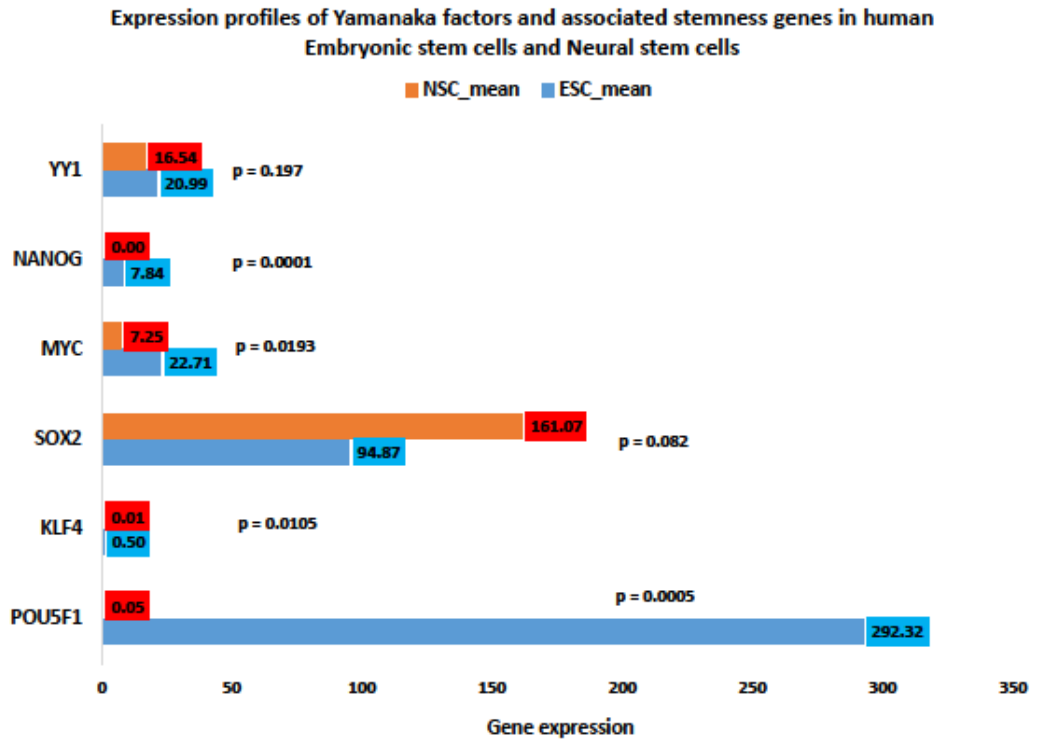

**D**

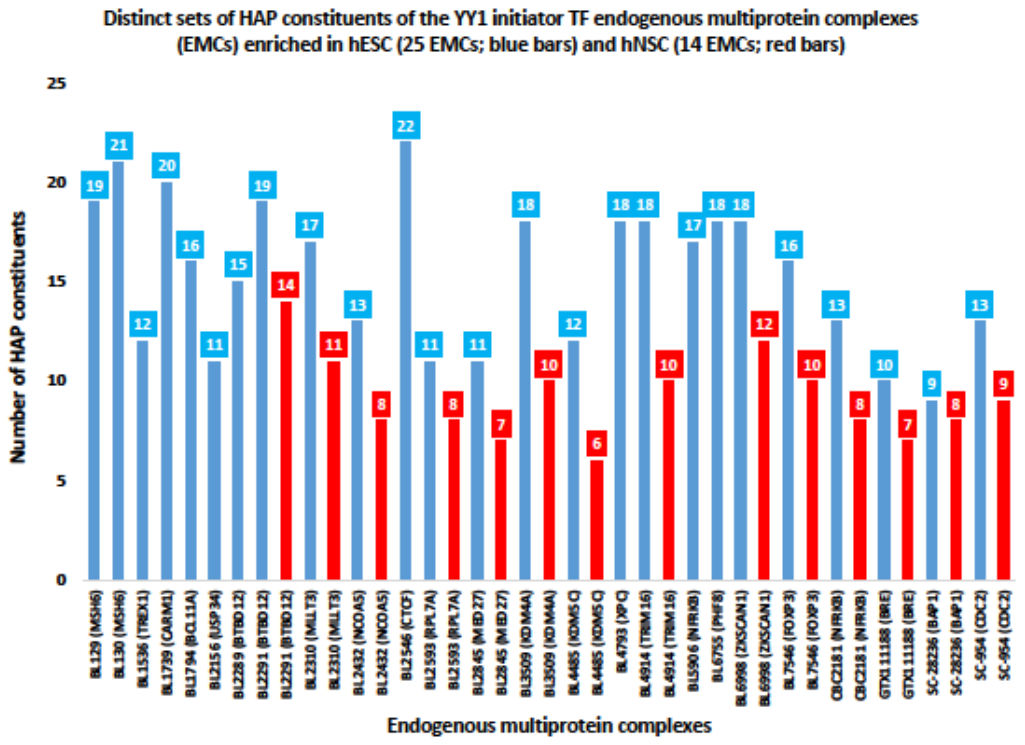

**E**

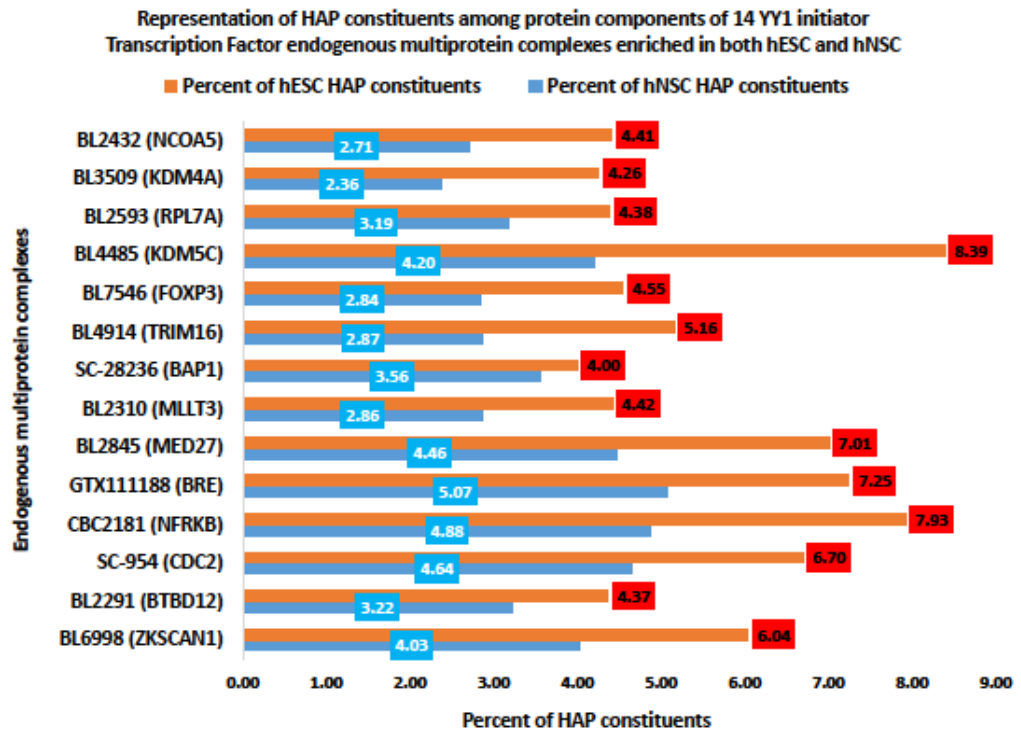

**F**

**Distinct sets of HAP constituents are enriched in SOX2- and YY1-harboring endogenous multiprotein complexes (EMCs) identified by GSEA of CORUM database in human ESC compared to human NSC**

| Endogenous multiprotein complexes enriched in hNSC | P-value | Adjusted P-value | Odds Ratio | Combined Score | HAP constituents |
| --- | --- | --- | --- | --- | --- |
| EED-EZH-YY1 polycomb complex (human) | 7.54E-07 | 1.14E-04 | 59451.00 | 838165.02 | YY1;EED;EZH2 |
| hs4 enhancer complex (faster migrating complex) (human) | 7.43E-06 | 7.51E-04 | 165.13 | 1950.02 | YY1;RELA;NFKB1 |
| PAX6-SOX2 DNA-protein complex (human) | 8.33E-05 | 0.003582 | 39634.00 | 372300.96 | SOX2;PAX6 |
| Endogenous multiprotein complexes enriched in hESC | P-value | Adjusted P-value | Odds Ratio | Combined Score | HAP constituents |
| hs4 enhancer complex (faster migrating complex) (human) | 2.28E-05 | 0.002623 | 112.54 | 1202.87 | YY1;POU2F1;POU2F2 |
| OCT4-SOX2 DNA-protein complex (human) | 1.76E-04 | 0.005776 | 39468.00 | 341150.92 | SOX2;POU5F1 |
| OCT1-SOX2 DNA-protein complex (human) | 1.76E-04 | 0.005776 | 39468.00 | 341150.92 | SOX2;POU2F1 |
| YY1-Notch1-RBP-Jkappa complex (human) | 5.24E-04 | 0.007533 | 149.49 | 1129.26 | YY1;RBPJ |
| YY1-MDM2-p53 complex (human) | 5.24E-04 | 0.007533 | 149.49 | 1129.26 | YY1;TP53 |
| Polycomb repressive complex 1 (PRC1, hPRC-H) (human) | 6.03E-04 | 0.007998 | 22.50 | 166.81 | YY1;PHC1;RNF2 |

**Figure 2.**

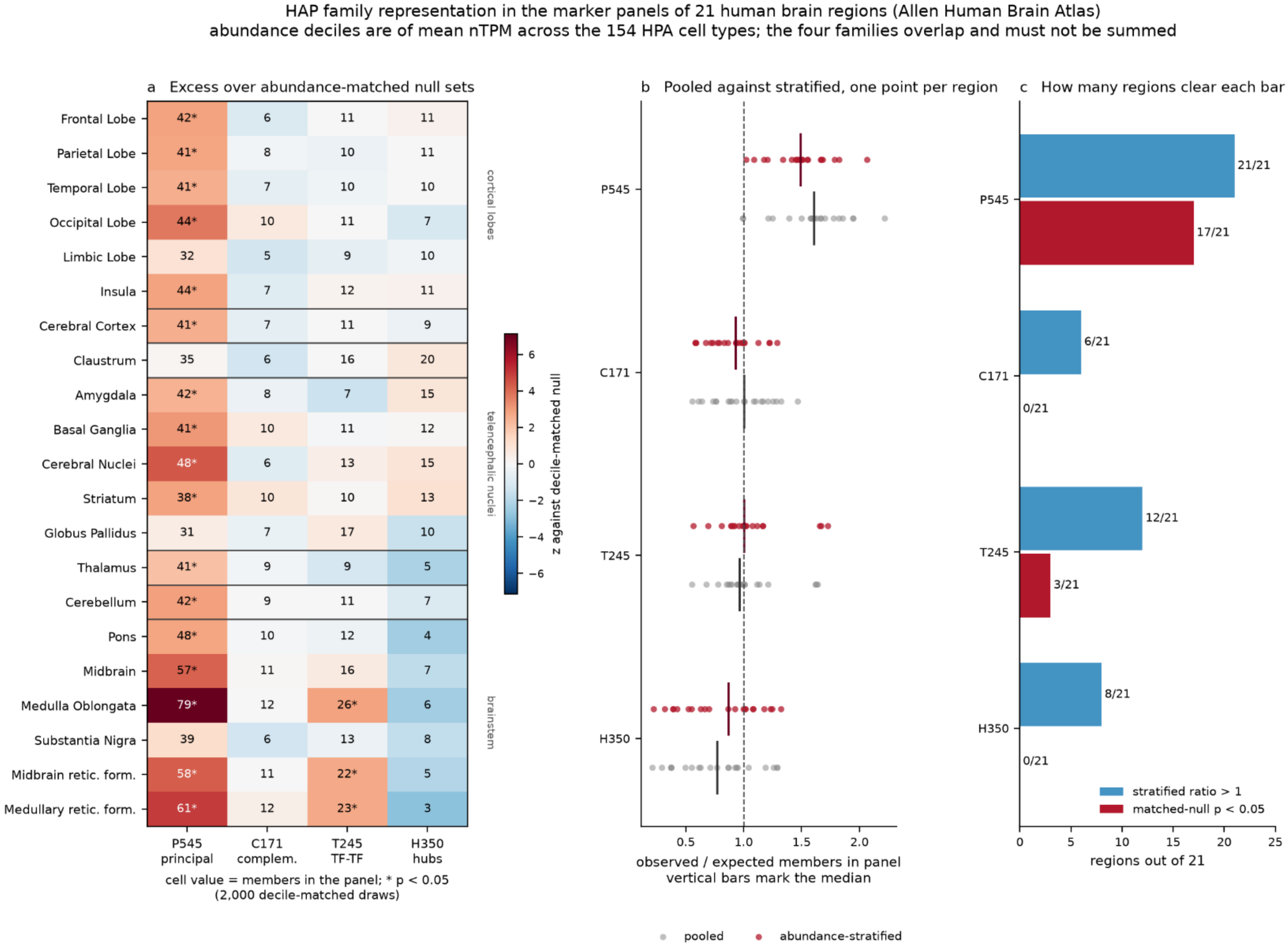

HAP family representation in the marker panels of 21 human brain regions (Allen Human Brain Atlas)
abundance deciles are of mean nTPM across the 154 HPA cell types; the four families overlap and must not be summed
a Excess over abundance-matched null sets
Frontal Lobe 42* 6 11 11
Parietal Lobe 41* 8 10 11
Temporal Lobe 41* 7 10 10
Occipital Lobe 44* 10 11 7
Limbic Lobe 32 5 9 10
Insula 44* 7 12 11
Cerebral Cortex 41* 7 11 9
Claustrum 35 6 16 20
Amygdala 42* 8 7 15
Basal Ganglia 41* 10 11 12
Cerebral Nuclei 48* 6 13 15
Striatum 38* 10 10 13
Globus Pallidus 31 7 17 10
Thalamus 41* 9 9 5
Cerebellum 42* 9 11 7
Pons 48* 10 12 4
Midbrain 57* 11 16 7
Medulla Oblongata 79* 12 26* 6
Substantia Nigra 39 6 13 8
Midbrain retic. form. 58* 11 22* 5
Medullary retic. form. 61* 12 23* 3
P545 principal
C171 complem.
T245 TF-TF
H350 hubs
cell value = members in the panel; * p < 0.05
(2,000 decile-matched draws)
cortical lobes
telencephalic nuclei
brainstem
6 4 2 0 −2 −4 −6
z against decile-matched null
b Pooled against stratified, one point per region
P545
C171
T245
H350
0.5 1.0 1.5 2.0
observed / expected members in panel
vertical bars mark the median
pooled
abundance-stratified
c How many regions clear each bar
P545 21/21 17/21
C171 6/21 0/21
T245 12/21 3/21
H350 8/21 0/21
stratified ratio > 1
matched-null p < 0.05
0 5 10 15 20 25
regions out of 21

**Figure 3.**

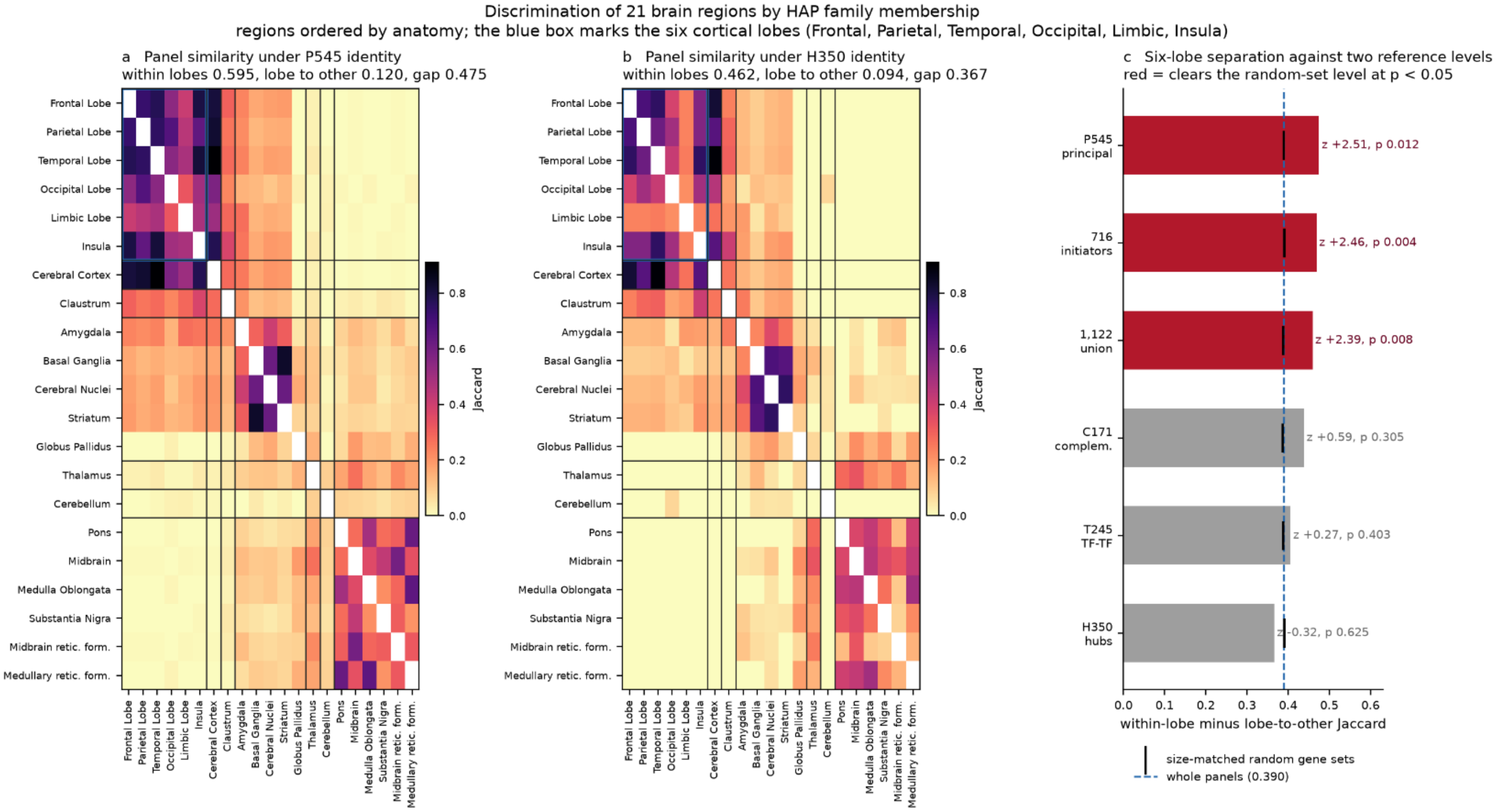

Discrimination of 21 brain regions by HAP family membership
regions ordered by anatomy; the blue box marks the six cortical lobes (Frontal, Parietal, Temporal, Occipital, Limbic, Insula)
a Panel similarity under P545 identity
within lobes 0.595, lobe to other 0.120, gap 0.475
Frontal Lobe
Parietal Lobe
Temporal Lobe
Occipital Lobe
Limbic Lobe
Insula
Cerebral Cortex
Claustrum
Amygdala
Basal Ganglia
Cerebral Nuclei
Striatum
Globus Pallidus
Thalamus
Cerebellum
Pons
Midbrain
Medulla Oblongata
Substantia Nigra
Midbrain retic. form.
Medullary retic. form.
Frontal Lobe
Parietal Lobe
Temporal Lobe
Occipital Lobe
Limbic Lobe
Insula
Cerebral Cortex
Claustrum
Amygdala
Basal Ganglia
Cerebral Nuclei
Striatum
Globus Pallidus
Thalamus
Cerebellum
Pons
Midbrain
Medulla Oblongata
Substantia Nigra
Midbrain retic. form.
Medullary retic. form.
0.8
0.6
0.4
0.2
0.0
Jaccard
b Panel similarity under H350 identity
within lobes 0.462, lobe to other 0.094, gap 0.367
Frontal Lobe
Parietal Lobe
Temporal Lobe
Occipital Lobe
Limbic Lobe
Insula
Cerebral Cortex
Claustrum
Amygdala
Basal Ganglia
Cerebral Nuclei
Striatum
Globus Pallidus
Thalamus
Cerebellum
Pons
Midbrain
Medulla Oblongata
Substantia Nigra
Midbrain retic. form.
Medullary retic. form.
Frontal Lobe
Parietal Lobe
Temporal Lobe
Occipital Lobe
Limbic Lobe
Insula
Cerebral Cortex
Claustrum
Amygdala
Basal Ganglia
Cerebral Nuclei
Striatum
Globus Pallidus
Thalamus
Cerebellum
Pons
Midbrain
Medulla Oblongata
Substantia Nigra
Midbrain retic. form.
Medullary retic. form.
0.8
0.6
0.4
0.2
0.0
Jaccard
c Six-lobe separation against two reference levels
red = clears the random-set level at p < 0.05
P545 principal
z +2.51, p 0.012
716 initiators
z +2.46, p 0.004
1,122 union
z +2.39, p 0.008
C171 complem.
z +0.59, p 0.305
T245 TF-TF
z +0.27, p 0.403
H350 hubs
z -0.32, p 0.625
0.0 0.1 0.2 0.3 0.4 0.5 0.6
within-lobe minus lobe-to-other Jaccard
size-matched random gene sets
whole panels (0.390)

**Figure 4.**

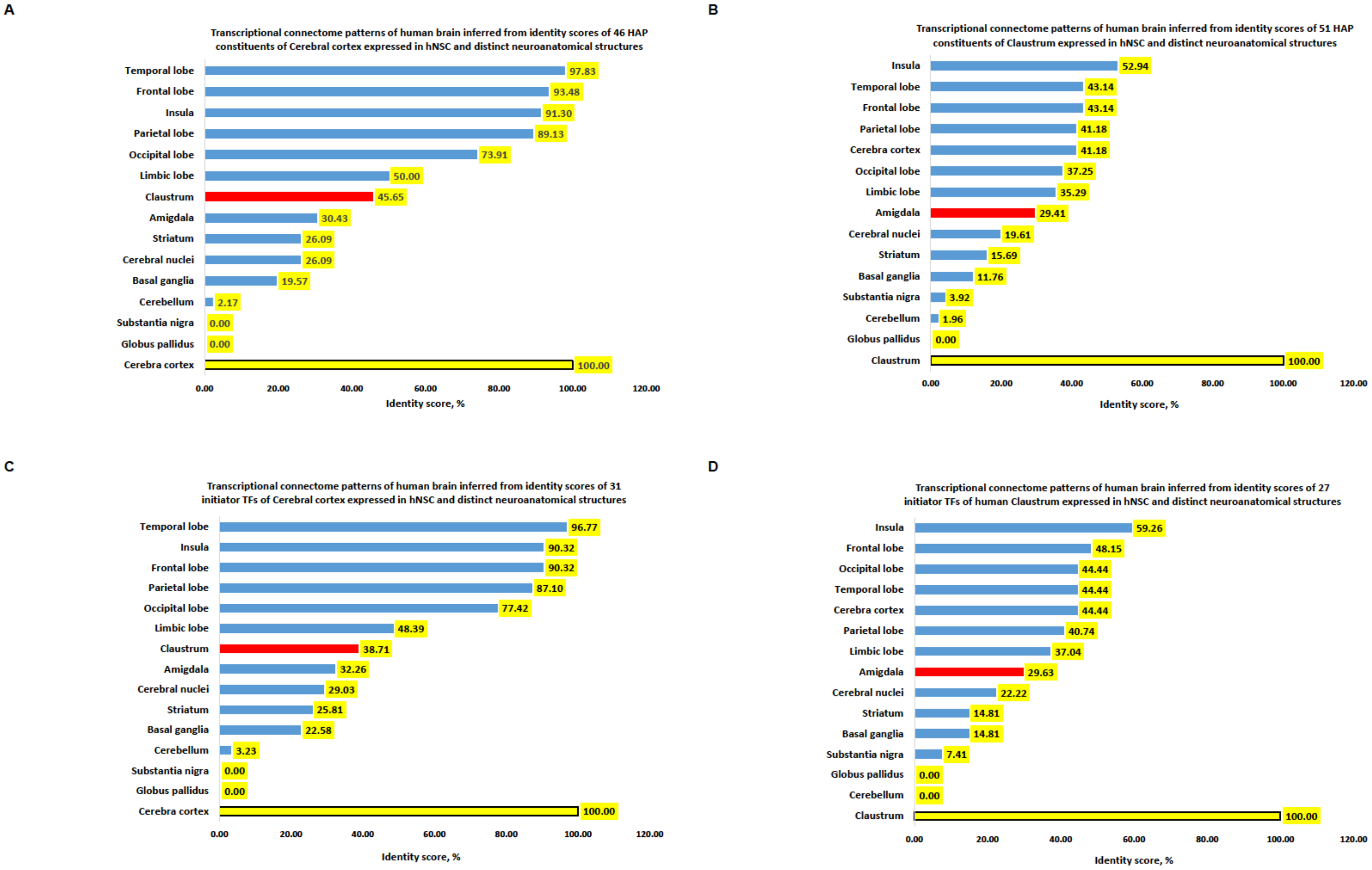

A
Transcriptional connectome patterns of human brain inferred from identity scores of 46 HAP constituents of Cerebral cortex expressed in hNSC and distinct neuroanatomical structures
Temporal lobe 97.83
Frontal lobe 93.48
Insula 91.30
Parietal lobe 89.13
Occipital lobe 73.91
Limbic lobe 50.00
Claustrum 45.65
Amigdala 30.43
Striatum 26.09
Cerebral nuclei 26.09
Basal ganglia 19.57
Cerebellum 2.17
Substantia nigra 0.00
Globus pallidus 0.00
Cerebra cortex 100.00
0.00 20.00 40.00 60.00 80.00 100.00 120.00
Identity score, %
B
Transcriptional connectome patterns of human brain inferred from identity scores of 51 HAP constituents of Claustrum expressed in hNSC and distinct neuroanatomical structures
Insula 52.94
Temporal lobe 43.14
Frontal lobe 43.14
Parietal lobe 41.18
Cerebra cortex 41.18
Occipital lobe 37.25
Limbic lobe 35.29
Amigdala 29.41
Cerebral nuclei 19.61
Striatum 15.69
Basal ganglia 11.76
Substantia nigra 3.92
Cerebellum 1.96
Globus pallidus 0.00
Claustrum 100.00
0.00 20.00 40.00 60.00 80.00 100.00 120.00
Identity score, %
C
Transcriptional connectome patterns of human brain inferred from identity scores of 31 initiator TFs of Cerebral cortex expressed in hNSC and distinct neuroanatomical structures
Temporal lobe 96.77
Insula 90.32
Frontal lobe 90.32
Parietal lobe 87.10
Occipital lobe 77.42
Limbic lobe 48.39
Claustrum 38.71
Amigdala 32.26
Cerebral nuclei 29.03
Striatum 25.81
Basal ganglia 22.58
Cerebellum 3.23
Substantia nigra 0.00
Globus pallidus 0.00
Cerebra cortex 100.00
0.00 20.00 40.00 60.00 80.00 100.00 120.00
Identity score, %
D
Transcriptional connectome patterns of human brain inferred from identity scores of 27 initiator TFs of human Claustrum expressed in hNSC and distinct neuroanatomical structures
Insula 59.26
Frontal lobe 48.15
Occipital lobe 44.44
Temporal lobe 44.44
Cerebra cortex 44.44
Parietal lobe 40.74
Limbic lobe 37.04
Amigdala 29.63
Cerebral nuclei 22.22
Striatum 14.81
Basal ganglia 14.81
Substantia nigra 7.41
Globus pallidus 0.00
Cerebellum 0.00
Claustrum 100.00
0.00 20.00 40.00 60.00 80.00 100.00 120.00
Identity score, %

**Figure 5.**

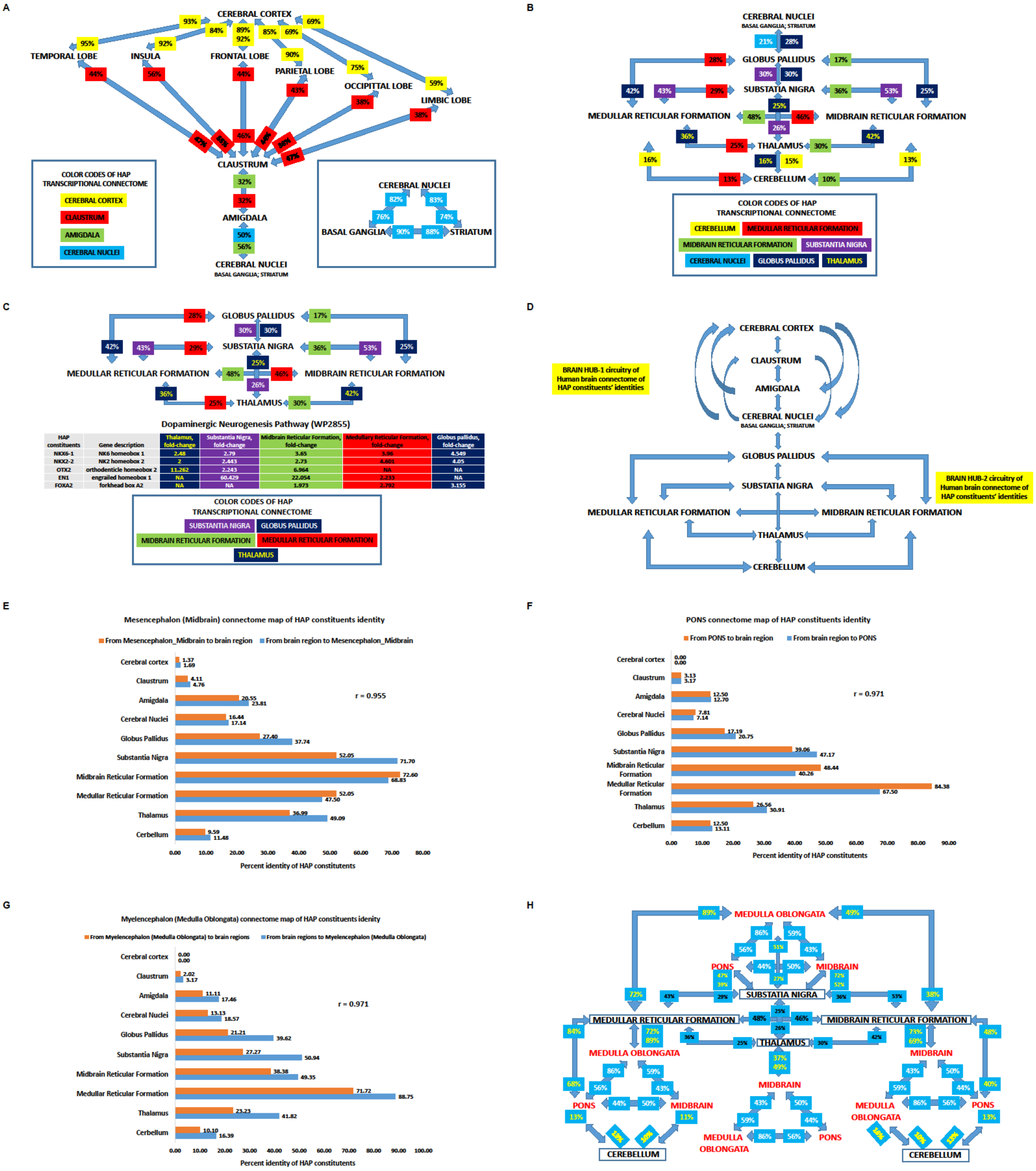

Dopaminergic Neurogenesis Pathway (WP2855)

| HAP constituents | Gene description | Thalamus, fold-change | Substantia Nigra, fold-change | Midbrain Reticular Formation, fold-change | Medullary Reticular Formation, fold-change | Globus pallidus, fold-change |
|---|---|---|---|---|---|---|
| NKX6-1 | NK6 homeobox 1 | 2.48 | 2.79 | 3.65 | 3.96 | 4.549 |
| NKX2-2 | NK2 homeobox 2 | 2 | 2.443 | 2.73 | 4.601 | 4.05 |
| OTX2 | orthodenticle homeobox 2 | 11.262 | 2.243 | 6.964 | NA | NA |
| EN1 | engrailed homeobox 1 | NA | 60.429 | 22.054 | 2.233 | NA |
| FOXA2 | forkhead box A2 | NA | NA | 1.973 | 2.792 | 3.155 |

**Figure 6.**

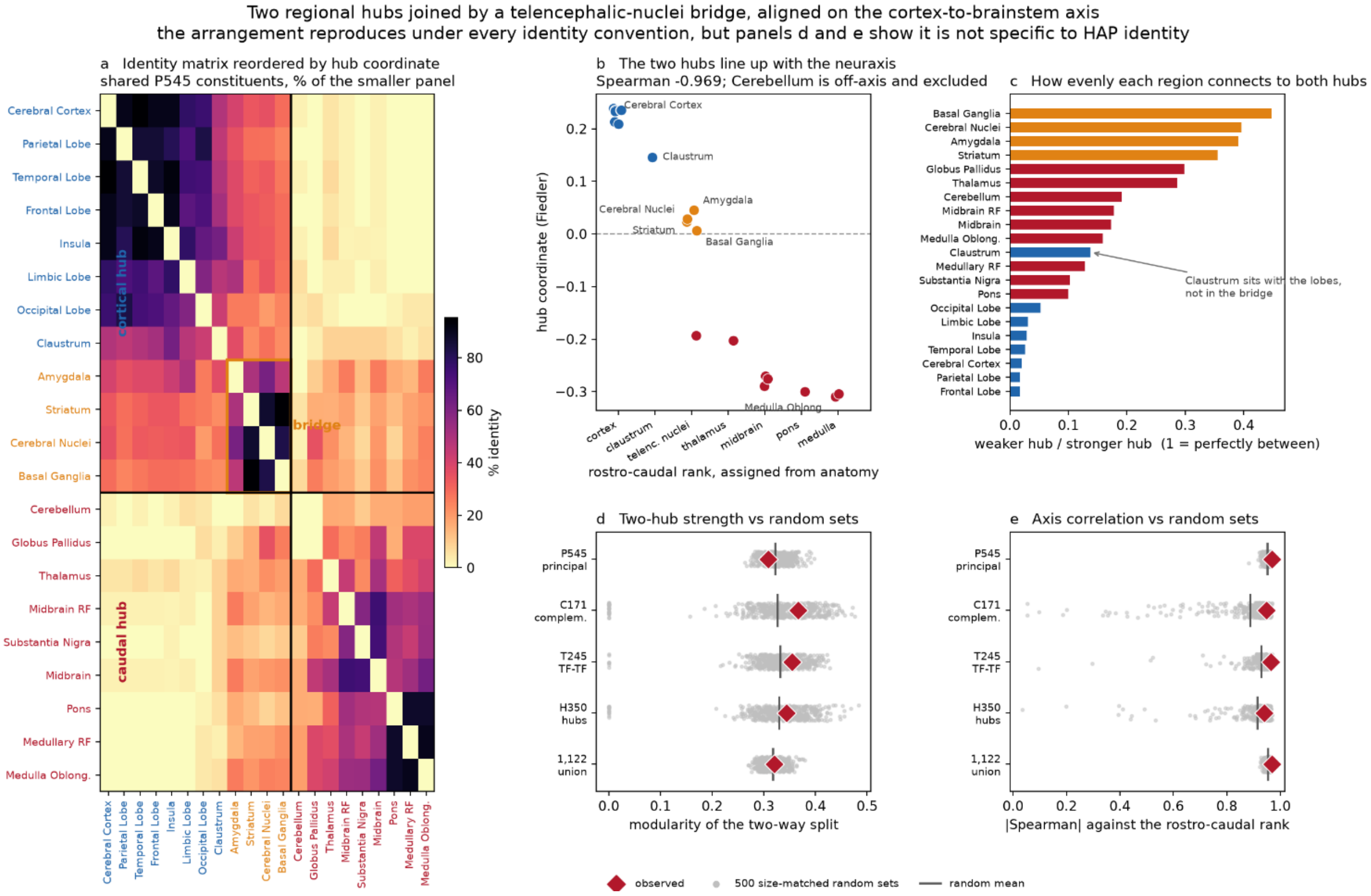

Two regional hubs joined by a telencephalic-nuclei bridge, aligned on the cortex-to-brainstem axis
the arrangement reproduces under every identity convention, but panels d and e show it is not specific to HAP identity

a Identity matrix reordered by hub coordinate
shared P545 constituents, % of the smaller panel
Cerebral Cortex
Parietal Lobe
Temporal Lobe
Frontal Lobe
Insula
Limbic Lobe
Occipital Lobe
Claustrum
Amygdala
Striatum
Cerebral Nuclei
Basal Ganglia
Cerebellum
Globus Pallidus
Thalamus
Midbrain RF
Substantia Nigra
Midbrain
Pons
Medullary RF
Medulla Oblong.
cortical hub
bridge
caudal hub
Cerebral Cortex
Parietal Lobe
Temporal Lobe
Frontal Lobe
Insula
Limbic Lobe
Occipital Lobe
Claustrum
Amygdala
Striatum
Cerebral Nuclei
Basal Ganglia
Cerebellum
Globus Pallidus
Thalamus
Midbrain RF
Substantia Nigra
Midbrain
Pons
Medullary RF
Medulla Oblong.
80
60
40
20
0
% identity

b The two hubs line up with the neuraxis
Spearman -0.969; Cerebellum is off-axis and excluded
hub coordinate (Fiedler)
0.2
0.1
0.0
−0.1
−0.2
−0.3
Cerebral Cortex
Claustrum
Amygdala
Cerebral Nuclei
Striatum
Basal Ganglia
Medulla Oblong.
cortex
claustrum
telenc. nuclei
thalamus
midbrain
pons
medulla
rostro-caudal rank, assigned from anatomy

c How evenly each region connects to both hubs
Basal Ganglia
Cerebral Nuclei
Amygdala
Striatum
Globus Pallidus
Thalamus
Cerebellum
Midbrain RF
Midbrain
Medulla Oblong.
Claustrum
Medullary RF
Substantia Nigra
Pons
Occipital Lobe
Limbic Lobe
Insula
Temporal Lobe
Cerebral Cortex
Parietal Lobe
Frontal Lobe
Claustrum sits with the lobes,
not in the bridge
0.0 0.1 0.2 0.3 0.4
weaker hub / stronger hub (1 = perfectly between)

d Two-hub strength vs random sets
P545 principal
C171 complem.
T245 TF-TF
H350 hubs
1,122 union
0.0 0.1 0.2 0.3 0.4 0.5
modularity of the two-way split

e Axis correlation vs random sets
P545 principal
C171 complem.
T245 TF-TF
H350 hubs
1,122 union
0.0 0.2 0.4 0.6 0.8 1.0
|Spearman| against the rostro-caudal rank

observed
500 size-matched random sets
random mean

**Figure 7.**

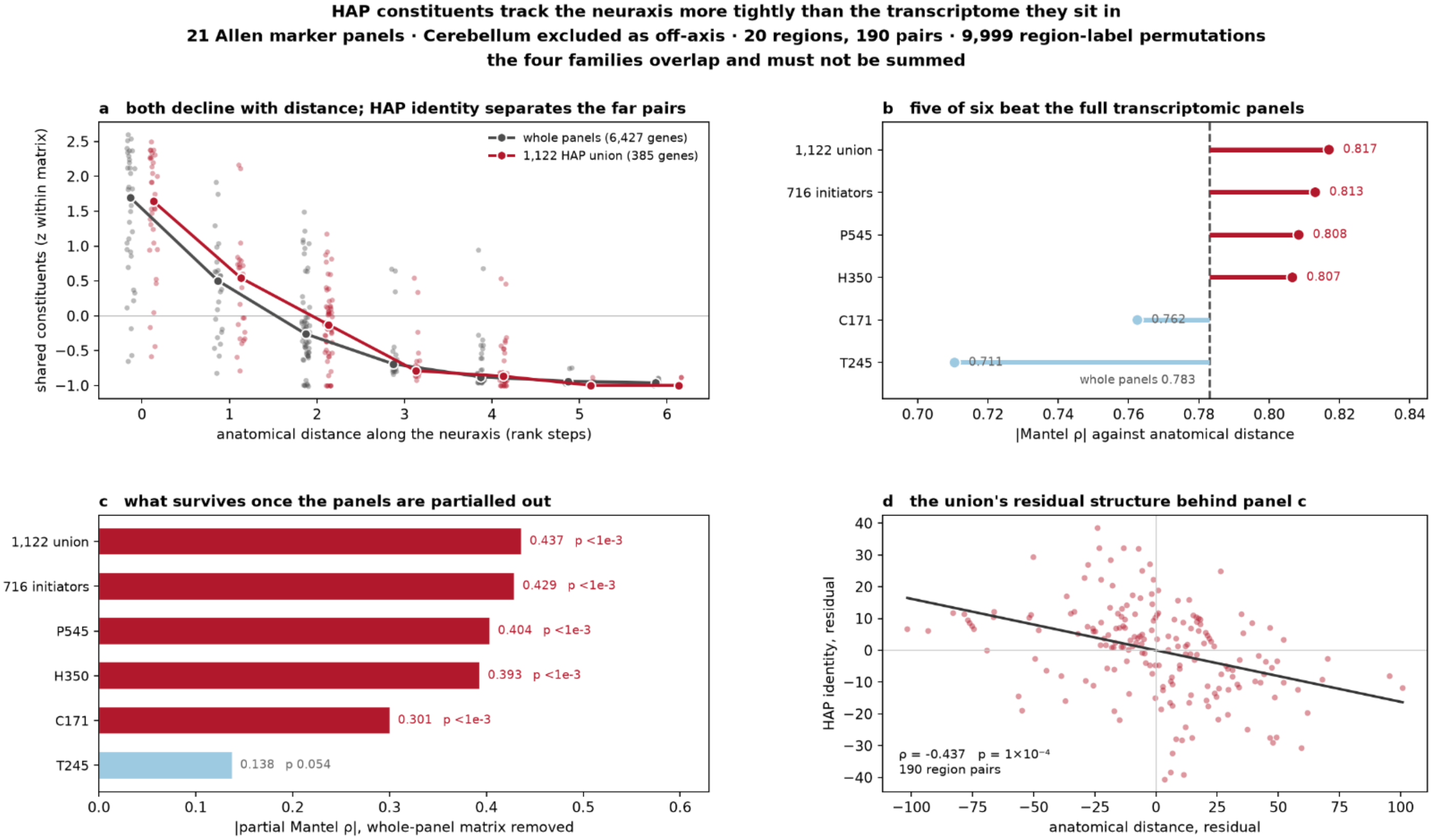

HAP constituents track the neuraxis more tightly than the transcriptome they sit in
21 Allen marker panels · Cerebellum excluded as off-axis · 20 regions, 190 pairs · 9,999 region-label permutations
the four families overlap and must not be summed
a both decline with distance; HAP identity separates the far pairs
shared constituents (z within matrix)
2.5
2.0
1.5
1.0
0.5
0.0
−0.5
−1.0
whole panels (6,427 genes)
1,122 HAP union (385 genes)
0 1 2 3 4 5 6
anatomical distance along the neuraxis (rank steps)
b five of six beat the full transcriptomic panels
1,122 union 0.817
716 initiators 0.813
P545 0.808
H350 0.807
C171 0.762
T245 0.711
whole panels 0.783
0.70 0.72 0.74 0.76 0.78 0.80 0.82 0.84
|Mantel ρ| against anatomical distance
c what survives once the panels are partialled out
1,122 union 0.437 p <1e-3
716 initiators 0.429 p <1e-3
P545 0.404 p <1e-3
H350 0.393 p <1e-3
C171 0.301 p <1e-3
T245 0.138 p 0.054
0.0 0.1 0.2 0.3 0.4 0.5 0.6
|partial Mantel ρ|, whole-panel matrix removed
d the union's residual structure behind panel c
HAP identity, residual
40
30
20
10
0
−10
−20
−30
−40
ρ = -0.437 p = $1×10^{-4}$
190 region pairs
−100 −75 −50 −25 0 25 50 75 100
anatomical distance, residual

**Figure 8.**

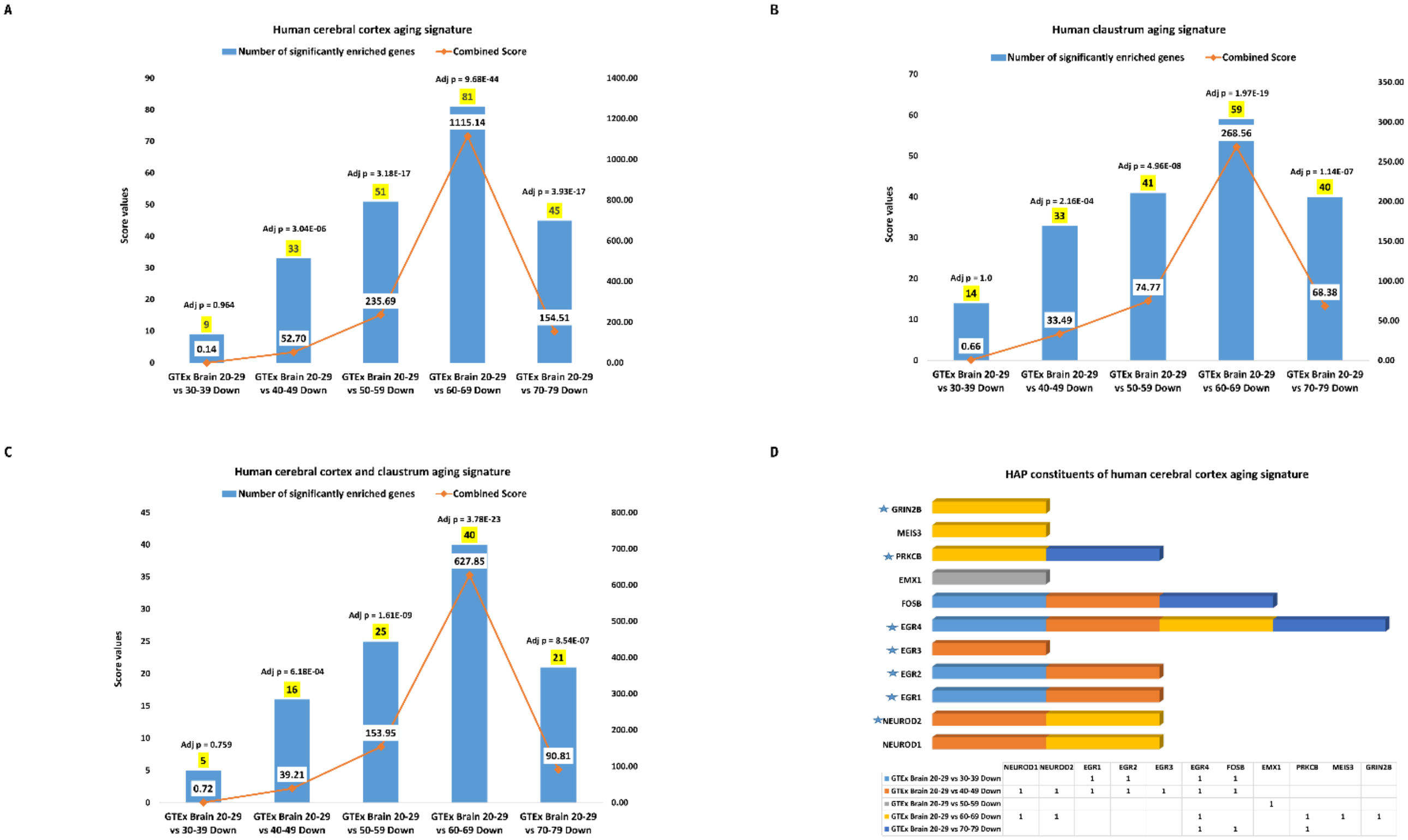

| | NEUROD1 | NEUROD2 | EGR1 | EGR2 | EGR3 | EGR4 | FOSB | EMX1 | PRKCB | MEIS3 | GRIN2B |
|---|---|---|---|---|---|---|---|---|---|---|---|
| GTEx Brain 20-29 vs 30-39 Down | | | 1 | 1 | | 1 | 1 | | | | |
| GTEx Brain 20-29 vs 40-49 Down | 1 | 1 | 1 | 1 | 1 | 1 | 1 | | | | |
| GTEx Brain 20-29 vs 50-59 Down | | | | | | | | 1 | | | |
| GTEx Brain 20-29 vs 60-69 Down | 1 | 1 | | | | 1 | | | 1 | 1 | 1 |
| GTEx Brain 20-29 vs 70-79 Down | | | | | | 1 | 1 | | 1 | | |

**Figure 9.**

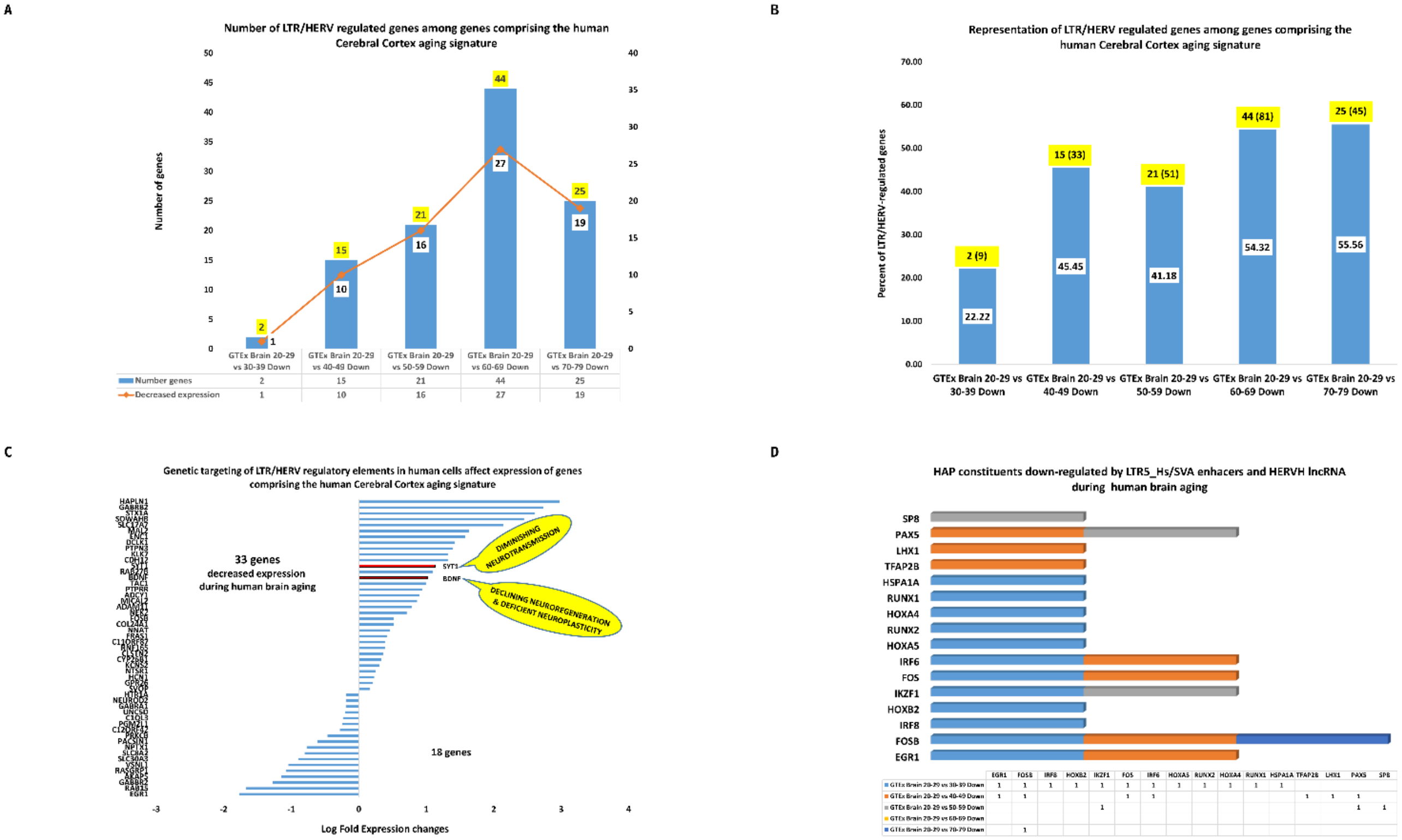

A
Number of LTR/HERV regulated genes among genes comprising the human Cerebral Cortex aging signature
Number of genes
50 45 40 35 30 25 20 15 10 5 0
40 35 30 25 20 15 10 5 0
2 15 21 44 25
1 10 16 27 19

| | GTEx Brain 20-29 vs 30-39 Down | GTEx Brain 20-29 vs 40-49 Down | GTEx Brain 20-29 vs 50-59 Down | GTEx Brain 20-29 vs 60-69 Down | GTEx Brain 20-29 vs 70-79 Down |
|---|---|---|---|---|---|
| Number genes | 2 | 15 | 21 | 44 | 25 |
| Decreased expression | 1 | 10 | 16 | 27 | 19 |

B
Representation of LTR/HERV regulated genes among genes comprising the human Cerebral Cortex aging signature
Percent of LTR/HERV-regulated genes
70.00 60.00 50.00 40.00 30.00 20.00 10.00 0.00
2 (9)
22.22
15 (33)
45.45
21 (51)
41.18
44 (81)
54.32
25 (45)
55.56
GTEx Brain 20-29 vs 30-39 Down
GTEx Brain 20-29 vs 40-49 Down
GTEx Brain 20-29 vs 50-59 Down
GTEx Brain 20-29 vs 60-69 Down
GTEx Brain 20-29 vs 70-79 Down

C
Genetic targeting of LTR/HERV regulatory elements in human cells affect expression of genes comprising the human Cerebral Cortex aging signature
HAPLN1
GABRB2
STX1A
SOWAHB
SLC17A7
MAL2
ENC1
DCLK1
PTPN3
KLK7
CDH12
SYT1
RAB27B
BDNF
TAC1
PTPRR
ADCY1
MICAL2
ADAM11
NEK2
FOSB
COL24A1
NNAT
FRAS1
C11ORF87
RNF165
CLSTN2
CYP26B1
KCNS2
NTSR1
HCN1
GPR26
SVOP
HTR1A
NEUROD2
GABRA1
UNC5D
C1QL3
PGM2L1
C12ORF42
PRKCB
PACSIN1
NPTX1
SLC8A2
SLC30A3
VSNL1
RASGRP1
AKAP5
GABBR2
RAB15
EGR1
33 genes decreased expression during human brain aging
SYT1
DIMINISHING NEUROTRANSMISSION
BDNF
DECLINING NEUROREGENERATION & DEFICIENT NEUROPLASTICITY
18 genes
-3 -2 -1 0 1 2 3 4
Log Fold Expression changes

D
HAP constituents down-regulated by LTR5_Hs/SVA enhacers and HERVH lncRNA during human brain aging
SP8
PAX5
LHX1
TFAP2B
HSPA1A
RUNX1
HOXA4
RUNX2
HOXA5
IRF6
FOS
IKZF1
HOXB2
IRF8
FOSB
EGR1

| | EGR1 | FOSB | IRF8 | HOXB2 | IKZF1 | FOS | IRF6 | HOXA5 | RUNX2 | HOXA4 | RUNX1 | HSPA1A | TFAP2B | LHX1 | PAX5 | SP8 |
|---|---|---|---|---|---|---|---|---|---|---|---|---|---|---|---|---|
| GTEx Brain 20-29 vs 30-39 Down | 1 | 1 | 1 | 1 | 1 | 1 | 1 | 1 | 1 | 1 | 1 | 1 | | | | |
| GTEx Brain 20-29 vs 40-49 Down | 1 | 1 | | | | 1 | 1 | | | | | | 1 | 1 | 1 | |
| GTEx Brain 20-29 vs 50-59 Down | | | | | 1 | | | | | | | | | | 1 | 1 |
| GTEx Brain 20-29 vs 60-69 Down | | | | | | | | | | | | | | | | |
| GTEx Brain 20-29 vs 70-79 Down | | 1 | | | | | | | | | | | | | | |

**Figure 10.**

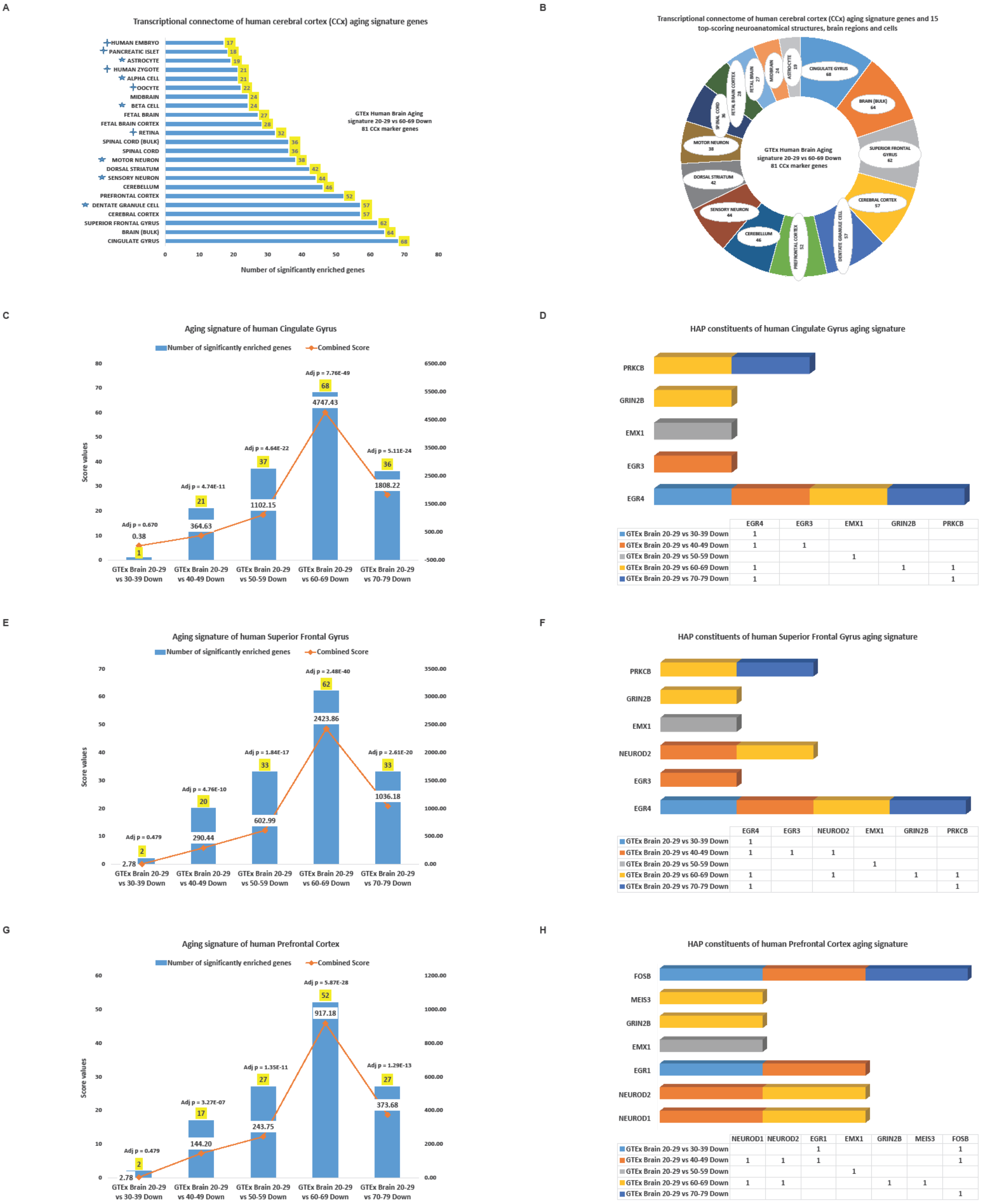

| | EGR4 | EGR3 | EMX1 | GRIN2B | PRKCB |
| --- | --- | --- | --- | --- | --- |
| GTEx Brain 20-29 vs 30-39 Down | 1 | | | | |
| GTEx Brain 20-29 vs 40-49 Down | 1 | 1 | | | |
| GTEx Brain 20-29 vs 50-59 Down | | | 1 | | |
| GTEx Brain 20-29 vs 60-69 Down | 1 | | | 1 | 1 |
| GTEx Brain 20-29 vs 70-79 Down | 1 | | | | 1 |

| | EGR4 | EGR3 | NEUROD2 | EMX1 | GRIN2B | PRKCB |
| --- | --- | --- | --- | --- | --- | --- |
| GTEx Brain 20-29 vs 30-39 Down | 1 | | | | | |
| GTEx Brain 20-29 vs 40-49 Down | 1 | 1 | 1 | | | |
| GTEx Brain 20-29 vs 50-59 Down | | | | 1 | | |
| GTEx Brain 20-29 vs 60-69 Down | 1 | | 1 | | 1 | 1 |
| GTEx Brain 20-29 vs 70-79 Down | 1 | | | | | 1 |

| | NEUROD1 | NEUROD2 | EGR1 | EMX1 | GRIN2B | MEIS3 | FOSB |
| --- | --- | --- | --- | --- | --- | --- | --- |
| GTEx Brain 20-29 vs 30-39 Down | | | 1 | | | | 1 |
| GTEx Brain 20-29 vs 40-49 Down | 1 | 1 | 1 | | | | 1 |
| GTEx Brain 20-29 vs 50-59 Down | | | | 1 | | | |
| GTEx Brain 20-29 vs 60-69 Down | 1 | 1 | | | 1 | 1 | |
| GTEx Brain 20-29 vs 70-79 Down | | | | | | | 1 |

**Figure 11.**

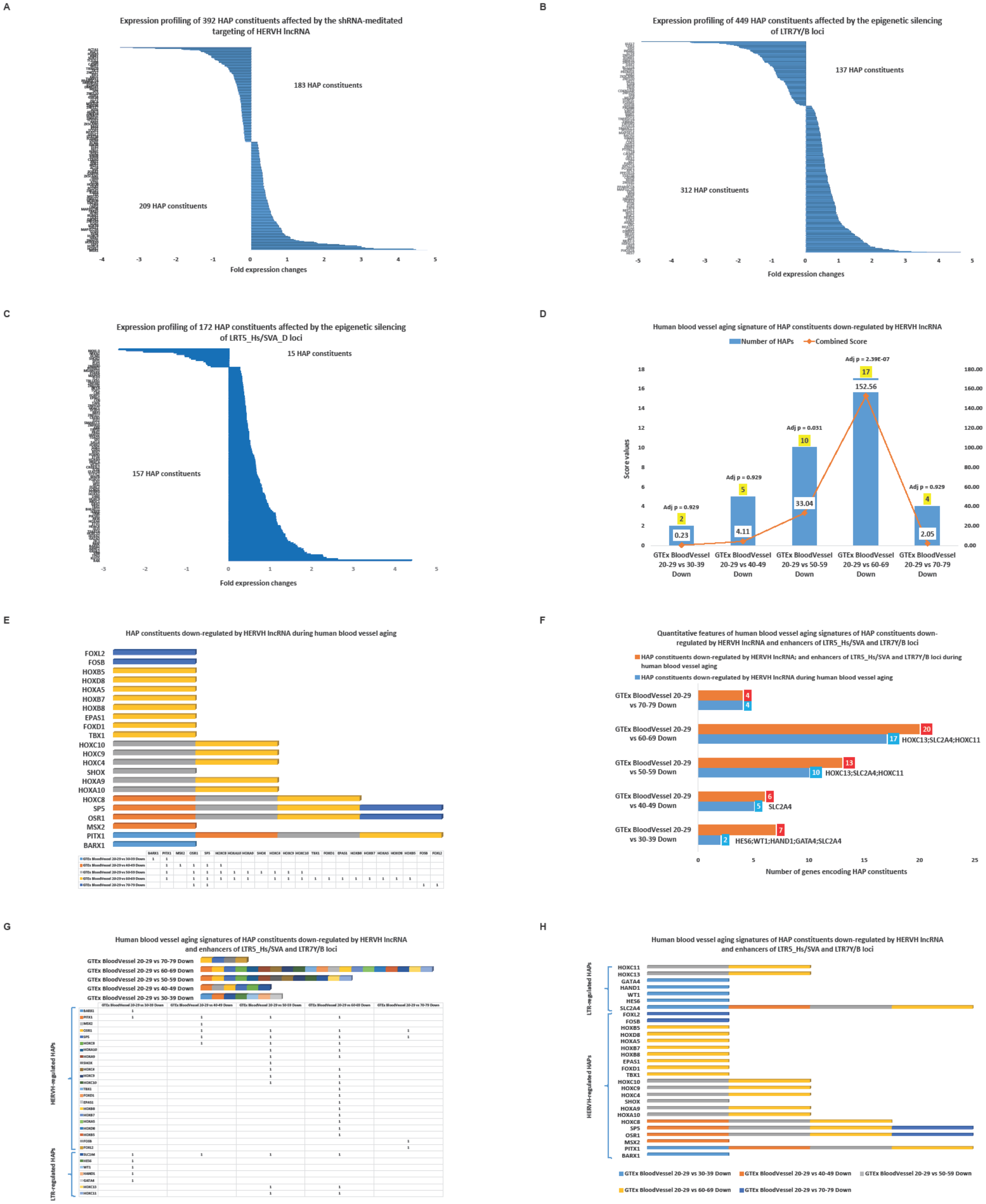

| | BARX1 | PITX1 | MSX2 | OSR1 | SP5 | HOXC8 | HOXA10 | HOXA9 | SHOX | HOXC4 | HOXC9 | HOXC10 | TBX1 | FOXD1 | EPAS1 | HOXB8 | HOXB7 | HOXA5 | HOXD8 | HOXB5 | FOSB | FOXL2 |
|---|---|---|---|---|---|---|---|---|---|---|---|---|---|---|---|---|---|---|---|---|---|---|
| GTEx BloodVessel 20-29 vs 30-39 Down | 1 | 1 | | | | | | | | | | | | | | | | | | | | |
| GTEx BloodVessel 20-29 vs 40-49 Down | | 1 | 1 | 1 | 1 | 1 | | | | | | | | | | | | | | | | |
| GTEx BloodVessel 20-29 vs 50-59 Down | | 1 | | 1 | 1 | 1 | 1 | 1 | 1 | 1 | 1 | 1 | | | | | | | | | | |
| GTEx BloodVessel 20-29 vs 60-69 Down | | 1 | | 1 | 1 | 1 | 1 | 1 | | 1 | 1 | 1 | 1 | 1 | 1 | 1 | 1 | 1 | 1 | 1 | | |
| GTEx BloodVessel 20-29 vs 70-79 Down | | | | 1 | 1 | | | | | | | | | | | | | | | | 1 | 1 |

| | | GTEx BloodVessel 20-29 vs 30-39 Down | GTEx BloodVessel 20-29 vs 40-49 Down | GTEx BloodVessel 20-29 vs 50-59 Down | GTEx BloodVessel 20-29 vs 60-69 Down | GTEx BloodVessel 20-29 vs 70-79 Down |
|---|---|---|---|---|---|---|
| HERVH-regulated HAPs | BARX1 | 1 | | | | |
| | PITX1 | 1 | 1 | 1 | 1 | |
| | MSX2 | | 1 | | | |
| | OSR1 | | 1 | 1 | 1 | 1 |
| | SP5 | | 1 | 1 | 1 | 1 |
| | HOXC8 | | 1 | 1 | 1 | |
| | HOXA10 | | | 1 | 1 | |
| | HOXA9 | | | 1 | 1 | |
| | SHOX | | | 1 | | |
| | HOXC4 | | | 1 | 1 | |
| | HOXC9 | | | 1 | 1 | |
| | HOXC10 | | | 1 | 1 | |
| | TBX1 | | | | 1 | |
| | FOXD1 | | | | 1 | |
| | EPAS1 | | | | 1 | |
| | HOXB8 | | | | 1 | |
| | HOXB7 | | | | 1 | |
| | HOXA5 | | | | 1 | |
| | HOXD8 | | | | 1 | |
| | HOXB5 | | | | 1 | |
| | FOSB | | | | | 1 |
| | FOXL2 | | | | | 1 |
| LTR-regulated HAPs | SLC2A4 | 1 | 1 | 1 | 1 | |
| | HES6 | 1 | | | | |
| | WT1 | 1 | | | | |
| | HAND1 | 1 | | | | |
| | GATA4 | 1 | | | | |
| | HOXC13 | | | 1 | 1 | |
| | HOXC11 | | | 1 | 1 | |

**Figure 12.**

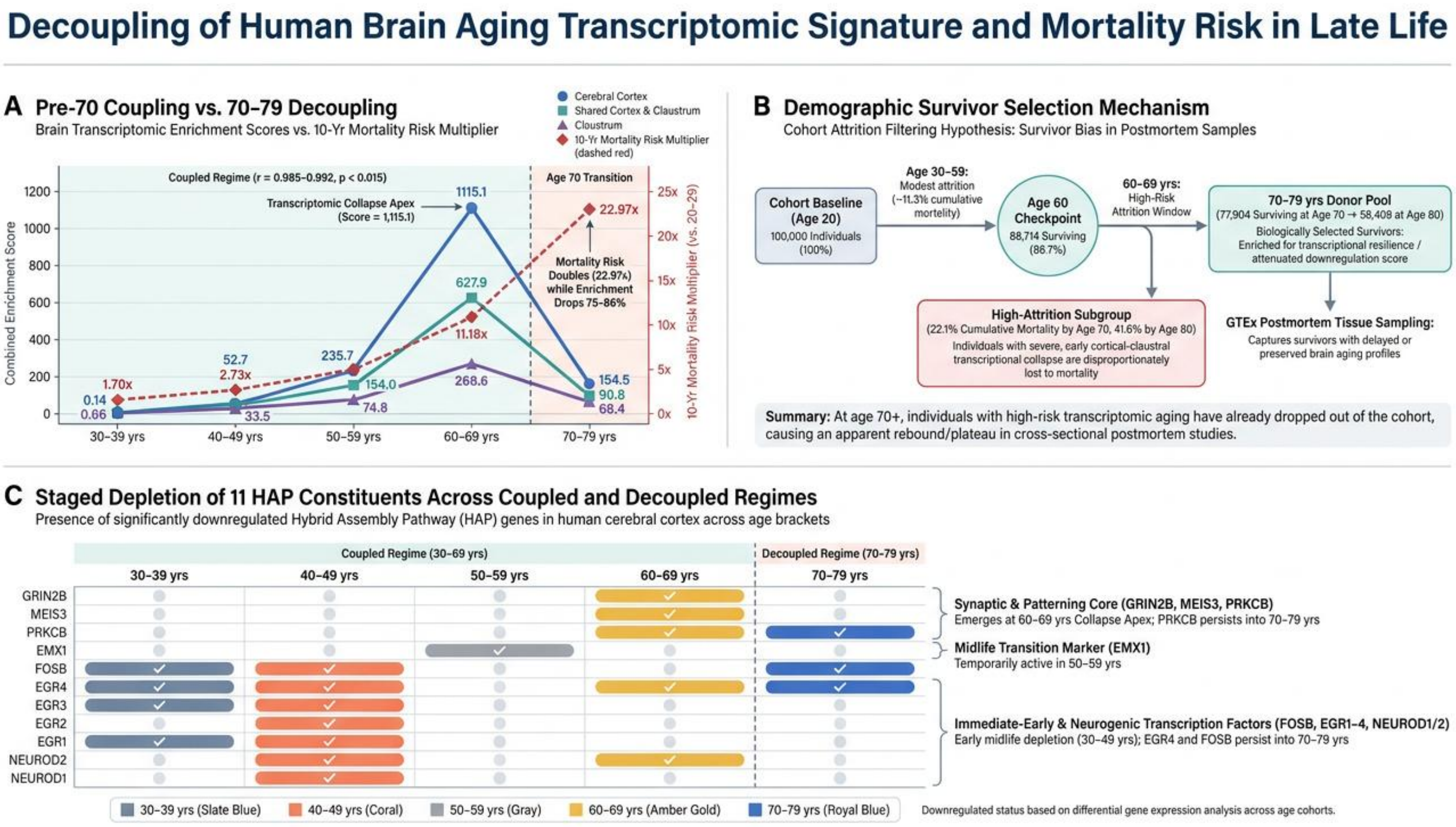

Decoupling of Human Brain Aging Transcriptomic Signature and Mortality Risk in Late Life
A Pre-70 Coupling vs. 70–79 Decoupling
Brain Transcriptomic Enrichment Scores vs. 10-Yr Mortality Risk Multiplier
Cerebral Cortex
Shared Cortex & Claustrum
Cloustrum
10-Yr Mortality Risk Multiplier (dashed red)
Combined Enrichment Score
1200
1000
800
600
400
200
0
Coupled Regime (r = 0.985–0.992, p < 0.015)
Age 70 Transition
Transcriptomic Collapse Apex (Score = 1,115.1)
Mortality Risk Doubles (22.97x) while Enrichment Drops 75–86%
1.70x
0.14
0.66
52.7
2.73x
33.5
235.7
154.0
74.8
1115.1
627.9
11.18x
268.6
22.97x
154.5
90.8
68.4
30–39 yrs
40–49 yrs
50–59 yrs
60–69 yrs
70–79 yrs
25x
20x
15x
10x
5x
0x
10-Yr Mortality Risk Multiplier (vs. 20–29)
B Demographic Survivor Selection Mechanism
Cohort Attrition Filtering Hypothesis: Survivor Bias in Postmortem Samples
Cohort Baseline (Age 20) 100,000 Individuals (100%)
Age 30–59: Modest attrition (~11.3% cumulative mortelity)
Age 60 Checkpoint 88,714 Surviving (86.7%)
60–69 yrs: High-Risk Attrition Window
70–79 yrs Donor Pool (77,904 Surviving at Age 70 → 58,408 at Age 80) Biologically Selected Survivors: Enriched for transcriptional resilience / attenuated downregulation score
High-Attrition Subgroup (22.1% Cumulative Mortality by Age 70, 41.6% by Age 80) Individuals with severe, early cortical-claustral transcriptional collapse are disproportionately lost to mortality
GTEx Postmortem Tissue Sampling: Captures survivors with delayed or preserved brain aging profiles
Summary: At age 70+, individuals with high-risk transcriptomic aging have already dropped out of the cohort, causing an apparent rebound/plateau in cross-sectional postmortem studies.
C Staged Depletion of 11 HAP Constituents Across Coupled and Decoupled Regimes
Presence of significantly downregulated Hybrid Assembly Pathway (HAP) genes in human cerebral cortex across age brackets
Coupled Regime (30–69 yrs)
Decoupled Regime (70–79 yrs)
30–39 yrs
40–49 yrs
50–59 yrs
60–69 yrs
70–79 yrs
GRIN2B
MEIS3
PRKCB
EMX1
FOSB
EGR4
EGR3
EGR2
EGR1
NEUROD2
NEUROD1
Synaptic & Patterning Core (GRIN2B, MEIS3, PRKCB)
Emerges at 60–69 yrs Collapse Apex; PRKCB persists into 70–79 yrs
Midlife Transition Marker (EMX1)
Temporarily active in 50–59 yrs
Immediate-Early & Neurogenic Transcription Factors (FOSB, EGR1–4, NEUROD1/2)
Early midlife depletion (30–49 yrs); EGR4 and FOSB persist into 70–79 yrs
30–39 yrs (Slate Blue)
40–49 yrs (Coral)
50–59 yrs (Gray)
60–69 yrs (Amber Gold)
70–79 yrs (Royal Blue)
Downregulated status based on differential gene expression analysis across age cohorts.

**Figure 13.**